\documentclass[reprint,aps,prx,superscriptaddress,nofootinbib,floatfix,amsmath,amssymb]{revtex4-2}
\renewcommand{\thetable}{\arabic{table}}
\usepackage{graphicx,bm,xcolor,booktabs,amsthm,mathtools}
\newtheoremstyle{thmstyleone}{6pt}{6pt}{\itshape}{}{\bfseries}{.}{.5em}{}
\newcommand{\bmhead}[1]{\par\medskip\noindent\textbf{#1}\par\noindent}
\newcommand{\backmatter}{\par\bigskip}

\theoremstyle{thmstyleone}
\newtheorem{theorem}{Theorem}

\renewcommand{\vec}[1]{\bm{#1}}
\newcommand{\mat}[1]{\mathbf{#1}}
\newcommand{\TT}{\mathsf{T}}
\newcommand{\cov}{\operatorname{Cov}}
\newcommand{\Tr}{\operatorname{Tr}}
\newcommand{\est}[1]{\tilde{#1}}
\newcommand{\id}{\mathbb{I}}
\newcommand{\expect}{\mathbb{E}}
\newcommand{\dd}{\mathrm{d}}
\usepackage{tikz}\usetikzlibrary{arrows.meta,decorations.pathreplacing}
\newtheorem{lemma}{Lemma}
\newtheorem{sproposition}[lemma]{Proposition}
\newtheorem{corollary}[lemma]{Corollary}
\newcommand{\snote}[1]{\refstepcounter{section}\section*{Supplementary Note \thesection: #1}}
\usepackage[resetlabels]{multibib}\usepackage{etoolbox}\newcites{SI}{References}\robustify\citeSI
\usepackage[colorlinks=true,linkcolor=blue!50!black,citecolor=blue!50!black,urlcolor=blue!50!black]{hyperref}
\makeatletter
\newcommand{\SItoc}{\begingroup\small\renewcommand{\citeSI}[1]{\unskip}%
 \def\l@section##1##2{\addpenalty{-\@highpenalty}\addvspace{0.7em plus 1pt}{\everypar{}\let\numberline\@gobble\parindent\z@\hangindent1.2em\hangafter\@ne\rightskip\@tocrmarg plus 4em\parfillskip-\rightskip\leavevmode\bfseries##1\nobreak\hfill\nobreak\hb@xt@\@pnumwidth{\hss##2}\par}\nobreak}%
 \def\l@subsection{\@dottedtocline{2}{1.2em}{2.1em}}%
 \@starttoc{toc}\endgroup}
\makeatother
\begin{document}
\let\SIaddcontentsline\addcontentsline\renewcommand{\addcontentsline}[3]{}

\title{Ultimate limits for tracking stochastic signals with noisy quantum probes}
\author{Elisabet Roda-Salichs}\email{elisabet.roda@uab.cat}
\affiliation{F\'isica Te\`orica: Informaci\'o i Fen\`omens Qu\`antics, Departament de F\'isica, Universitat Aut\`onoma de Barcelona, 08193 Bellaterra (Barcelona), Spain}
\author{Jan Ko\l{}ody\'nski}\email{jankolo@ifpan.edu.pl}
\affiliation{Institute of Physics, Polish Academy of Sciences, Aleja Lotnik\'ow 32/46, 02-668 Warsaw, Poland}
\author{John Calsamiglia}\email{john.calsamiglia@uab.cat}
\affiliation{F\'isica Te\`orica: Informaci\'o i Fen\`omens Qu\`antics, Departament de F\'isica, Universitat Aut\`onoma de Barcelona, 08193 Bellaterra (Barcelona), Spain}
\begin{abstract}
Real-world quantum sensors must track signals that fluctuate in time, whereas the limits of noisy quantum metrology are established mainly for static parameters. Bounds on their tracking errors valid for any strategy are known only in special cases. Here we derive such bounds for generic noise, under which, even with error correction, information on a static parameter grows at most linearly in time. We prove that no causal quantum strategy can acquire information on the signal faster than a local rate fixed by the sensor Hamiltonian and noise operators. Whatever entanglement, control, feedback and measurement are used, the errors cannot beat the Bayesian Cram\'er--Rao bound of a bounding model in which the signal is observed directly with additive white noise set by this rate. This bound applies to general signal statistics and constrains filtering, smoothing and prediction, with analytical solutions for standard Gaussian models. The bounds extend to noise with classical memory, and we derive three testable criteria for approaching them: information level, bandwidth and delay. We benchmark optical phase-tracking and optomechanical force-sensing experiments against these limits and analyse atomic magnetometers. We identify which criterion keeps each from the limits, and show when sophisticated active control is unnecessary.
\end{abstract}
\maketitle

\section*{Introduction}

Quantum metrology aims to measure physical quantities with the highest precision allowed by quantum mechanics~\cite{giovannetti2011advances,degen2017quantum}. For a static parameter, the quantum Cram\'er--Rao bound sets the smallest error achievable by any measurement~\cite{helstrom1976quantum,braunstein1994statistical}, and its behaviour under noise is well understood. Noise that acts independently on each probe, or at each instant of time, generically restricts the information on such a parameter to grow at most linearly with the number of probes or with time~\cite{escher2011general,demkowicz-dobrzanski_elusive_2012}. Faster growth, up to Heisenberg scaling, requires noise that error correction with fast control and ancillas can remove~\cite{demkowicz2017adaptive,zhou2018achieving}, for which optimal strategies are known~\cite{zhou2021asymptotic,kurdzialek2023using}, while noise correlated in time or space requires a separate treatment~\cite{kurdzialek2025universal,ghosh_optimal_2025}. Practical sensors operate in this generic linear regime, where entanglement and squeezing give only constant-factor gains, which nevertheless matter in practice, as gravitational-wave detectors demonstrate~\cite{tse2019quantum}. Quantum sensors may also be attractive independently of scaling, owing to their portability, operation without cryogenics, nanoscale spatial resolution and absolute readings~\cite{degen2017quantum,boto2018moving,bongs2019taking,aslam2023quantum}.

In many applications, however, the quantity of interest fluctuates in time, e.g.\ a magnetic field, a force, an optical phase or a gravitational-wave strain. The task is then to track it, i.e.\ to reconstruct the time-varying signal, or waveform~\cite{tsang2011fundamental}, from a continuous stream of noisy data. This is the natural task of continuously monitored atomic~\cite{jimenez2018signal,kong2020measurement,bao2020spin} and optomechanical sensors~\cite{wieczorek2015optimal,mason2019continuous,magrini2021real} and of gravitational-wave detectors~\cite{tse2019quantum}. Depending on when the signal is estimated relative to the data, three tasks are distinguished~\cite{trees_detection_2001} (Fig.~\ref{fig:scheme}c). \emph{Filtering} estimates the present value of the signal, \emph{smoothing} estimates a past value using also the data recorded later, and \emph{prediction} anticipates a future value. For a static parameter, the error keeps falling as data accumulate. For a changing signal, data taken at different times refer to different values of the signal and cannot simply be accumulated, so the error typically decreases more slowly with the resources~\cite{berry2002adaptive,berry2013stochastic}.

For a fixed measurement, Bayesian versions of the Cram\'er--Rao bound limit these tasks~\cite{trees_detection_2001}. Quantum versions, valid for any measurement, exist for noiseless sensors, which can reach a stochastic Heisenberg scaling~\cite{tsang2011fundamental,berry2013stochastic}, for an optical phase with loss, which also covers optomechanical force sensing without thermal noise~\cite{tsang2013quantum}, and for atomic sensors with dephasing~\cite{amoros-binefa_noisy_2021}. Without feedback, the quantum Fisher information of the emitted light about a static parameter can be computed when all decoherence is monitored~\cite{gammelmark2014fisher,albarelli2018restoring}, and otherwise with tensor networks, whose cost grows steeply with the sensor size and record length~\cite{yang2026quantum,khan2025tensor}. Smoothing has been developed for signals monitored with quantum systems~\cite{tsang2009time,gammelmark2013past}, and related problems include static parameters under time-dependent noise~\cite{previdi2026precision} and the spectra of stochastic signals~\cite{gardner2025stochastic,gardner2026stochastic,dey2025quantum}.

Experiments have tracked optical phases and mirror motion in real time by adaptive homodyne detection of coherent and squeezed light~\cite{wheatley2010adaptive,yonezawa2012quantum,iwasawa2013quantum}. Continuous measurements monitor atomic spins~\cite{kong2020measurement,bao2020spin,martinciurana2017entanglement} and mechanical motion~\cite{wieczorek2015optimal,mason2019continuous,magrini2021real}. Atomic~\cite{jimenez2018signal,duan2025concurrent} and nitrogen-vacancy~\cite{turner2022realtime} sensors have tracked external signals, while nitrogen-vacancy centres have resolved oscillating fields beyond their coherence time~\cite{boss2017quantum,schmitt2017submillihertz}. Most experiments use benchmarks, such as the precision of coherent light or the standard quantum limit (SQL), that do not hold for all strategies. This leaves open how precisely a noisy quantum sensor can track a stochastic signal when any control, feedback and measurement strategy is allowed, and how close present experiments are to this limit.

In this work we address these questions in the generic regime, for noise that admits a zeroing gauge at every time step, the condition under which, for a static parameter, the information grows at most linearly in time even with error correction~\cite{demkowicz2017adaptive,zhou2018achieving}. We show that, for any strategy, the information gathered about the signal is then limited step by step by a fundamental information rate $J_Q(t)$, set by how the signal and the noise act on the sensor during a short time step, which neither feedback nor coherence between different times can increase. This information never exceeds that of a \emph{bounding model}, in which the signal is observed directly with additive noise, uncorrelated in time, of intensity $N_Q=1/J_Q$. The Bayesian Cram\'er--Rao bound (BCRB) of this model therefore limits filtering, smoothing and prediction for general signal statistics, with closed forms for standard Gaussian models. The framework also incorporates noise with classical memory, by treating the hidden classical process that carries the memory as a nuisance. In the frequency domain, comparing the information spectrum of a sensor with $J_Q$ yields three criteria for approaching the limits, on the level and bandwidth of this spectrum and on the delay of the sensor. We derive the rates for atomic, optical and optomechanical sensors. For atomic magnetometers with dephasing and for force sensing near a mechanical resonance, standard Kalman filtering and smoothing, combined at most with a simple feedback, already approach the bounds without sophisticated active control. We quantify how far optical phase-tracking and optomechanical experiments are from the bounds and identify their main limitations, lossy and spectrally mismatched squeezing in the first and measurement back-action in the second.

\section*{Results}

\subsection*{Tracking with a noisy quantum sensor}

\begin{figure*}[!tbp]
\centering
\includegraphics[width=0.8\linewidth]{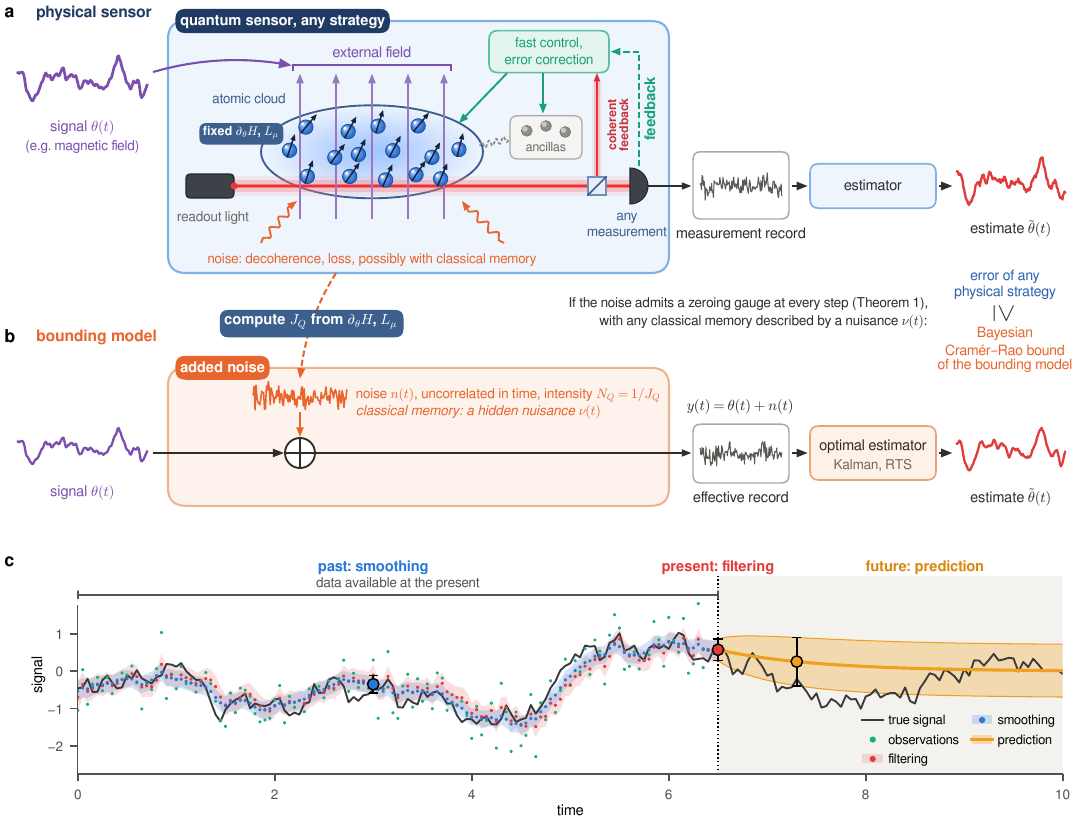}%
\caption{\textbf{Tracking a stochastic signal with a noisy quantum sensor.} \textbf{a)}~Sketch of a generic real-time quantum sensor, illustrated by an atomic magnetometer. A stochastic signal $\theta(t)$ and noise, possibly with classical memory, act on the sensor through the fixed operators $\partial_\theta H$ and $L_\mu$ (dark tag). Everything else is part of an arbitrary strategy, including any signal-independent Hamiltonian, ancillas possibly entangled with the probes, fast control and error correction, measurement-based or coherent feedback with arbitrary memory, and any measurement, whose record yields an estimate $\est\theta(t)$. \textbf{b)}~Bounding model. The signal is observed with additive noise $n(t)$, uncorrelated in time, of intensity $N_Q=1/J_Q$, where the rate $J_Q$ is computed from $\partial_\theta H$ and $L_\mu$ alone. If the noise admits a zeroing gauge at every step (Theorem~\ref{thm:main}), the mean-square error of any strategy in \textbf{a} is at least the Bayesian Cram\'er--Rao bound of this model, reached for a Gaussian signal by the Kalman filter and the Rauch--Tung--Striebel smoother (RTS) applied to the effective record. Classical memory of the noise is described by a hidden nuisance $\nu(t)$, and a bound on the joint information about $\theta(t)$ and $\nu(t)$ gives the bound on $\theta(t)$. When $\nu(t)$ enters like the signal, it adds to the effective record (Eq.~\eqref{eq:Jeff}). The bounding model is a tool to compute the bound, not a description of the sensor. \textbf{c)}~The three tasks for a simulated Ornstein--Uhlenbeck signal (black), observed as in \textbf{b} (green dots) up to the present (dotted line). Filtering estimates the present value from the data up to the present (red), smoothing estimates past values using also the data recorded later (blue), and prediction estimates future values (orange). The large dots mark one example of each task, all made with the data available at the present (bar). The shaded bands and the error bars show plus or minus one standard deviation of the error of each estimate, as given by the Kalman filter, the RTS and the predictor. Smoothing is more accurate than filtering, and the prediction error grows towards the standard deviation of the signal.}
\label{fig:scheme}
\end{figure*}

We divide time into short steps $t_k=k\,\dd t$. The signal is a stochastic process $\vec\theta(t)$ with $d$ components and values $\vec\theta_k$ at step $k$. Its prior $p(\vec\theta_{0:m})$ on the trajectory $\vec\theta_{0:m}:=(\vec\theta_0,\dots,\vec\theta_m)$ describes how it fluctuates. At each step the sensor undergoes a quantum channel $\Lambda_{\vec\theta_k}$, with Kraus operators $K_\mu^{(k)}$ that are differentiable in $\vec\theta_k$, e.g.\ the evolution over $\dd t$ under a master equation in which the signal enters the Hamiltonian. We allow the most general strategy (Fig.~\ref{fig:scheme}a), which may use ancillas entangled with the probe, any control and feedback between the steps, and any final measurement. Such a strategy is described by a quantum comb $\mathcal C$ acting on the sequence of channels~\cite{kurdzialek2023using} (Methods). It is fixed in advance and may depend on the prior and, through feedback, on past outcomes, but not on the unknown values of the signal. Given the record $\vec y_{0:n}$ produced by the comb up to step $n$, we denote by $\est{\vec\theta}_{\ell|n}$ an estimator of the signal at step $\ell$. This is filtering for $\ell=n$, smoothing for $\ell<n$ and prediction for $\ell>n$ (Fig.~\ref{fig:scheme}c).

For any estimator, the error covariance obeys a BCRB, the Van Trees inequality~\cite{trees_detection_2001}, applied to the whole trajectory,
\begin{equation}
\begin{aligned}
\cov(\est{\vec\theta}_{\ell|n})&\mathrel{:=}\expect\big[(\est{\vec\theta}_{\ell|n}-\vec\theta_\ell)(\est{\vec\theta}_{\ell|n}-\vec\theta_\ell)^{\TT}\big]\ge\\
&\ge\big[\mat J^{-1}\big]_{\ell\ell},\\
\mat J&:=\mat J^P+\big(\mat J^D_{\mathcal C}\oplus\mat 0\big),
\end{aligned}
\label{eq:bcrb}%
\end{equation}
where $[\mat X]_{\ell\ell}$ is the $d\times d$ block of step $\ell$, the trajectory runs up to $m=\max(\ell,n)$ and $\expect$ averages over the joint distribution $p(\vec\theta_{0:m},\vec y_{0:n})$ of the trajectory and the record (Methods).
Here $\mat J^P$ (prior) and $\mat J^D_{\mathcal C}$ (data) are the Fisher information matrices of $p(\vec\theta_{0:m})$ and of the measurement record about $\vec\theta_{0:n}$ (averaged over the prior). The zero block covers the steps after $n$, which have no data. We assume that this joint distribution is regular enough for the bound to hold, which excludes, e.g., signals that jump at random times or take discrete values.

Only $\mat J^D_{\mathcal C}$ depends on the strategy, i.e.\ on the comb $\mathcal C$. For a fixed trajectory, it is bounded by the quantum Fisher information matrix of the state produced by the comb. Its supremum over combs along each direction of the trajectory, the process quantum Fisher information, is in general intractable. We first derive a computable bound on $\mat J^D_{\mathcal C}$ that holds for any strategy $\mathcal C$.

\subsection*{A local information rate bounds any strategy}

For a fixed comb and trajectory, the quantum Fisher information along a direction $\vec v=(v_{k,a})$ of the trajectory, with $k$ the step and $a$ the component of the signal, is at most four times the squared norm of the derivative along $\vec v$ of any purification of the whole process. The purification is not unique, and the freedom in its choice is described by a Hermitian matrix, the gauge~\cite{fujiwara2008fibre,escher2011general,demkowicz-dobrzanski_elusive_2012}. We choose the gauge locally and linearly in $\vec v$, one Hermitian matrix $h[k]$ acting on the Kraus index of each channel, so that the bound becomes a quadratic form in $\vec v$, i.e.\ a matrix bound. For $d=1$, if at every step $k$ the local gauge makes the operator
\begin{subequations}\label{eq:beta}
\begin{align}
\hat\beta_k&:=i\sum_\mu\dot K_\mu^{(k)\dagger}K_\mu^{(k)},\\
\dot K_\mu^{(k)}&:=\partial_\theta K_\mu^{(k)}-i\sum_\nu h_{\mu\nu}[k]\,K_\nu^{(k)},
\end{align}
\end{subequations}
vanish, this matrix is block diagonal over the steps (Methods). We call such a gauge a \emph{zeroing gauge}. Inserting $\dot K_\mu^{(k)}$ gives $\hat\beta_k=\hat G_k-\sum_{\mu\nu}h_{\nu\mu}[k]\,K_\nu^{(k)\dagger}K_\mu^{(k)}$, where $\hat G_k:=i\sum_\mu\partial_\theta K_\mu^{(k)\dagger}K_\mu^{(k)}$ is the Hermitian generator of the signal at step $k$. A zeroing gauge therefore exists if and only if
\begin{equation}
\hat G_k\ \in\ \mathrm{span}_{\mathbb C}\big\{K_\mu^{(k)\dagger}K_\nu^{(k)}\big\}_{\mu,\nu}.
\label{eq:zeroing}
\end{equation}
For a static parameter, this is the condition under which the information grows at most linearly with the number of uses of the channel, even with error correction, fast control and noiseless ancillas~\cite{demkowicz-dobrzanski_elusive_2012,demkowicz2017adaptive,zhou2018achieving,zhou2021asymptotic}. For $d>1$, Eq.~\eqref{eq:zeroing} must hold for the generator of each component~\cite{albarelli2022probe} (Methods). 

\begin{theorem}[Bound on tracking errors]\label{thm:main}
Let the channels be independent once the trajectory is fixed, with the channel at step $k$ depending only on $\vec\theta_k$, let the zeroing condition~\eqref{eq:zeroing} hold at every step, and let the prior and the record satisfy the regularity conditions of~\eqref{eq:bcrb}. Then, for any comb $\mathcal C$ and any estimator,
\begin{subequations}\label{eq:finalbound}
\begin{align}
\cov(\est{\vec\theta}_{\ell|n})&\ge\big[\mat J^{-1}\big]_{\ell\ell}\ge\big[(\mat J^\uparrow)^{-1}\big]_{\ell\ell}=:\big(\mat J^\uparrow_{\ell|n}\big)^{-1},\\
\mat J^\uparrow&:=\mat J^P+\Big(\bigoplus_{k=0}^{n}\mat J^{Q}_k\oplus\mat 0\Big),
\end{align}
\end{subequations}
where $\mat J^{Q}_k$ is the prior average of the local information of step $k$. For a scalar signal, the local information is
\begin{equation}
F^{Q}[k]:=4\min_{h[k]:\,\hat\beta_k=0}\Big\|\sum_\mu\dot K_\mu^{(k)\dagger}\dot K_\mu^{(k)}\Big\|,
\label{eq:Fup}
\end{equation}
and, for a given comb, the bound also holds with $F^{Q}[k]$ replaced by
\begin{subequations}\label{eq:FCup}
\begin{align}
F^{Q}_{\mathcal C}[k]&:=4\min_{h[k]:\,\hat\beta_k=0}\Tr\Big[\rho_k\sum_\mu\dot K_\mu^{(k)\dagger}\dot K_\mu^{(k)}\Big]\le\\
&\le F^{Q}[k],
\end{align}
\end{subequations}
where $\rho_k$ is the state of the probe when it enters the channel at step $k$, averaged over the earlier measurement outcomes. For a given class of combs, $\mat J^{Q}_k$ can instead be any common upper bound on the prior average of $F^{Q}_{\mathcal C}[k]$ over the class. For $d>1$ the local information is a $d\times d$ matrix (Methods).
\end{theorem}

 Theorem~\ref{thm:main} follows from~\eqref{eq:bcrb} and a block-diagonal bound on the data information, $\mat J^D_{\mathcal C}\le\bigoplus_k\mat J^{Q}_k$, which we prove in Methods. For a static parameter it reduces to the known bounds for adaptive strategies~\cite{demkowicz2017adaptive,kurdzialek2023using}. 

The noise of each step thus limits the information gathered in that step, and entanglement with ancillas, control, feedback and coherence between steps cannot add to it. The physical content of the zeroing condition is known from static parameters. When it holds, any error-correcting code that removes the noise also removes the signal, so that the two cannot be separated~\cite{demkowicz2017adaptive,zhou2018achieving}. Under the zeroing condition, the coherent accumulation over many steps that lets the information of a noiseless sensor grow as $T^2$ with the duration $T$ of the record~\cite{tsang2011fundamental,berry2013stochastic} (Methods) is cut at every step.

The state-dependent form~\eqref{eq:FCup} is needed when the norm in~\eqref{eq:Fup} is infinite, as for a phase imprinted on light, whose generator is the unbounded photon number. With loss and a bounded photon flux it gives the finite rate of Table~\ref{tab:rates}, which Ref.~\cite{tsang2013quantum} obtained for a stationary beam in a fixed state. Our bound also covers feedback on the incoming light, a time-varying flux and filtering (see optical phase tracking below).

For continuous-time dynamics, $\dd\rho/\dd t=-i[H,\rho]+\sum_\mu\mathcal D[L_\mu]\rho$ with Lindblad (noise) operators $L_\mu$ and $\mathcal D[L]\rho=L\rho L^\dagger-\frac12\{L^\dagger L,\rho\}$, the zeroing condition becomes, to leading order in $\dd t$ (Methods),
\begin{equation}
\begin{split}
\Gamma&:=\partial_\theta H-\frac i2\sum_\mu\big(\partial_\theta L_\mu^\dagger L_\mu-L_\mu^\dagger\partial_\theta L_\mu\big)\in\\
&\in\mathrm{span}_{\mathbb C}\big\{\id,\,L_\mu,\,L_\mu^\dagger,\,L_\mu^\dagger L_\nu\big\}_{\mu,\nu}.
\end{split}
\label{eq:HLSmain}
\end{equation}
If the noise operators do not depend on the signal, $\Gamma=\partial_\theta H$ and~\eqref{eq:HLSmain} is the condition that the Hamiltonian lies in the Lindblad span~\cite{demkowicz2017adaptive,zhou2018achieving,albarelli2022probe}. Equation~\eqref{eq:HLSmain} extends this condition to time-dependent signals and signal-dependent noise operators. The local information~\eqref{eq:Fup} is then $F^Q[k]\mathrel{=}F_Q(t_k)\,\dd t+o(\dd t)$, where $F_Q$ follows from the Hamiltonian and the noise operators (Methods). Its prior average defines the \emph{fundamental information rate} $\mat J_Q(t)$, with $\mat J^{Q}_k=\mat J_Q(t_k)\,\dd t+o(\dd t)$. In all the examples below the signal is scalar and $F_Q$ does not depend on it, so that $J_Q=F_Q$.

Table~\ref{tab:rates} lists the rates for $N$ qubits measuring a fluctuating frequency, for an optical phase with loss and for a force on a mechanical oscillator. For the qubits, the rate grows linearly with $N$ for independent noise on each qubit and levels off for collective dephasing or depolarization, but not for collective relaxation.

\begin{table*}[t]
\caption{\textbf{Fundamental information rates.} Rate $J_Q$ of Theorem~\ref{thm:main}. Qubits: $N$ qubits with $H=\theta(t)\hat J_z$ (as in magnetometry), $\hat J_\alpha=\frac12\sum_i\hat\sigma_\alpha^{(i)}$ for $\alpha=x,y,z,$ and $\hat J_\mp=\hat J_x\mp i\hat J_y$, under local noise at rate $\kappa_l$ and collective noise at rate $\kappa_c$. Optical phase: expected photon flux at most $\mathcal N$ through the phase shifter, of which a fraction $\eta$ is detected. Force on an oscillator: its position $\hat x$ is probed with a fixed strength by light that induces the decoherence $\kappa\mathcal D[\hat x]$, of which a fraction $\eta$ is detected. Force on an optomechanical device, with a mechanical mode of frequency $\omega_m$ and mass $m$: viscous damping at the rate $\gamma$ by a thermal bath of occupation $n_{\rm th}\gg1$, with the operator $\hat L_{\rm th}$ of Eq.~\eqref{eq:Lth-new}. The optical readout is part of the strategy, so that only the bath sets the rate, for any detection efficiency. In these examples $J_Q=F_Q$, and the rates hold with parameters that vary in time in a known way, taken at time $t$.
Derivations in Supplementary Notes~\ref{S-sn:qubits}--\ref{S-sn:optomech}}.
\label{tab:rates}
\centering
\vspace{3pt}
\resizebox{\linewidth}{!}{\begin{tabular}{@{}lll@{}}
\toprule
Signal and sensor & Noise (Lindblad terms) & $J_Q$\\
\midrule
frequency, $N$ qubits & dephasing: $\frac{\kappa_l}2\sum_i\mathcal D[\hat\sigma_z^{(i)}]+\kappa_c\mathcal D[\hat J_z]$ & $\dfrac{1}{\kappa_c+2\kappa_l/N}$\\[10pt]
frequency, $N$ qubits & depolarization: $\frac{\kappa_l}2\sum_{i,\alpha}\mathcal D[\hat\sigma_\alpha^{(i)}]+\kappa_c\sum_\alpha\mathcal D[\hat J_\alpha]$ & $\dfrac{1}{(\kappa_c+2\kappa_l/N)\,[1+(1+R)^2/2N^2]}$$^*$\\[10pt]
frequency, $N$ qubits & relaxation or excitation: $\frac{\kappa_l}2\sum_i\mathcal D[\hat\sigma_\mp^{(i)}]+\kappa_c\mathcal D[\hat J_\mp]$ & $\dfrac{8(N-1)}{\kappa_l}+\dfrac{8}{\kappa_l+2N\kappa_c}$$^\dagger$\\[10pt]
phase, light & loss, detected fraction $\eta$ & $\dfrac{4\eta\mathcal N}{1-\eta}$\\[10pt]
force, oscillator & undetected light: $(1-\eta)\kappa\,\mathcal D[\hat x]$ & $\dfrac{1}{\hbar^2(1-\eta)\kappa}$\\[10pt]
force, optomechanical device & thermal bath: $\mathcal D[\hat L_{\rm th}]$ & $\dfrac{1}{2\hbar m\omega_m\gamma(n_{\rm th}+\frac12)}$\\
\bottomrule
\end{tabular}}
\\[4pt]
{\footnotesize $^*R=(N-1)[2\kappa_l/(2\kappa_l+N\kappa_c)]^{1/2}$. For a strong collective noise, see Supplementary Eq.~(\ref{S-eq:depolJQ}). $^\dagger J_Q=\infty$ for $\kappa_l=0$ and $N\ge2$ as a decoherence-free subspace enables quadratic information growth (Supplementary Note~\ref{S-sn:qubits}).}
\end{table*}

\subsection*{The bounding model}

The right-hand side of~\eqref{eq:finalbound} is the BCRB of any record with Fisher information $\bigoplus_k\mat J^{Q}_k$, such as the \emph{effective record} of the \emph{bounding model} (Fig.~\ref{fig:scheme}b), in which the signal is observed directly as $\vec y_k=\vec\theta_k+\vec n_k$, with independent Gaussian noise $\vec n_k$ of covariance $(\mat J^{Q}_k)^{-1}$. This model thus gives bounds valid for any quantum strategy. In the limit $\dd t\to0$ the record becomes
\begin{subequations}\label{eq:record}
\begin{align}
\vec y(t)&=\vec\theta(t)+\vec n(t),\\
\mat N_Q(t)&:=\mat J_Q(t)^{-1},\\
\expect\big[\vec n(t)\vec n(u)^{\TT}\big]&=\mat N_Q(t)\,\delta(t-u).
\end{align}
\end{subequations}
For a Gaussian signal, the conditional mean attains the bound (Methods), so that no strategy can outperform an ideal sensor that responds instantly and adds white noise of intensity $\mat N_Q(t)$. For non-Gaussian signals the bound remains valid but need not be attained, even by the ideal sensor.

In this continuum limit, let $\est{\vec\theta}(t|T)$ be an estimate of $\vec\theta(t)$ from the data up to time $T$, with error $\epsilon(t|T)=\expect\big[|\est{\vec\theta}(t|T)-\vec\theta(t)|^2\big]$. Filtering, smoothing and prediction correspond to $t=T$, $t<T$ and $t>T$, and the error of the whole trajectory per unit time, $\epsilon_W(T)=\frac1{T}\int_0^{T}\epsilon(t|T)\,\dd t$, measures how well the waveform is recovered. Theorem~\ref{thm:main} gives $\epsilon(t|T)\ge\Tr\,\mat J(t|T)^{-1}$, with $\mat J(t|T)$ the limit of $\mat J^\uparrow_{\ell|n}$ for $t_\ell=t$ and $t_n=T$. 
{For a Markovian signal (even non-Gaussian and multiparameter), each transition couples only neighbouring steps, making $\mat J^P$ block tridiagonal. With the block-diagonal data bound, so is $\mat J^\uparrow$, and $\mat J^\uparrow_{\ell|n}$ obeys exact forward and backward recursions (Methods). In the Gaussian case, $\dd\vec\theta=\mat A\vec\theta\,\dd t+\mat B\,\dd\vec W$, they reduce in the continuum limit to the Riccati equations of the Kalman filter (KF) and Rauch--Tung--Striebel smoother (RTS) for the effective record~\eqref{eq:record}~\cite{kalman1960new,RTS}.} The filtering information $\mat J_F(t):=\mat J(t|t)$ and the backward information $\mat J_B(t)$ obey
\begin{align}
\dot{\mat J}_F(t)&=\mat J_Q(t)-\mat A^{\TT}\mat J_F(t)-\mat J_F(t)\mat A-{}\nonumber\\
&-\mat J_F(t)\mat D\mat J_F(t),\label{eq:riccati}\\
-\dot{\mat J}_B(t)&=\mat J_Q(t)+\mat A^{\TT}\mat J_B(t)+\mat J_B(t)\mat A-{}\nonumber\\
&-\mat J_B(t)\mat D\mat J_B(t),\label{eq:riccatiB}
\end{align}
with the diffusion matrix $\mat D=\mat B\mat B^{\TT}$, and their sum is the smoothing information, $\mat J(t|T)=\mat J_F(t)+\mat J_B(t)$. The filtering information starts from the prior information $\mat J_F(0)$ on $\vec\theta(0)$, and the backward information, which collects the data recorded between $t$ and $T$, vanishes at $t=T$. Prediction obeys~\eqref{eq:riccati} for $t>T$, with $\mat J_Q=0$ and starting from $\mat J_F(T)$.

\begin{figure*}[t]
\centering
\includegraphics[width=\linewidth]{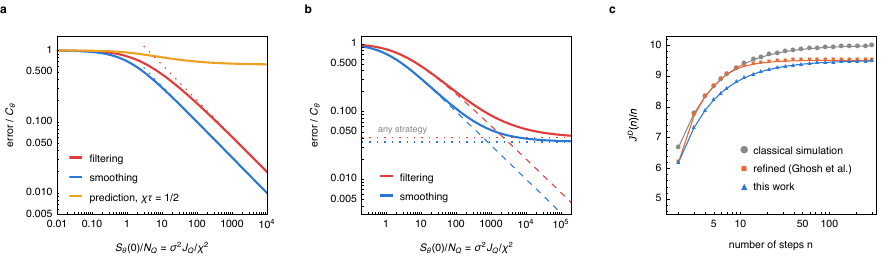}
\caption{\textbf{Limits for Ornstein--Uhlenbeck signals and noise with memory.} \textbf{a)}~Stationary bounds, Eq.~\eqref{eq:OU}, on the mean-square error of filtering (red), smoothing (blue) and prediction a time $\tau=1/(2\chi)$ ahead (orange) for an Ornstein--Uhlenbeck signal observed in the bounding model with white noise of intensity $N_Q$, relative to the signal variance $C_\theta=\sigma^2/2\chi$, versus the signal-to-noise ratio $S_\theta(0)/N_Q=\sigma^2J_Q/\chi^2$. Dotted lines, the high signal-to-noise asymptotes $\epsilon_F^Q\simeq\sigma\sqrt{N_Q}$ and $\epsilon_S^Q\simeq\sigma\sqrt{N_Q}/2$. \textbf{b)}~As in~\textbf{a}, when an Ornstein--Uhlenbeck nuisance $\nu$, of relaxation rate $\chi_\nu=20\chi$ and variance $0.05\,C_\theta$, adds noise with classical memory to the signal (solid lines). Dashed lines, the  bounds without nuisance, as in~\textbf{a}. Dotted lines, the errors set by the second bound in Eq.~\eqref{eq:Jeff}, for perfect knowledge of $s=\theta+\nu$, which no strategy can beat (Supplementary Note~5). \textbf{c)}~Static phase, $\theta_k=\theta$, under correlated Gaussian dephasing with covariance $(C_\nu)_{ij}=\sigma^2c^{|i-j|}$, $\sigma^2=0.3$ and $c=-0.5$. Upper bounds on the data information per step, $J^D(n)/n$, with $J^D(n)$ the Fisher information of the measurement record after $n$ steps averaged over the prior. Ours (blue triangles), from Eq.~\eqref{eq:Jeff} with the noise split into an uncorrelated and a correlated part, is $J_{\rm eff}/n$ with $J_{\rm eff}=\vec 1^{\TT}\mat J_{\rm eff}\vec 1$. 
The classical-simulation (grey circles) and refined (orange squares) bounds are from Ghosh et al.~\cite{ghosh_optimal_2025}.
The classical-simulation bound coincides with our looser bound in Eq.~\eqref{eq:Jeff} ($\vec 1^{\TT}C_\nu^{-1}\vec 1$), which treats all the noise as a nuisance and approaches $1/S_\nu(0)=(1-c)/[(1+c)\sigma^2]$ per step as $n$ grows.
All three bounds hold at each fixed $\theta$ (ours by Supplementary Note~\ref{S-sn:pointwise}). Since they do not depend on $\theta$, they also hold when prior-averaged.}
\label{fig:OU}
\end{figure*}

For a scalar Ornstein--Uhlenbeck signal, $\dd\theta=-\chi\theta\,\dd t+\sigma\,\dd W$, and a constant rate $J_Q$, the bounds become stationary far from the start of the record and, for smoothing, from its end,
\begin{subequations}\label{eq:OU}
\begin{align}
\epsilon_F^Q&=\frac{\sigma^2}{\chi+\zeta_Q},\qquad
\epsilon_S^Q=\frac{\sigma^2}{2\zeta_Q},\\
\epsilon_P^Q(\tau)&=C_\theta-(C_\theta-\epsilon_F^Q)\,e^{-2\chi\tau},
\end{align}
\end{subequations}
with $\zeta_Q:=\sqrt{\chi^2+\sigma^2J_Q}$, $C_\theta=\sigma^2/2\chi$ the variance of the signal and $\tau=t-T$ for prediction (Fig.~\ref{fig:OU}a, closed forms at all times in Methods). Without data all three bounds equal $C_\theta$.

These error bounds are attained by the KF and the RTS applied to the record~\eqref{eq:record} of the bounding model. Unlike for a static parameter, the errors settle to constant values, because the signal keeps fluctuating and the KF gives significant weight only to the data of the last memory time $1/\zeta_Q$ (Methods). At high signal-to-noise ratio, $\sigma^2J_Q\gg\chi^2$, they reach $\epsilon_F^Q\simeq2\epsilon_S^Q\simeq\sigma N_Q^{1/2}$, which decreases only as the square root of the rate. Smoothing combines the past with the later data and thus reduces the error of this signal at most by a factor of two. 

\subsection*{Bounds for noise with classical memory}

The results above extend from memoryless noise to noise with classical memory, whose correlations come from a hidden classical random process $\vec\nu$ (a \emph{nuisance}). Conditioned on $\vec\nu$, the channel at each step depends only on $\vec\theta_k$ and $\vec\nu_k$, as for memoryless noise. We therefore apply the same multiparameter bound of Theorem~\ref{thm:main} to $\vec\theta$ and $\vec\nu$ jointly and keep only the block of the resulting BCRB corresponding to the signal $\vec\theta$, equivalently inverting the Schur complement of the joint information matrix~\cite{trees_detection_2001} (Methods).
 The nuisance can be physical, like a slowly fluctuating field or laser phase, or an auxiliary process that reproduces the noisy dynamics exactly, for instance a random phase for correlated dephasing. Quantum memory, as in a bath that stays entangled with the probe, is not covered.

When the nuisance enters like the signal, the channels depend only on $\vec s_k=A_k\vec\theta_k+\vec\nu_k$. For independent priors on $\vec\theta$ and $\vec\nu$ and any bound $\mat J^Q_s$ on the data information about $\vec s$, the data information about the signal, with a random nuisance, obeys
\begin{subequations}\label{eq:Jeff}
\begin{align}
\mat J^D_{\mathcal C}&\le\mat J_{\rm eff}=A^{\TT}\big((\mat J^Q_s)^{-1}+(\mat J^P_\nu)^{-1}\big)^{-1}A\le\\
&\le A^{\TT}\mat J^P_\nu A,
\end{align}
\end{subequations}
with $A=\bigoplus_kA_k$ and $\mat J^P_\nu$ the prior information of the nuisance. The effective information $\mat J_{\rm eff}$ thus replaces $\bigoplus_k\mat J^{Q}_k$ in Eq.~\eqref{eq:finalbound}, so that $\cov(\est{\vec\theta})\ge(\mat J^P_\theta+\mat J_{\rm eff})^{-1}$. The second bound depends only on $A$ and the prior information of the nuisance. It corresponds to perfect knowledge of $\vec s$ and holds for any channels that depend only on $\vec s$, even without a zeroing gauge (Methods). For a Gaussian signal and nuisance, $\mat J^P_\nu=C_\nu^{-1}$, and with a zeroing gauge for $\vec s$ the bounds are those of the bounding model with the effective record $\vec y=A\vec\theta+\vec\nu+\vec n$, with Gaussian noise $\vec n$ of covariance $(\mat J^Q_s)^{-1}$. For a static phase, $\theta_k=\theta$, under correlated dephasing, treating only the correlated part of the noise as a nuisance gives a bound tighter than the refined bound of Ref.~\cite{ghosh_optimal_2025} for more than two steps (Fig.~\ref{fig:OU}c, Methods).

\subsection*{Bounds in the frequency domain}

With a stationary signal and a constant rate $J_Q$, the bounds simplify in the frequency domain. Far from the ends of the record, the Fourier components of the signal at different frequencies are uncorrelated, and independent for a Gaussian signal, with variances set by the power spectral density, or spectrum, $S_\theta(\Omega)$. A linear sensor that does not change in time, like most continuously monitored sensors in a steady state, multiplies each component by its transfer function $T(\Omega)$ and adds noise that is also uncorrelated between frequencies. For a strategy $\mathcal C$ of this kind, the record is $y_{\mathcal C}(\Omega)=T(\Omega)\theta(\Omega)+n_{\rm out}(\Omega)$, with noise spectrum $N_{\rm out}(\Omega)$. Where $T(\Omega)\ne0$, dividing by the response refers the noise to the signal, $y_{\mathcal C}(\Omega)/T(\Omega)=\theta(\Omega)+n_{\rm out}(\Omega)/T(\Omega)$, with noise spectrum $N_{\mathcal C}(\Omega)=N_{\rm out}(\Omega)/|T(\Omega)|^2$. Its square root is the sensitivity quoted in practice, e.g.\ in fT$/\sqrt{\rm Hz}$. For a Gaussian signal, smoothing then splits into separate problems, one per frequency, and since it can use the whole record, $N_{\mathcal C}$ alone characterizes the sensor. Filtering, which can use only the past, couples the frequencies and also depends on the delay of the sensor (criterion~(iii) below).

The bounding model, in contrast, does not depend on a strategy. It is the ideal sensor of Eq.~\eqref{eq:record}, which responds instantly, $T(\Omega)=1$, and adds white noise of spectrum $N_Q$.  For a scalar Gaussian signal its errors give stationary bounds that hold for any strategy, including adaptive and time-dependent ones~\cite{wiener1949extrapolation,yovits1955linear,kailath2000linear} (Methods),
\begin{subequations}\label{eq:freqbounds}
\begin{align}
\epsilon_S^Q&=\int\frac{\dd\Omega}{2\pi}\,\frac{S_\theta(\Omega) N_Q}{S_\theta(\Omega)+N_Q},\\
\epsilon_F^Q&=N_Q\int\frac{\dd\Omega}{2\pi}\,\ln\Big(1+\frac{S_\theta(\Omega)}{N_Q}\Big).
\end{align}
\end{subequations}
In~\eqref{eq:freqbounds}, components with $S_\theta(\Omega)>N_Q$ are resolved, with an error set by the floor $N_Q$, and form a \emph{resolved band} of half-width $\Delta\Omega_Q$ around the centre $\Omega_0$ of the signal spectrum (Fig.~\ref{fig:sv}a). Components below the floor are buried in the noise and add their whole variance to the error. For the Ornstein--Uhlenbeck signal, whose spectrum $S_\theta(\Omega)=\sigma^2/(\Omega^2+\chi^2)$ is Lorentzian,~\eqref{eq:freqbounds} gives~\eqref{eq:OU}, and $\Delta\Omega_Q=(\sigma^2J_Q-\chi^2)^{1/2}$. At high signal-to-noise ratio, $\Delta\Omega_Q$ approaches $\zeta_Q$, the inverse of the memory time of the KF, and $\epsilon_F^Q\simeq2\epsilon_S^Q\simeq N_Q\Delta\Omega_Q$, of the order of the noise power in the resolved band.

For stationary noise correlated in time that adds to the signal ($A_k=1$), the effective record has the noise $\nu(t)+n(t)$, with spectrum $N_Q+S_\nu(\Omega)$ in the continuum limit. Once $S_\nu$ exceeds $N_Q$ over the resolved band, a better sensor helps less and less, and the errors approach those set by the second bound in Eq.~\eqref{eq:Jeff} (Fig.~\ref{fig:OU}b).

The frequency-domain form does not require a Markovian signal. For power-law spectra, such as a Brownian phase, it gives closed-form bounds, which rule out the stochastic Heisenberg scaling of noiseless optical sensing~\cite{berry2015quantum} (Methods). 

\subsection*{Criteria for reaching the limits}
To see what a real sensor needs to reach the bounds given by the effective record~\eqref{eq:record}, consider a scalar signal in the stationary regime and a linear sensor as above, with Gaussian noise. The inverse of its noise referred to the signal, the \emph{information spectrum} (here equal to its prior average $J_{\mathcal C}(\Omega)$)
\begin{equation}
F_{\mathcal C}(\Omega)=\frac{1}{N_{\mathcal C}(\Omega)}=\frac{|T(\Omega)|^2}{N_{\rm out}(\Omega)}\ \le\ J_Q ,
\label{eq:FC}
\end{equation}
is bounded by the rate at every frequency, i.e.\ $N_{\mathcal C}(\Omega)\ge N_Q=1/J_Q$, whatever controls, ancillas or feedback are used (Methods). For a Gaussian signal, the smoothing error of the sensor is~\eqref{eq:freqbounds} with $N_{\mathcal C}$ in place of $N_Q$,
\begin{equation}
\epsilon_S^{\mathcal C}=\int\frac{\dd\Omega}{2\pi}\,\frac{S_\theta(\Omega) N_{\mathcal C}(\Omega)}{S_\theta(\Omega)+N_{\mathcal C}(\Omega)},
\label{eq:epsS}
\end{equation}
and its filtering error follows from the causal Wiener filter (Methods).

\begin{figure*}[t]
\centering
\includegraphics[width=\linewidth]{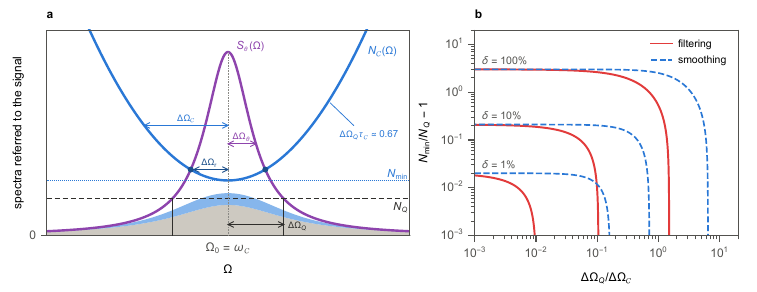}
\caption{\textbf{Criteria for tracking at the limit.} \textbf{a)}~Spectra referred to the signal (schematic) for a Lorentzian spectral line at $\Omega_0$, $S_\theta$ (purple, linewidth $\Delta\Omega_\theta$), and a resonant sensor tuned to it. The noise of the sensor, $N_{\mathcal C}=1/F_{\mathcal C}$ (blue), has its minimum $N_{\min}=1/F_{\max}$ at the centre of the pass band and reaches $2N_{\min}$ at a distance $\Delta\Omega_{\mathcal C}$ from it. No sensor can go below the floor $N_Q$ (dashed line). The bound resolves the band where $S_\theta>N_Q$, of half-width $\Delta\Omega_Q$, and the sensor resolves only the narrower band where $S_\theta>N_{\mathcal C}$, of half-width $\Delta\Omega_{\rm r}$.  The smoothing errors are proportional to the areas under $S_\theta N_Q/(S_\theta+N_Q)$ for the bound (grey) and $S_\theta N_{\mathcal C}/(S_\theta+N_{\mathcal C})$ for the sensor (grey and blue), so that the blue area is the excess error. The excess is small if $N_{\min}\simeq N_Q$ (criterion (i)) and $N_{\mathcal C}\simeq N_{\min}$ over a few $\Delta\Omega_Q$ (criterion (ii)). Filtering also needs a short delay, $\tau_{\mathcal C}\ll1/\Delta\Omega_Q$ (criterion (iii)), which the spectra do not show. For this minimum-phase sensor without latency, $\tau_{\mathcal C}=1/\Delta\Omega_{\mathcal C}$. Here $S_\theta(\Omega_0)=5N_Q$, $N_{\min}=1.5N_Q$ and the pass band is Lorentzian with $\Delta\Omega_{\mathcal C}=1.5\,\Delta\Omega_Q$, so that $\Delta\Omega_Q\tau_{\mathcal C}\simeq0.67$. Smoothing exceeds the bound by $26\%$ and filtering by $36\%$. \textbf{b)}~Relative excess over the bound, $\delta$, of filtering (red, solid lines) and smoothing (blue, dashed lines) for a signal at the centre of a Lorentzian pass band at high signal-to-noise ratio, versus $\Delta\Omega_Q/\Delta\Omega_{\mathcal C}$ and the excess noise $N_{\min}/N_Q-1$, with contours at $1\%$, $10\%$ and $100\%$ (closed forms of Supplementary Note~6, whose leading terms are Eq.~\eqref{eq:excess}). }
\label{fig:sv}
\end{figure*}

Let $F_{\max}=\max_\Omega F_{\mathcal C}(\Omega)$ be the level of the sensor, and $\epsilon^Q(F)$ the errors of the bounding model with information rate $F$, e.g.~\eqref{eq:freqbounds} replacing $N_Q$ by $1/F$. Since $F_{\mathcal C}\le F_{\max}\le J_Q$, the sensor does at best as well as a flat sensor at its level, which does at best as well as the bounding model,
\begin{equation}
\epsilon^Q(J_Q)\le\epsilon^Q(F_{\max})\le\epsilon^{\mathcal C},
\label{eq:chain}
\end{equation}
for both tasks and any signal (Methods). This chain splits the excess error into a contribution of the level and one of the shape of $F_{\mathcal C}$, and it suggests three criteria for approaching the bounds (Fig.~\ref{fig:sv}). They are guides rather than sharp conditions, which we make quantitative for Lorentzian spectra.

(i)~\emph{Level}: $F_{\max}\simeq J_Q$, i.e.\ $N_{\min}:=1/F_{\max}\simeq N_Q$. For a Lorentzian signal spectrum at high signal-to-noise ratio, the level alone increases the errors by a factor $(J_Q/F_{\max})^{1/2}$.

(ii)~\emph{Bandwidth}: the pass band of the sensor, the band of half-width $\Delta\Omega_{\mathcal C}$ where $N_{\mathcal C}(\Omega)<2N_{\min}$ (Fig.~\ref{fig:sv}a), covers a few $\Delta\Omega_Q$ on each side of the centre $\Omega_0$ of the signal spectrum. Covering the linewidth of the signal is not enough, because the bound also recovers the components in the tails of the spectrum, up to the edges of the resolved band, and a narrower sensor loses them.

(iii)~\emph{Delay}, for filtering. Causality ties the delay $\tau_{\mathcal C}$ of the sensor to its pass band. Among all sensors with the same $F_{\mathcal C}$, a minimum-phase one has the shortest delay, fixed by Bode's relation~\cite{bode1945network}, and any latency adds to it. For a pass band of fixed shape, this shortest delay is proportional to $1/\Delta\Omega_{\mathcal C}$ and equal to it
for a Lorentzian band. Smoothing can wait for the delayed information, so a narrow pass band harms it only through the information lost outside the band, criterion~(ii). Filtering cannot wait, and the signal diffuses during the delay. For an Ornstein--Uhlenbeck signal and a low-pass sensor, this adds at most $\sigma^2\tau_{\mathcal C}$ to the filtering error,
\begin{equation}
\epsilon_F^Q(F_{\max})\le\epsilon_F^{\mathcal C}\le\epsilon_F^Q(F_{\max})+\sigma^2\tau_{\mathcal C},
\label{eq:sandwich}
\end{equation}
so the excess due to the delay is negligible if $\tau_{\mathcal C}\ll1/\Delta\Omega_Q$, also for symmetric band-pass sensors (Methods).  For a minimum-phase Lorentzian pass band with $\Delta\Omega_{\mathcal C}\gg\Delta\Omega_Q$ and $F_{\max}\simeq J_Q$, the relative excesses over the bounds, $\delta=\epsilon^{\mathcal C}/\epsilon^Q(J_Q)-1$, are
\begin{subequations}\label{eq:excess}
\begin{align}
\delta_S&\simeq\frac12\Big(\frac{J_Q}{F_{\max}}-1\Big)+\frac12\Big(\frac{\Delta\Omega_Q}{\Delta\Omega_{\mathcal C}}\Big)^2,\\
\delta_F&\simeq\frac12\Big(\frac{J_Q}{F_{\max}}-1\Big)+\frac{\Delta\Omega_Q}{\Delta\Omega_{\mathcal C}},
\end{align}
\end{subequations}
so filtering needs a wider pass band than smoothing (Fig.~\ref{fig:sv}b).

A sensor thus tracks a signal close to the bound if its level is close to $J_Q$, its pass band covers the resolved band and its delay is short compared with $1/\Delta\Omega_Q$. A larger $J_Q$ widens the resolved band and makes criteria~(ii) and~(iii) more demanding. The Fisher information rate on a static parameter, $F_{\mathcal C}(0)$, is therefore neither sufficient nor necessary for tracking at the limit. Sensors designed for static parameters often integrate the signal for a long time, e.g.\ in a long Ramsey interrogation, which makes $F_{\mathcal C}(0)$ large but the pass band narrow and the response slow. A resonant sensor with a small $F_{\mathcal C}(0)$, in contrast, can track a signal at its resonance close to the limit (Supplementary Note~6).

\subsection*{Platforms and experiments against the limit}
We now apply the bounds to atomic ensembles, optical phase tracking and mechanical oscillators. For each, we evaluate the rate under realistic noise, test known strategies and, for the last two, compare published experiments with the limit. 

\paragraph*{\normalfont\itshape Atomic magnetometry.} Optical magnetometers read the Larmor precession of polarized atoms through the Faraday rotation of probe light, a quantum non-demolition measurement of a collective spin component~\cite{budker2007optical,geremia2003quantum}. We take $N$ spin-$\frac12$ atoms with collective spin $\hat{\vec J}$, polarized along $x$, whose Larmor frequency $\omega$ is the signal, $H=\omega(t)\hat J_z$, with dephasing at rates $\kappa_l$ per atom and $\kappa_c$ collectively. This noise sets the floor $N_Q=\kappa_c+2\kappa_l/N$ of Table~\ref{tab:rates}, with which our bounds reproduce the limits of Refs.~\cite{amoros-binefa_noisy_2025,amoros-binefa_tracking_2025} for a static field, $N_Q/t$, and for filtering a diffusing field (Methods). The probe light, part of the strategy, measures $\hat J_y$ with efficiency $\eta$ and a strength $M$ that sets both the information gathered and the back-action. 

\begin{figure*}[!tbp]
\centering
\includegraphics[width=\linewidth]{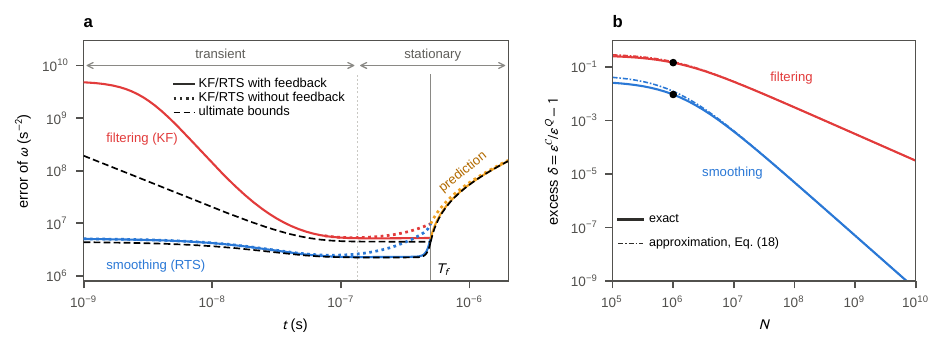}%
\caption{\label{fig:atoms}\textbf{Tracking a magnetic field with an atomic ensemble.} \textbf{a)}~Errors of the KF (red), the RTS (blue) and the prediction after the end of the record at $T_f$ (orange) for $N=10^6$, with feedback (solid) and without feedback (dotted), and the ultimate bounds (dashed). The stationary part starts after three memory times $1/\zeta_Q$. \textbf{b)}~Excess over the ultimate bounds in the stationary regime, $\delta=\epsilon^{\mathcal C}/\epsilon^Q-1$, exact (solid, Supplementary Note~7) and approximate, Eq.~\eqref{eq:excess} (dash-dotted), with dots at $N=10^6$. It levels off at small $N$, where the local dephasing dominates. Parameters of Ref.~\cite{amoros-binefa_noisy_2021} except $\chi$ and $\kappa_l$, with $M=10^5\,$s$^{-1}$, $\eta=1$, $\kappa_c=0.1\,$s$^{-1}$, $\kappa_l=5\times10^4\,$s$^{-1}$, $\sigma^2=10^{14}\,$s$^{-3}$, $\chi=10^4\,$s$^{-1}$ and $T_f=0.1/r$. %
}

\end{figure*}

For $N\gg1$ and times short compared with $1/r$, with $r=M+\kappa_c+2\kappa_l$, the spin fluctuations are Gaussian and the photocurrent is linear in the precession angle, if a feedback field compensates the estimated field~\cite{amoros-binefa_noisy_2025} (Methods). Referred to the field, its noise is $N_{\mathcal C}(\Omega)\simeq N_Q(1+\Omega^2t^{*2})$, with $t^*=1/(N\sqrt{\eta MN_Q})$. The $\Omega^2$ term is the shot noise of the probe, read on an angle that integrates the field. For any $\eta>0$ the sensor thus has the level $F_{\max}\simeq J_Q$ and the pass band $\Delta\Omega_{\mathcal C}=1/t^*$. Without feedback the back-action tilts the spin at random, and the errors move away from the bounds before the end of the record (Fig.~\ref{fig:atoms}a). By Eq.~\eqref{eq:excess}, with feedback, the stationary errors of the KF and the RTS exceed the bounds by $\delta_F\simeq\Delta\Omega_Qt^*$ and $\delta_S\simeq\frac12(\Delta\Omega_Qt^*)^2$, with $\Delta\Omega_Qt^*\simeq\sigma/[\sqrt{\eta M}\,(N\kappa_c+2\kappa_l)]$ (Fig.~\ref{fig:atoms}). The bounds are thus approached for $N\kappa_c+2\kappa_l\gg\sigma/\sqrt{\eta M}$, provided that the linear regime lasts many memory times, $r\ll\Delta\Omega_Q$. This requires many atoms if the collective noise dominates~\cite{amoros-binefa_noisy_2021}. If the local noise dominates, $\Delta\Omega_Qt^*$ no longer depends on $N$, and only a strong measurement, $M\gg\sigma^2/4\eta\kappa_l^2$, brings the sensor close to the bounds, consistent with Ref.~\cite{amoros-binefa_tracking_2025}. For Fig.~\ref{fig:atoms}, where both noises are equal at $N=10^6$, $\Delta\Omega_Qt^*=0.16$ and the KF and the RTS exceed the bounds by $15\%$ and $1\%$ (Methods). 

\paragraph*{\normalfont\itshape Optical phase tracking.} A fluctuating phase $\theta(t)$ is imprinted on a light beam by a phase shifter and estimated from the record of a detector. If the expected photon flux through the phase shifter never exceeds $\mathcal N$ and a fraction $\eta$ of these photons is detected, the fundamental rate is $J_Q=4\eta\mathcal N/(1-\eta)$ for any state of the light and any strategy (Table~\ref{tab:rates}, Methods).

Optical experiments often encode the signal on two sidebands a few megahertz from the laser frequency, to avoid technical noise at low frequencies. The beat of the sidebands makes the flux $\mathcal N(t)$ oscillate, and our bounds then hold with its maximum, $\mathcal N=\max_t\mathcal N(t)$. For the error $\epsilon_W$ of the whole waveform of a stationary signal, which for long records is the smoothing error, a corollary of Theorem~\ref{thm:main} gives a tighter bound with the time-averaged flux $\bar{\mathcal N}$. A second corollary does the same for the time-averaged filtering error of an Ornstein--Uhlenbeck signal (Methods). %

We compare this bound with three paradigmatic phase-tracking experiments. In Wheatley et al.~\cite{wheatley2010adaptive} and Yonezawa et al.~\cite{yonezawa2012quantum} the phase is an Ornstein--Uhlenbeck signal, and in Iwasawa et al.~\cite{iwasawa2013quantum} it is set by the position of a mirror driven by a random force, whose position and force are both estimated (Methods). 
For this mirror the light, not the thermal bath, sets the bound (Supplementary Note~\ref{S-sn:optical}). All three use homodyne detection with a phase lock, 
a feedback that sets the phase of the local oscillator to the filtered estimate. Wheatley et al.\ probe the phase with a coherent beam of flux $|\alpha_{\rm in}|^2$, and the other two add this beam to squeezed vacuum from an optical parametric oscillator (OPO). The rate of the record is
\begin{equation}
J_{\mathcal C}=\frac{4\eta|\alpha_{\rm in}|^2}{\bar R},\qquad \bar R=(1-\epsilon_F)R_-+\epsilon_FR_+.
\label{eq:JCexp}
\end{equation}
The numerator is the signal carried by the coherent beam. The denominator $\bar R$ is the noise of the measured quadrature, in which the residual mean-square error $\epsilon_F$ of the lock mixes the squeezed and antisqueezed levels at the detector, $R_\mp$ (Methods). 
\begin{figure*}[!tbp]
\centering
\includegraphics[width=\linewidth]{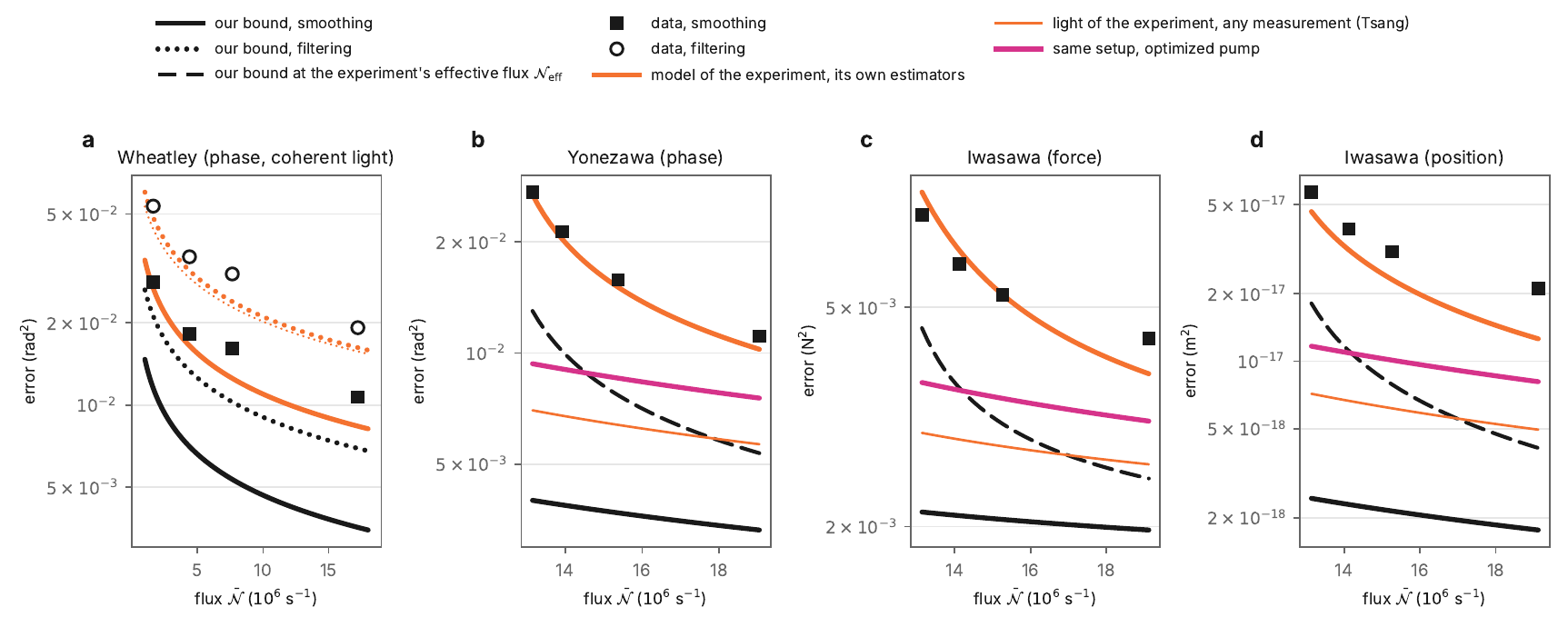}
\caption{\label{fig:exp}\textbf{Experiments against the limit.} \textbf{a)}~Filtering and smoothing errors of optical phase tracking with coherent light by Wheatley et al.~\cite{wheatley2010adaptive}. \textbf{b)}~Smoothing errors of optical phase tracking with squeezed light by Yonezawa et al.~\cite{yonezawa2012quantum}. \textbf{c)}~Smoothing errors of the force of a mirror by Iwasawa et al.~\cite{iwasawa2013quantum}. \textbf{d)}~The same for its position. All are plotted against the time-averaged photon flux $\bar{\mathcal N}$ through the phase shifter, at the efficiency of each experiment. Black solid and dotted lines are our bounds for smoothing and filtering. They hold at $\bar{\mathcal N}$ for the smoothing errors and for the time-averaged filtering errors, although the beat of the coherent sidebands modulates the flux at $10\,$MHz (Supplementary Note~\ref{S-sn:optical}). Black dashed lines are our smoothing bound at the effective flux $\mathcal N_{\rm eff}$, which counts the coherent photons and only the squeezed photons in the band resolved by the record. $\mathcal N_{\rm eff}$ is the flux of each experiment's light with its squeezed vacuum confined to this band, so the dashed lines bound this variant of the experiment and isolate the spectral mismatch of the squeezing.
Markers are the reported errors, squares for smoothing and circles for filtering. Orange lines are the model of each experiment with its own estimators (thick) and the bound of Tsang~\cite{tsang2013quantum} for its light, which holds for any measurement of that light (thin). Magenta lines keep the OPO, sidebands, flux and efficiency of each experiment and use the pump that maximizes the information rate of the record, so they can lie below the dashed lines. Values, with their error bars, in Supplementary Tables~\ref{S-tab:werrors}, \ref{S-tab:yerrors} and~\ref{S-tab:ierrors} and Supplementary Note~\ref{S-sn:optical}. }
\end{figure*}

Our criteria explain the gap between the reported errors and our bounds (Fig.~\ref{fig:exp}). The information spectrum of the record, $J_{\mathcal C}(\Omega)$, is flat with coherent light and, with squeezed light, varies only on the scale of the OPO band, more than fifteen times wider than $\Delta\Omega_Q$. The detection also responds much faster than $1/\Delta\Omega_Q$ (Supplementary Note~\ref{S-sn:optical}). The bandwidth and delay criteria therefore hold, and  the KF and the RTS attain the optimal filtering and smoothing errors of a record that is white over the resolved band, with rate $J_{\mathcal C}$. Wheatley et al.\ instead use exponential running averages, whose errors exceed the optimal ones by at most $10\%$ for filtering and $1\%$ for smoothing.

Only the level, criterion~(i), remains limiting, so the gap to our bounds is determined by the ratio $J_Q/J_{\mathcal C}$. With coherent light $\bar R=1$ and $J_{\mathcal C}=(1-\eta)J_Q$, so the loss alone sets the gap. Squeezed light lowers $\bar R$, at best to the loss floor $1-\eta$, which requires infinite squeezing and a perfect lock. Its photons, however, are taken from the coherent beam, and a lock of finite error mixes in antisqueezed noise. Eq.~\eqref{eq:JCexp} separates these costs,
\begin{equation}
\frac{J_Q}{J_{\mathcal C}}=\frac{\bar{\mathcal N}}{|\alpha_{\rm in}|^2}\;\frac{\bar R}{1-\eta},
\end{equation}
with $J_Q$ at the time-averaged flux $\bar{\mathcal N}=|\alpha_{\rm in}|^2+\mathcal N_{\rm sq}$, which counts both the coherent and the squeezed photons. The first factor, $1+\mathcal N_{\rm sq}/|\alpha_{\rm in}|^2$, is thus the photon cost of squeezing, and the second is the noise of the measured quadrature relative to the loss floor. For the Ornstein--Uhlenbeck phase at high signal-to-noise ratio, the errors then exceed our bounds by a factor of about $\sqrt{J_Q/J_{\mathcal C}}$.

In the squeezed-light experiments the first factor is large, because $\mathcal N_{\rm sq}$ counts the squeezed photons over the whole OPO band, of half width $13\,$MHz. The spectrum of the signal exceeds the noise of the current only within $\Delta\Omega_{\rm r}\le2\pi\times150\,$kHz of the sidebands at $\pm5\,$MHz (Fig.~\ref{fig:sv}a), where less than $3\%$ of these photons lie (Supplementary Note~\ref{S-sn:optical}). Following the approach of Yonezawa et al.~\cite{yonezawa2012quantum}, we isolate the cost of the unused squeezed photons by evaluating our bound at an effective flux $\mathcal N_{\rm eff}$ that excludes them (Fig.~\ref{fig:exp}). At $\mathcal N_{\rm eff}$ the reported errors lie within a factor of about two of our bound for the phase and the force and three to five times above it for the position, against two to twenty-three times at $\bar{\mathcal N}$. %

For the OPO, sidebands, flux and efficiency of each experiment, the pump trades one factor against the other. A weaker pump, hence less squeezing, maximizes $J_{\mathcal C}$ and leaves more photons in the coherent beam (magenta in Fig.~\ref{fig:exp}, Methods).  This improves on coherent light of the same flux by only $8$--$21\%$, and the errors stay $1.6$ to $4.8$ times above our bound. At fixed $\mathcal N_{\rm eff}$, instead, the pump used is close to the one that maximizes $J_{\mathcal C}$. Lowering both factors needs an OPO with a band matched to the resolved one and centred on the signal, to avoid wasting squeezed photons, and with less internal loss relative to the transmission of its output coupler, so that $R_-$ can approach the floor $1-\eta$ (Supplementary Note~\ref{S-sn:optical}). The smoothing bound of Tsang~\cite{tsang2013quantum} holds for any measurement of the light of each experiment. It also counts the phase information carried by the squeezed photons themselves, which homodyne detection does not use, so it pays less for squeezing and lies below the model. It still stays $1.3$ to $2.9$ times above ours, also at the pump that minimizes it, so neither the measurement nor the pump of these OPOs can close the gap (Supplementary Note~\ref{S-sn:optical}).

The position errors differ more from the model than the force errors. Part of this may come from the mirror resonances above about $35\,$kHz, which our model omits and which affect the position more than the force (Supplementary Note~\ref{S-sn:optical}).  

\begin{figure*}[!tbp]
\centering
\includegraphics[width=\linewidth]{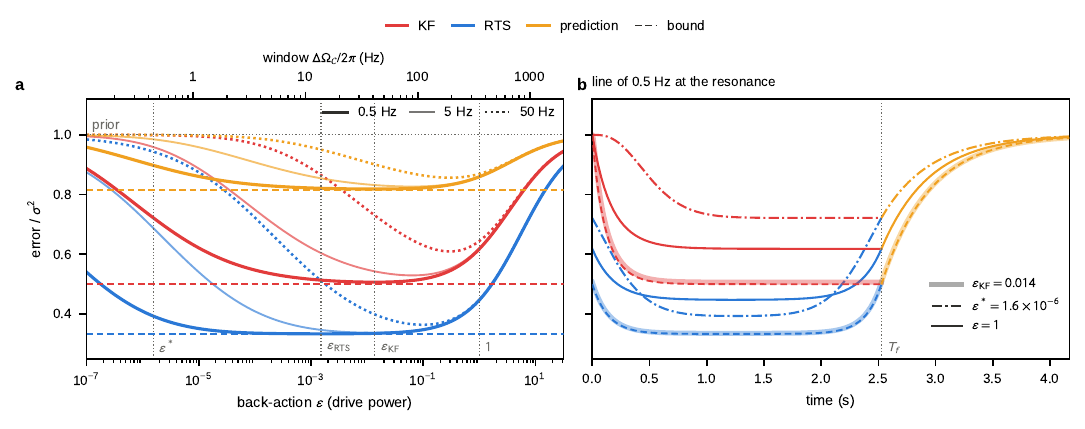}
\caption{\textbf{Tracking a force line at the resonance: the compromise set by the drive power.} The membrane of Mason et al.~\cite{mason2019continuous} is driven on resonance and read in the quadrature of its motion, the best readout at the resonance (Methods). A force line at the resonance has peak spectrum $8N_Q$ and resolved band $\Delta\Omega_Q$, the half-width over which its spectrum exceeds $N_Q$. A single power $\varepsilon$ sets both the noise level, $(1+\varepsilon)N_Q$, and the window $\Delta\Omega_{\mathcal C}=B\varepsilon^{1/2}$ within which the imprecision stays below the thermal noise (top axis, $B/2\pi=355\,$Hz). \textbf{a)}~Stationary errors of the KF (red), the RTS (blue) and the prediction a time $1/2\chi$ ahead (orange), relative to the force variance $\sigma^2$, against $\varepsilon$, for lines of $0.5\,$Hz (thick), $5\,$Hz (thin) and $50\,$Hz (dotted). Dashed: the filtering, smoothing and prediction bounds, the same for all lines in units of $\sigma^2$. Each error traces a U. At low power the window is narrower than the line and the response is slow, and at high power the noise level rises. The power that minimizes the level at a single frequency, $\varepsilon^*$, is thus far too weak for tracking. The RTS, which compensates the delay with later data, is best at a power $\varepsilon_{\rm RTS}$ nine times lower than the KF, $\varepsilon_{\rm KF}$, and stays close to its bound over a wide range of powers. Broader lines need more power and stay further from the bounds: for $50\,$Hz the best RTS remains $9\%$ above its bound. \textbf{b)}~Errors against time for the $0.5\,$Hz line, with data up to $T_f=3/\chi$, at $\varepsilon^*$ (dash-dotted), $\varepsilon_{\rm KF}$ (thick) and $\varepsilon=1$ (thin). Between the two ends the errors take the stationary values of~\textbf{a}. Near $T_f$ the RTS has no later data left and rises to the KF. After $T_f$ the prediction estimates the force from the data up to $T_f$. At $\varepsilon^*$ the window, $0.44\,$Hz, is narrower than the line, and the KF lags far behind its bound. At $\varepsilon_{\rm KF}$ the stationary errors come within $1.4\%$ of the bounds. At $\varepsilon=1$ the window is wide, but the extra back-action raises all errors.}\label{fig:force-new}
\end{figure*}

\begin{figure*}[!tbp]
\centering
\includegraphics[width=\linewidth]{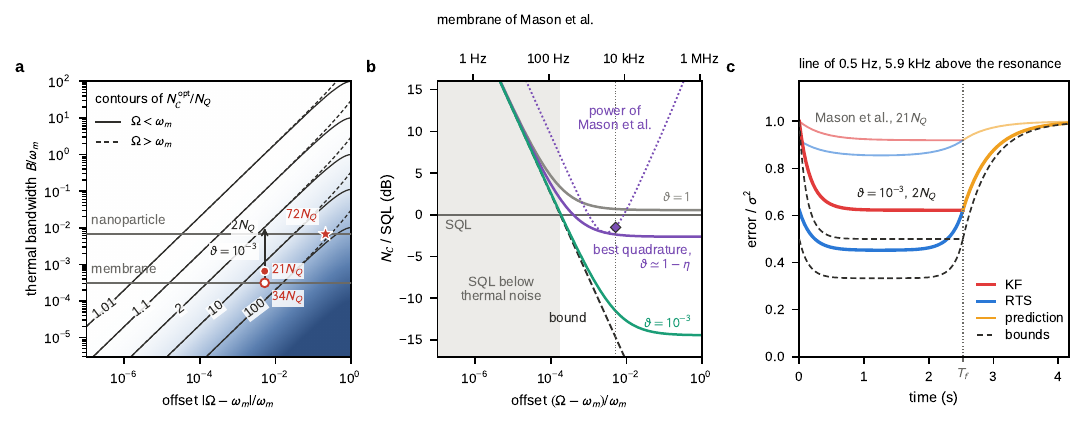}
\caption{\textbf{Tracking away from the resonance, and the SQL.} \textbf{a)}~Noise over the bound at the best power for each frequency, $N_{\mathcal C}^{\rm opt}/N_Q=1+u(\vartheta/\eta)^{1/2}$, against the offset from the resonance and the thermal bandwidth $B$, in units of $\omega_m$ (solid contours below, dashed above the resonance). In these units one map serves every device with constant $\vartheta$, each a horizontal line: the nanoparticle of Magrini et al.~\cite{magrini2021real} and the membrane of Mason et al.~\cite{mason2019continuous} (Supplementary Table~\ref{S-tab:devvalues}). The bound is approached only within an offset of order $B$ from the resonance. 
The micromirror of Wieczorek et al.~\cite{wieczorek2015optimal}, with $B/\omega_m=2.0\times10^3$ (at $\eta=1$), lies far above and stays within $0.15\%$ of its bound up to $\omega_m$ from the resonance.
 At $5.9\,$kHz above the resonance of the membrane, the quadrature of the mirror motion gives $34N_Q$ (open dot) and the quadrature chosen by Mason et al.\ $21N_Q$ at their power (dot, $17N_Q$ at the best power). A back-action evasion with $\vartheta=10^{-3}$, not yet demonstrated, would give $2N_Q$ (arrow). The star is the noise reported by Magrini et al.\ at $22\,$kHz, $1.76$ times the SQL, close to the factor $\eta^{-1/2}=1.71$ expected for the quadrature of the motion at the best power. \textbf{b)}~Noise of the membrane over the SQL, $uN_Q$, at the best power, without back-action mitigation, $\vartheta=1$ (grey), with the best quadrature at each frequency, $\vartheta\simeq1-\eta$ (purple), and with back-action evasion, $\vartheta=10^{-3}$ (green). Dotted: the best quadrature at the power of Mason et al. Diamond: the $1.5\,$dB they report. Dashed: our bound, the thermal noise alone, which falls as $1/u$ and crosses the SQL at $u=1$. Closer to the resonance (grey band) the SQL lies below the thermal noise and cannot be beaten, yet the bound is reached. Further away, the best quadrature gains at most $2.6\,$dB over the SQL, and only back-action evasion follows the bound. \textbf{c)}~Errors against time for a $0.5\,$Hz line $5.9\,$kHz above the resonance, as in Fig.~\ref{fig:force-new}b, at the working point of Mason et al.\ (thin) and with $\vartheta=10^{-3}$ (thick), which would lower the errors from $157\%$ to $36\%$ (RTS) and from $84\%$ to $25\%$ (KF) above the bounds.}
 \label{fig:offres}
\end{figure*}

\paragraph*{\normalfont\itshape Optomechanical force sensing.}
Consider a force $f(t)$ on a mirror that forms one end of a laser-driven cavity. The mirror is a mechanical mode of frequency $\omega_m$ and mass $m$, damped at rate $\gamma$ by a bath of occupation $n_{\rm th}\gg1$ at temperature $T$~\cite{aspelmeyer2014cavity}. The mechanical bath couples directly to the mirror, whereas cavity loss acts on the light. The bath alone sets the rate of Table~\ref{tab:rates}, $J_Q=1/N_Q$, with the thermal force noise $N_Q=\hbar m\omega_mD_{\rm th}\simeq2m\gamma k_BT$, where $D_{\rm th}=\gamma(2n_{\rm th}+1)$ is the thermal momentum diffusion (Methods). We compare it with three devices (Figs.~\ref{fig:force-new} and~\ref{fig:offres}).

A homodyne detector of total efficiency $\eta$ measures the light that leaves the cavity. For a strong resonant drive and a broad cavity (Methods and Supplementary Note~\ref{S-sn:optomech}), the noise referred to the force is
\begin{equation}
N_{\mathcal C}(\Omega)=N_Q\Big[1+\vartheta\varepsilon+\frac{u(\Omega)^2}{4\eta\varepsilon}\Big].
\label{eq:NCom-new}
\end{equation}
Besides the thermal noise, it contains the back-action $\varepsilon$, which grows with the drive power, and the imprecision of the readout, which falls with the power and grows with $u(\Omega)$, a measure of how weakly the mirror responds at frequency $\Omega$. The factor $\vartheta$, the fraction of back-action left by the readout (Methods), is $1$ for the quadrature that carries the mirror motion, smaller when correlations in the light cancel part of the back-action~\cite{kimble2001conversion}, and close to $0$ with back-action evasion.

At each frequency, the best power, $\varepsilon=u/2(\vartheta\eta)^{1/2}$, balances back-action and imprecision and gives the envelope $N_{\mathcal C}^{\rm opt}=[1+u(\vartheta/\eta)^{1/2}]N_Q$, for $\vartheta$ independent of the power. Back-action evasion relaxes this trade-off: the best power grows as $\vartheta^{-1/2}$ and the added noise falls as $\vartheta^{1/2}$.

The envelope reaches the bound at the resonance, where $u(\omega_m)=1/(2n_{\rm th}+1)\ll1$, but only for a single frequency and at a tiny power, $\varepsilon^*=u(\omega_m)/2(\vartheta\eta)^{1/2}$. A force line has a width, and one power serves all its frequencies. Near the resonance, Eq.~\eqref{eq:NCom-new} reads
\begin{subequations}\label{eq:window}
\begin{align}
N_{\mathcal C}(\Omega)&\simeq N_Q\Big[1+\vartheta\varepsilon+\frac{(\Omega-\omega_m)^2+\gamma^2/4}{\Delta\Omega_{\mathcal C}^2}\Big],\\
\Delta\Omega_{\mathcal C}&=B(\vartheta\varepsilon)^{1/2},
\end{align}
\end{subequations}
with the thermal bandwidth $B=D_{\rm th}(\eta/\vartheta)^{1/2}$. The power thus sets a window $\Delta\Omega_{\mathcal C}$, within which the noise stays close to the level $(1+\vartheta\varepsilon)N_Q$, and a response time $1/\Delta\Omega_{\mathcal C}$.

Tracking is then a compromise between the level, criterion~(i), and the window and response time, criteria~(ii) and~(iii) (Fig.~\ref{fig:force-new}). For the membrane of Mason et al.~\cite{mason2019continuous}, $\varepsilon^*$ leaves a window narrower than a line of $0.5\,$Hz, and a strong drive raises the noise level. In between, at the best power for filtering, all stationary errors come within $1.4\%$ of the bounds. The KF, which uses only past data, needs a wider window than the RTS, which compensates the delay with later data, and broader lines stay further from the bounds. At the best power the excess depends only on $\Delta\Omega_Q/B$ and the peak spectrum (Supplementary Fig.~\ref{S-fig:map}). At the resonance, rotating the readout phase does not help, since the correlation changes sign across $\omega_m$ (Methods). 
Away from the resonance the envelope grows, as $(1+2|\Omega-\omega_m|/B)N_Q$ nearby. In units of $\omega_m$ it depends only on the offset and on $B$, so that one map holds for all devices (Fig.~\ref{fig:offres}a).
For $B\ll\omega_m$ (Mason et al.~\cite{mason2019continuous}, Magrini et al.~\cite{magrini2021real}), the bound is approached only near the resonance. The micromirror of Wieczorek et al.~\cite{wieczorek2015optimal} ($B\gg\omega_m$) stays within $0.15\%$ {($\eta=1$)} of it up to $\omega_m$ away at optimal power (Supplementary Note~\ref{S-sn:optomech}).

Recent experiments aim at measuring below the SQL, here the noise added by a lossless position readout~\cite{kimble2001conversion,aspelmeyer2014cavity}, equal to $uN_Q$. Our bound gives another benchmark. 
Relative to the SQL, the total noise at the best power is $N_{\mathcal C}^{\rm opt}/(uN_Q)=1/u+(\vartheta/\eta)^{1/2}$, the sum of our bound, $1/u$, and the noise added by the readout.
Beating the SQL is thus neither necessary nor sufficient to reach the bound. Near the resonance, where $u<1$, the bound lies above the SQL, so that no strategy brings the total noise below the SQL there, yet the bound is reached (Fig.~\ref{fig:force-new}).

Away from the resonance the readout dominates. On one side of the resonance the correlation keeps its sign, and adjusting the measured quadrature gives $\vartheta\simeq1-\eta$, at most $[\eta/(1-\eta)]^{1/2}$ below the SQL, $2.6\,$dB for $\eta=0.77$ (Fig.~\ref{fig:offres}b). Mason et al.\ reached $1.5\,$dB, $5.9\,$kHz above the resonance, close to the $1.4\,$dB of Eq.~\eqref{eq:NCom-new} at their power. Their noise is still $21N_Q$, twenty-one times our bound, which lies $14.7\,$dB below the SQL there. Only back-action evasion brings the noise towards the bound. At $5.9\,$kHz, twice the bound would require $\vartheta\simeq\eta/u^2\approx10^{-3}$ (Fig.~\ref{fig:offres}c); a negative-mass reference needs a back-action $280$ times the thermal noise to reach it
(Supplementary Note~\ref{S-sn:optomech}). In a different setting, a negative-mass spin ensemble has reduced the back-action on a membrane by about a third~\cite{moller2017quantum}. Magrini et al.~\cite{magrini2021real} measured close to the quadrature of the motion at the best power (Fig.~\ref{fig:offres}a).

\section*{Discussion}

For noise with a zeroing gauge at every step, no strategy gathers more information on a signal than a direct observation of the signal with additive white noise of intensity $N_Q=1/J_Q$, and for Gaussian signals none tracks it better. The bounds hold for filtering, smoothing, prediction and the whole trajectory, in transient and stationary regimes, and for noise with classical but not quantum memory. They recover and extend earlier bounds for atomic magnetometers with dephasing~\cite{amoros-binefa_noisy_2021,amoros-binefa_noisy_2025,amoros-binefa_tracking_2025}, for an optical phase with loss~\cite{tsang2013quantum} and for static parameters~\cite{escher2011general,demkowicz-dobrzanski_elusive_2012}, and tighten recent bounds for correlated dephasing~\cite{ghosh_optimal_2025} at a finite number of steps.

The results give a recipe in three steps. First, check the zeroing condition~\eqref{eq:HLSmain} and compute $J_Q$. Second, solve the bounding model with a KF and an RTS, or with the frequency-domain bounds~\eqref{eq:freqbounds}. Third, compare the information spectrum of the strategy with $J_Q$. Its level, bandwidth and delay show what limits the sensor and what design can gain. In the examples, standard Kalman filtering and smoothing with at most a simple feedback approach the bounds for atomic magnetometers and resonant force sensing, whereas lossy and mismatched squeezing and the back-action keep the experiments away from them.  Improving a sensor and approaching its bound are different goals. More photons and less thermal noise lower the bound but widen the resolved band, so the sensor must become broader and faster to stay close to it.

The zeroing condition excludes only idealized noiseless sensors and non-generic noise that error correction can remove, for which the information can grow faster than linearly in time~\cite{tsang2011fundamental,berry2013stochastic,zhou2018achieving}. Where a bound for the noiseless sensor is higher than ours, as for an optical phase at small flux and high efficiency, that bound is the relevant one. The BCRB can be loose for non-Gaussian signals, in particular at low signal-to-noise ratio~\cite{trees_detection_2001}, and for several parameters no single strategy need attain the matrix bound~\cite{albarelli2022probe,albarelli2025measurement}. For local noise on many probes, known strategies reach the rate only for a static parameter and asymptotically, by spin squeezing for dephasing and by error correction with fast control in general~\cite{zhou2020optimal,zhou2021asymptotic}. Tracking asks for more:~the information must continually arrive within the memory time $1/\Delta\Omega_Q$ of the bounding model. With dephasing, continuously measured atomic ensembles meet this requirement in the linear regime (Fig.~\ref{fig:atoms}) and, as simulations suggest, beyond it~\cite{amoros-binefa_noisy_2025,amoros-binefa_tracking_2025}. 

These limits hold for any strategy and follow from the noise model of the sensor. They can serve as benchmarks and design targets for quantum sensors that track fluctuating signals.

\section*{Methods}

\subsection*{Bayesian bound for a trajectory}
Since $p(\vec\theta_{0:m},\vec y_{0:n})=p(\vec y_{0:n}|\vec\theta_{0:n})\,p(\vec\theta_{0:m})$, the Bayesian information matrix of the trajectory is the sum of the Fisher information matrix of the prior, $\mat J^P=-\expect[\nabla\nabla^{\TT}\ln p(\vec\theta_{0:m})]$, and of the data information
\begin{equation}
\mat J^D_{\mathcal C}=\int\dd\vec\theta_{0:n}\,p(\vec\theta_{0:n})\,\mat F[p(\vec y_{0:n}|\vec\theta_{0:n})],
\label{eq:JD}
\end{equation}
padded with zeros for the steps $n<k\le m$. Here $\mat F[p(\vec y|\vec\theta)]$ is the Fisher information matrix of the measurement record for a fixed trajectory. We use $\mat F$ for quantities at a fixed trajectory and $\mat J$ for their averages over the prior. Under the usual regularity conditions (differentiable densities, with the prior vanishing at the boundary of its support), the error covariance of any estimator of the trajectory, biased or not, is bounded by the inverse of this matrix~\cite{trees_detection_2001}, and the error at step $\ell$ is its block $[\cdot]_{\ell\ell}$, which gives~\eqref{eq:bcrb}. Averaging over the prior preserves the matrix order, and matrix inversion reverses it, so any data bound $\mat J^D_{\mathcal C}\le\mat J^{Q}$ gives~\eqref{eq:finalbound} with $\mat J^{Q}$ in place of $\bigoplus_k\mat J^{Q}_k$. The quantity $\mat J^\uparrow_{\ell|n}$ is the Schur complement of $\mat J^\uparrow$ on step $\ell$, i.e.\ the information on $\vec\theta_\ell$ that remains when all other steps are unknown (Supplementary Note~1).

\subsection*{Bound on the data information}
\begin{figure*}[!tbp]
\centering
\includegraphics[width=\linewidth]{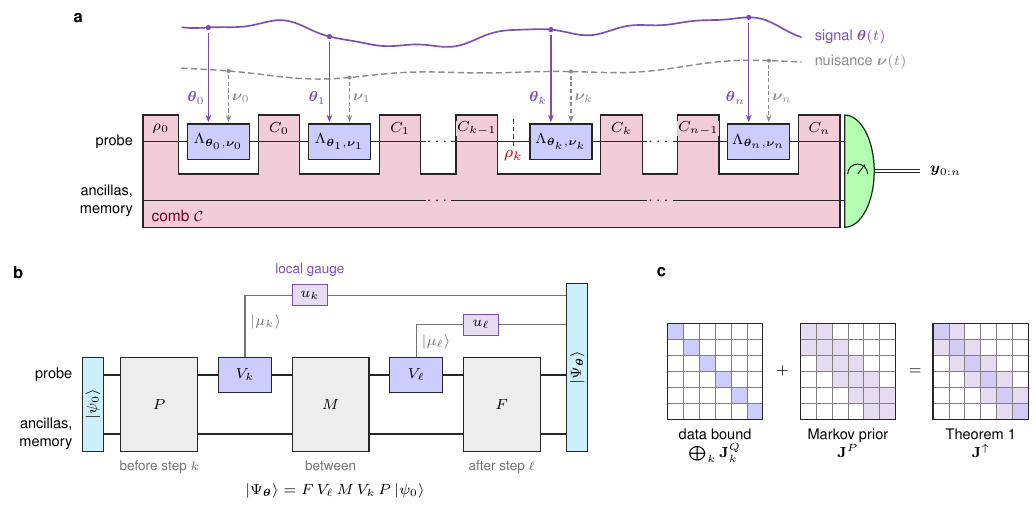}
\caption{\textbf{Strategies and the bound on the data information.} \textbf{a)}~A general strategy. At step $k$ the probe undergoes the channel $\Lambda_{\vec\theta_k,\vec\nu_k}$ (blue), which depends on the signal $\vec\theta_k$ (purple) and, for noise with classical memory, on a nuisance $\vec\nu_k$ independent of the signal (grey, dashed). All other operations form the comb $\mathcal C$ (pink), which is fixed in advance: the preparation $\rho_0$ of probe and ancillas, and the controls $C_k$, which may include measurements whose outcomes are stored in a memory and used for feedback. The final measurement (green) gives the record $\vec y_{0:n}$. The state of the probe entering step $k$, averaged over the earlier outcomes, is $\rho_k$. \textbf{b)}~Purification of the process, shown for a scalar signal. Each channel becomes an isometry, $V_k|\psi\rangle=\sum_{\mu_k}K^{(k)}_{\mu_k}|\psi\rangle|\mu_k\rangle$, which writes its Kraus index $\mu_k$ into a register that is never measured. $P$, $M$ and $F$ are the operations before step $k$, between steps $k$ and $\ell$ and after step $\ell$, written in the same way (their registers are not drawn). The Fisher information of the record is at most $4\langle\dot\Psi|\dot\Psi\rangle$, with $|\dot\Psi\rangle$ the derivative of the final state $|\Psi_{\vec\theta}\rangle$. A unitary $u_k$ on the register of step $k$ that depends on $\theta_k$ (local gauge) leaves the channel unchanged but changes this derivative, which is a sum of terms, each differentiating one step. Since $F^\dagger F=\id$, the terms that differentiate steps $k<\ell$ overlap only through $V_\ell^\dagger\dot V_\ell=\sum_\mu K^{(\ell)\dagger}_\mu\dot K^{(\ell)}_\mu=i\hat\beta_\ell$, which a zeroing gauge sets to zero. \textbf{c)}~The data bound is then block diagonal. Added to the block-tridiagonal prior information of a Markovian signal, it gives the block-tridiagonal matrix $\mat J^\uparrow$ of Theorem~\ref{thm:main}, whose blocks obey exact recursions. For Gauss--Markov signals they become, in the continuum limit, the Riccati equations of the KF and the RTS.}
\label{fig:proof}
\end{figure*}

We now prove $\mat J^D_{\mathcal C}\le\bigoplus_k\mat J^{Q}_k$. The steps follow the bounds for adaptive strategies with a static parameter~\cite{demkowicz-dobrzanski_elusive_2012,demkowicz2017adaptive,kurdzialek2023using}, applied to a trajectory with one parameter per step (Fig.~\ref{fig:proof}). Fix the comb and the trajectory. The outcomes of intermediate measurements are stored in a memory, which is part of the ancillas, so that the final state contains the whole record and feedback is included. We write each operation as an isometry. The channel of step $k$ becomes $V_k|\psi\rangle=\sum_{\mu_k}K^{(k)}_{\mu_k}|\psi\rangle|\mu_k\rangle$, which writes the Kraus index $\mu_k$ into a register that is never measured. Each control $C_k$ of the comb is written in the same way, as an isometry also denoted $C_k$. Starting from a pure state $|\psi_0\rangle$ of probe and ancillas, which for a mixed $\rho_0$ includes a reference system, the process then produces the pure state
\begin{equation}
|\Psi_{\vec\theta}\rangle=C_nV_n\,C_{n-1}V_{n-1}\cdots C_0V_0\,|\psi_0\rangle ,
\label{eq:state}
\end{equation}
with the operations in the order of Fig.~\ref{fig:proof}a. The record is obtained from it by discarding the registers and measuring. Its Fisher information along a direction $\vec v$ in the space of trajectories is therefore at most the quantum Fisher information of $|\Psi_{\vec\theta}\rangle$~\cite{braunstein1994statistical}, hence at most $4\langle\dot\Psi|\dot\Psi\rangle$, where $|\dot\Psi\rangle$ is the derivative of $|\Psi_{\vec\theta}\rangle$ along $\vec v$.

This holds for any purification, and the purification is not unique. A unitary $u_k$ on the register of step $k$ that depends on $\vec\theta_k$ leaves the channel, and hence the record, unchanged, but changes the derivative~\cite{fujiwara2008fibre,escher2011general,demkowicz-dobrzanski_elusive_2012}. We replace $V_k$ by $u_kV_k$, with $u_k=\id$ and $\partial_au_k=-ih_a[k]$ at the trajectory considered, where $\partial_a=\partial/\partial\theta^a_k$ and $h_a[k]$ is Hermitian. The derivative $\dot V^a_k=\partial_a(u_kV_k)$ is then
\begin{equation}
\begin{aligned}
\dot V^a_k|\psi\rangle&=\sum_\mu\dot K^{(a,k)}_\mu|\psi\rangle|\mu\rangle,\\
\dot K^{(a,k)}_\mu&=\partial_aK^{(k)}_\mu-i\sum_\nu h^{(a)}_{\mu\nu}[k]\,K^{(k)}_\nu .
\end{aligned}
\label{eq:scalarbound}
\end{equation}
Since the comb does not depend on the signal, and the channel at step $k$ and its gauge depend only on $\vec\theta_k$, the derivative of~\eqref{eq:state} is a sum of terms, each differentiating one step,
\begin{subequations}\label{eq:dPsi}
\begin{align}
|\dot\Psi\rangle&=\sum_{a,k}v^a_k\,|\dot\Psi^a_k\rangle,\\
|\dot\Psi^a_k\rangle&=\frac{\partial|\Psi_{\vec\theta}\rangle}{\partial\theta^a_k}=\nonumber\\
&=C_nV_n\cdots C_k\,\dot V^a_k\,C_{k-1}V_{k-1}\cdots C_0V_0\,|\psi_0\rangle .
\end{align}
\end{subequations}
Hence $4\langle\dot\Psi|\dot\Psi\rangle=\vec v^{\TT}\mat F^{Q}_{\mathcal C}\vec v$, with blocks $[\mat F^{Q}_{\mathcal C}]^{ab}_{k\ell}=4\,\mathrm{Re}\,\langle\dot\Psi^a_k|\dot\Psi^b_\ell\rangle$. Since this holds for every $\vec v$, $\mat F[p(\vec y|\vec\theta)]\le\mat F^{Q}_{\mathcal C}$ as matrices. A gauge that depended on $\vec v$ would not give a matrix bound.

For $k<\ell$, group the isometries in~\eqref{eq:state} as $|\Psi_{\vec\theta}\rangle=FV_\ell MV_kP|\psi_0\rangle$, with $P$, $M$ and $F$ the isometries before step $k$, between the two steps and after step $\ell$ (Fig.~\ref{fig:proof}b). Then $|\dot\Psi^a_k\rangle=FV_\ell M\dot V^a_kP|\psi_0\rangle$ and $|\dot\Psi^b_\ell\rangle=F\dot V^b_\ell MV_kP|\psi_0\rangle$. In each block the isometries after the later of the two steps cancel, since $F^\dagger F=\id$. The diagonal blocks are therefore
\begin{subequations}\label{eq:diagblock}
\begin{align}
\big[\mat F^{Q}_{\mathcal C}\big]^{ab}_{kk}&=4\,\mathrm{Re}\,\langle\psi_0|P^\dagger\dot V^{a\dagger}_k\dot V^b_kP|\psi_0\rangle=\\
&=4\,\mathrm{Re}\,\Tr\Big[\rho_k\sum_\mu\dot K^{(a,k)\dagger}_\mu\dot K^{(b,k)}_\mu\Big],
\end{align}
\end{subequations}
where $\rho_k$, the reduced state of the probe in $P|\psi_0\rangle$, is the state of the probe entering step $k$, averaged over the earlier outcomes. The diagonal blocks thus depend on the comb only through $\rho_k$. The blocks that couple steps $k<\ell$ contain
\begin{subequations}\label{eq:crossblock}
\begin{align}
\langle\dot\Psi^a_k|\dot\Psi^b_\ell\rangle&=\langle\psi_0|P^\dagger\dot V^{a\dagger}_kM^\dagger\big(V_\ell^\dagger\dot V^b_\ell\big)MV_kP|\psi_0\rangle,\\
V_\ell^\dagger\dot V^b_\ell&=\sum_\mu K^{(\ell)\dagger}_\mu\dot K^{(b,\ell)}_\mu=i\hat\beta_b[\ell],
\end{align}
\end{subequations}
and vanish if $\hat\beta_b[\ell]=0$. A zeroing gauge thus makes the change caused at step $\ell$ orthogonal to every state that the unperturbed step can produce, and the change caused at step $k$ reaches step $\ell$ as such a state. With a zeroing gauge at every step, $\mat F^{Q}_{\mathcal C}$ is therefore block diagonal (Fig.~\ref{fig:proof}c). Such a gauge exists if and only if~\eqref{eq:zeroing} holds, since $\hat\beta_a[k]=\hat G_a[k]-\sum_{\mu\nu}h^{(a)}_{\nu\mu}[k]K^{(k)\dagger}_\nu K^{(k)}_\mu$, where $\hat G_a[k]:=i\sum_\mu\partial_aK^{(k)\dagger}_\mu K^{(k)}_\mu$ is Hermitian. If $\hat G_a[k]=\sum_{\mu\nu}c_{\nu\mu}K^{(k)\dagger}_\nu K^{(k)}_\mu$, the Hermitian matrix $h^{(a)}[k]=(c+c^\dagger)/2$ gives $\hat\beta_a[k]=0$.

For $d=1$, each diagonal block depends only on its own gauge, which can be chosen to minimize it, and this gives~\eqref{eq:FCup}. Since $\Tr[\rho_kX]\le\|X\|$ for $X\ge0$, $F^{Q}_{\mathcal C}[k]\le F^{Q}[k]$, which does not depend on the comb. Averaging over the prior gives $\mat J^D_{\mathcal C}\le\bigoplus_k J^{Q}_k$. For $d>1$, Eq.~\eqref{eq:diagblock} gives a $d\times d$ matrix for any choice of zeroing gauges $h_a[k]$, one for each component. A comb-independent bound is any matrix $\mat F^{Q}[k]$ that exceeds it for all states $\rho_k$. Such a matrix is not unique, since a largest element need not exist in the matrix order. A simple valid choice is $d$ times the diagonal matrix of the scalar bounds of the components (Supplementary Note~2).

The state-dependent form~\eqref{eq:FCup} is needed when the norm in~\eqref{eq:Fup} is infinite, e.g.\ for a phase $\phi$ on a mode $\hat a$ followed by loss. With a fraction $\eta$ of the light transmitted, the Kraus operators are $K_r=[(1-\eta)^r/r!]^{1/2}\eta^{\hat n/2}\hat a^r e^{-i\phi\hat n}$, $r=0,1,\dots$. Using $K_r\hat n=(\hat n+r)K_r$, the gauge $h_{rr'}=-\delta_{rr'}\,r/(1-\eta)$ gives $\dot K_r=-i[\hat n-\eta r/(1-\eta)]K_r$, $\hat\beta=0$ and $\sum_r\dot K_r^\dagger\dot K_r=\eta\hat n/(1-\eta)$, which is unbounded, so that $F^Q_{\mathcal C}[k]\le4\eta\langle\hat n_k\rangle/(1-\eta)$, where $\langle\hat n_k\rangle$ is the expected number of photons that pass the phase shifter during step $k$. This is the time-local form of the bound of Refs.~\cite{escher2011general,demkowicz-dobrzanski_elusive_2012} (Supplementary Note~2). It is linear in the state, so its average over the prior and over earlier outcomes depends only on the {expected} photon number, and an expected photon flux $\mathcal N_k$ through the phase shifter during step $k$ gives $J^{Q}_k=4\eta\mathcal N_k\dd t/(1-\eta)$.

\subsection*{Lindblad dynamics and the information rate}
For the master equation of the main text, the Kraus operators of a step are $K_0=\id-(iH+\frac12\sum_\mu L_\mu^\dagger L_\mu)\dd t+O(\dd t^2)$ and $K_\mu=L_\mu\sqrt{\dd t}+O(\dd t^{3/2})$, with the signal held constant during the step. Following Ref.~\cite{demkowicz2017adaptive}, we take the gauge $h_{00}=h_0\,\dd t$, $h_{\mu0}=h_{0\mu}^*=g_\mu\sqrt{\dd t}$ and $h_{\mu\nu}=\mathfrak h_{\mu\nu}$, with $h_0$ real, $g_\mu$ complex and $\mathfrak h$ Hermitian. Then $\hat\beta=O(\dd t^2)$ if
\begin{equation}
-\Gamma=h_0\id+\sum_\mu\big(g_\mu^*L_\mu+g_\mu L_\mu^\dagger\big)+\sum_{\mu\nu}\mathfrak h_{\nu\mu}L_\nu^\dagger L_\mu,
\label{eq:HLS}
\end{equation}
with $\Gamma$ as in~\eqref{eq:HLSmain}. Such coefficients exist if and only if $\Gamma$ lies in
\begin{equation*}
\mathcal S:=\mathrm{span}_{\mathbb R}\big\{\id,\ L_\mu^{\rm H},\ iL_\mu^{\rm AH},\ (L_\mu^\dagger L_\nu)^{\rm H},\ i(L_\mu^\dagger L_\nu)^{\rm AH}\big\},
\end{equation*}
where H and AH denote Hermitian and anti-Hermitian parts. Since $\Gamma$ is Hermitian, this is~\eqref{eq:HLSmain}. With this gauge, $\sum_\mu\dot K_\mu^\dagger\dot K_\mu=\dd t\sum_\mu X_\mu^\dagger X_\mu+O(\dd t^{3/2})$, and
\begin{subequations}\label{eq:rate}
\begin{align}
F_Q&=4\min\Big\|\sum_\mu X_\mu^\dagger X_\mu\Big\|,\\
X_\mu&=g_\mu\id+\sum_\nu\mathfrak h_{\mu\nu}L_\nu+i\,\partial_\theta L_\mu,
\end{align}
\end{subequations}
where the minimum is over the coefficients that satisfy~\eqref{eq:HLS}. The terms of $\hat\beta$ of order $\dd t^2$ couple different steps with a weight of order $\dd t^{5/2}$. Over the $T/\dd t$ steps of a record of duration $T$, they add to the data bound a matrix of norm $O(T\dd t^{3/2})=o(\dd t)$, which does not change the rate (Supplementary Note~2). The rate $J_Q(t)$ is the prior average of $F_Q$ at time $t$. If the noise operators do not depend on the signal, $\Gamma=\partial_\theta H$ and~\eqref{eq:HLS} is the condition of Ref.~\cite{demkowicz2017adaptive}. If the signal enters the noise only through rates, $L_\mu=\sqrt{\kappa_\mu(\vec\theta)}\,L^0_\mu$, then $\Gamma=\partial_\theta H$ as well, and the rates change only the value of $F_Q$ through the term $i\partial_\theta L_\mu$. For $d>1$, the same holds for each component, with $\Gamma_a$ and $X^{(a)}_\mu$. The rates of Table~\ref{tab:rates} are derived directly in continuous time in Supplementary Notes~\ref{S-sn:qubits}--\ref{S-sn:optomech}. For local noise and photon loss, they recover the bounds for a static parameter of Refs.~\cite{escher2011general,demkowicz-dobrzanski_elusive_2012} in the limit of short steps.

Without the zeroing condition, the diagonal blocks of the matrix bound, the information of each step, may be only of order $\dd t^2$ for signals encoded in the Hamiltonian, but the blocks that couple pairs of steps no longer vanish. They are also of order $\dd t^2$ and carry the coherence between steps, so their number grows with its extent. If coherence lasts only a time $\tau_{\rm coh}$, each step couples to about $\tau_{\rm coh}/\dd t$ others and the information grows as $T\tau_{\rm coh}$, linearly in time. Under the zeroing condition every strategy is limited to such a linear growth. Without it, coherence can extend over the whole record, as for noiseless sensors or, for a static parameter, with error correction~\cite{zhou2018achieving,zhou2021asymptotic}. All $(T/\dd t)^2$ pairs then add up and the information can grow as $T^2$~\cite{tsang2011fundamental,berry2013stochastic}, a regime outside the present bounds.

\subsection*{Recursions and the continuous-time limit}
For a Markovian signal with prior $p(\vec\theta_{0:m})=p(\vec\theta_0)\prod_kp(\vec\theta_k|\vec\theta_{k-1})$, each transition contributes to $\mat J^P$ a block $\big(\begin{smallmatrix}\mat R_k&\mat K_k\\\mat K_k^{\TT}&\mat S_k\end{smallmatrix}\big)$ on the steps $k-1,k$, with entries $-\expect[\nabla\nabla^{\TT}\ln p(\vec\theta_k|\vec\theta_{k-1})]$. With the block-diagonal data bound of Theorem~\ref{thm:main}, the matrix $\mat J^\uparrow$ is block tridiagonal, with $[\mat J^\uparrow]_{kk}=\mat S_k+\mat R_{k+1}+\mat J^{Q}_k$ and $[\mat J^\uparrow]_{k-1,k}=\mat K_k$, and Schur complements give exact recursions for $\mat J^\uparrow_{\ell|n}$~\cite{Tichavsky},
\begin{align}
\mat J^\uparrow_{k|k}&=\mat J^{Q}_k+\mat S_k-\mat K_k^{\TT}\big(\mat R_k+\mat J^\uparrow_{k-1|k-1}\big)^{-1}\mat K_k,\label{eq:recF}\\
\mat J^\uparrow_{\ell|n}&=\mat J^\uparrow_{\ell|\ell}+\mat J^\uparrow_{B,\ell},\label{eq:recS}\\
\mat J^\uparrow_{B,\ell}&=\mat R_{\ell+1}-\mat K_{\ell+1}\big(\mat S_{\ell+1}+\mat J^{Q}_{\ell+1}+\mat J^\uparrow_{B,\ell+1}\big)^{-1}\mat K_{\ell+1}^{\TT},\nonumber
\end{align}
with $\mat J^\uparrow_{B,n}=0$. Here $\mat S_0$ is the prior information on $\vec\theta_0$. Prediction obeys~\eqref{eq:recF} with $\mat J^{Q}_k=0$ for $k>n$. For the Gauss--Markov signal of the main text, inserting the Gaussian transition density and expanding to first order in $\dd t$ turns~\eqref{eq:recF} and~\eqref{eq:recS} into~\eqref{eq:riccati} and~\eqref{eq:riccatiB} (Supplementary Note~3). For a Gaussian signal the bound is the error covariance of the conditional mean given the record~\eqref{eq:record}, since the posterior is Gaussian with inverse covariance equal to the matrix inverted in~\eqref{eq:finalbound}. For the Ornstein--Uhlenbeck signal with constant $J_Q$, the filtering information starting from $J_F(0)$ is
\begin{equation}
J_F(t)=\frac{\zeta_QJ_F(0)+[\chi J_F(0)+J_Q]\tanh(\zeta_Qt)}{\zeta_Q+[\sigma^2J_F(0)-\chi]\tanh(\zeta_Qt)},
\label{eq:OUt}
\end{equation}
prediction follows from~\eqref{eq:OUt} with $J_Q=0$, starting from $J_F(T)$, and smoothing from $J(t|T)=J_F(t)+J_B(t)$ with
\begin{equation}
J_B(t)=\frac{J_Q\tanh[\zeta_Q(T-t)]}{\zeta_Q+\chi\tanh[\zeta_Q(T-t)]}.
\label{eq:OUB}
\end{equation}
Their stationary values give~\eqref{eq:OU}. For a static parameter, $\chi=\sigma=0$, $J_F(t)=J_F(0)+J_Qt$.

In the stationary regime the KF for the record~\eqref{eq:record} predicts the signal using its relaxation dynamics, $-\chi\est\theta$, and corrects this prediction with the new data through the gain $K=\epsilon_F^QJ_Q=\zeta_Q-\chi$,
\begin{equation}
\frac{\dd\est\theta(t|t)}{\dd t}=-\chi\,\est\theta(t|t)+K\big[y(t)-\est\theta(t|t)\big].
\label{eq:kalman}
\end{equation}
Its solution, $\est\theta(t|t)=K\int_0^\infty e^{-\zeta_Q\tau}y(t-\tau)\,\dd\tau$, averages the past data with exponential weights over a memory time $1/\zeta_Q$, which balances two errors. Averaging the noise over a time $\tau_m$ leaves an error of order $N_Q/\tau_m$, and the drift of the signal adds one of order $\sigma^2\tau_m$. The sum is smallest for $\tau_m\sim(N_Q/\sigma^2)^{1/2}$, which is $1/\zeta_Q$ at high signal-to-noise ratio. The stationary forward and backward information, $J_F=(\zeta_Q+\chi)/\sigma^2$ and $J_B=(\zeta_Q-\chi)/\sigma^2$ from Eqs.~\eqref{eq:OUt} and~\eqref{eq:OUB}, give $\epsilon_F^Q/\epsilon_S^Q=2\zeta_Q/(\chi+\zeta_Q)<2$.

\subsection*{Nuisance processes and the split of correlated noise}
Let $\vec\xi=(\vec\theta,\vec\nu)$ with independent priors, so that the prior information is block diagonal, and let $\mat J^{Q}$ bound the data information of $\vec\xi$ as a full matrix. The Bayesian information matrix $\mat J$ of $\vec\xi$ is then bounded by $\mat J^\uparrow=\big(\begin{smallmatrix}\mat J^P_\theta+\mat J^{Q}_{\theta\theta}&\mat J^{Q}_{\theta\nu}\\\mat J^{Q}_{\nu\theta}&\mat J^P_\nu+\mat J^{Q}_{\nu\nu}\end{smallmatrix}\big)$, and $\cov(\est{\vec\theta})\ge\big[\mat J^{-1}\big]_{\theta\theta}\ge\big[(\mat J^\uparrow)^{-1}\big]_{\theta\theta}=(\mat J^P_\theta+\mat J_{\rm eff})^{-1}$, with
\begin{equation}
\mat J_{\rm eff}=\mat J^{Q}_{\theta\theta}-\mat J^{Q}_{\theta\nu}\big(\mat J^P_\nu+\mat J^{Q}_{\nu\nu}\big)^{-1}\mat J^{Q}_{\nu\theta}.
\label{eq:JeffGen}
\end{equation}
A bound on each block separately would not suffice, since the Schur complement is monotone only in the full matrix. If the channels depend only on $\vec s=A\vec\theta+\vec\nu$, the output of the comb depends on $\vec\xi$ only through $\vec s$, and the data information of $\vec\xi$ is bounded by $(A,\id)^{\TT}\mat J^Q_s(A,\id)$. Inserting this in~\eqref{eq:JeffGen} and using $X-X(X+Y)^{-1}X=(X^{-1}+Y^{-1})^{-1}$ gives $\mat J_{\rm eff}$ of~\eqref{eq:Jeff}. 
With $\vec\nu$ integrated out, the record's data information obeys the same bound, $\mat J^D_{\mathcal C}\le\mat J_{\rm eff}$. When $\mat J^Q_s$ is independent of $\vec s$ (as in our examples), so does its Fisher information at each fixed trajectory (Supplementary Note~\ref{S-sn:pointwise}).
 The second bound in~\eqref{eq:Jeff} also follows from data processing, since $\vec\theta\to\vec s\to\vec y$ is a Markov chain (Supplementary Note~\ref{S-sn:additive}).

The classical-simulation bound of Ref.~\cite{ghosh_optimal_2025} for a static phase with Gaussian dephasing noise of covariance $C_\nu$, $(C_\nu)_{ij}=\sigma^2c^{|i-j|}$, treats all the noise as a classical random phase, which gives $\vec 1^{\TT}C_\nu^{-1}\vec 1=[n(1-c)+2c]/[(1+c)\sigma^2]$. It is not tight even for memoryless noise ($c=0$), since dephasing with a phase variance $\sigma^2$ per step allows at most $(e^{\sigma^2}-1)^{-1}<1/\sigma^2$ per step~\cite{escher2011general,demkowicz-dobrzanski_elusive_2012,demkowicz2017adaptive, kurdzialek2023using}. Thus, following Ref.~\cite{ghosh_optimal_2025}, we split the noise uniformly as $C_\nu=\lambda\id+C_\lambda$, with $0\le\lambda\le\lambda_{\min}(C_\nu)$ so that $C_\lambda\ge0$, apply this quantum bound to the white part and treat the correlated part as a random nuisance. A static phase is the trajectory $\theta\vec 1$, so~\eqref{eq:Jeff} with $A=\id$ bounds its data information by
\begin{subequations}
\begin{align}
J_{\rm eff}&=\vec 1^{\TT}\mat J_{\rm eff}\vec 1=\vec 1^{\TT}\big[(e^\lambda-1)\id+C_\lambda\big]^{-1}\vec 1=\\
&=\min_{\vec x_1+\vec x_2=\vec 1}\Big(\frac{\vec x_1^{\TT}\vec x_1}{e^\lambda-1}+\vec x_2^{\TT}C_\lambda^{-1}\vec x_2\Big)\le\\
&\le\min_q\Big(\frac{q^2n}{e^\lambda-1}+(1-q)^2\,\vec 1^{\TT}C_\lambda^{-1}\vec 1\Big),
\end{align}
\end{subequations}
where the minimum runs over the ways of sharing the signal between the two parts at each step (Supplementary Note~\ref{S-sn:corr}). The right-hand side, with the same share $q$ at every step, is the refined bound of Ref.~\cite{ghosh_optimal_2025}, $[(e^\lambda-1)/n+(\vec 1^{\TT}C_\lambda^{-1}\vec 1)^{-1}]^{-1}$. Our bound is therefore never above it, and the two coincide when $\vec 1$ is an eigenvector of $C_\lambda$, as for $n=2$. Since $J_{\rm eff}=\vec 1^{\TT}[C_\nu+(e^\lambda-1-\lambda)\id]^{-1}\vec 1$ decreases with $\lambda$, the best split takes $\lambda=\lambda_{\min}(C_\nu)$, and our bound is the classical-simulation bound with an added white noise of variance $e^{\lambda_{\min}}-1-\lambda_{\min}$. For many steps, both split bounds tend to the asymptotic refined bound of Ref.~\cite{ghosh_optimal_2025}. Figure~\ref{fig:OU}c compares the three bounds on the data information per step versus the number of steps. Ours is the lowest for every $n>2$, with the largest gain over the refined bound, about $5\%$, for a few steps. All three bounds also hold for the Fisher information at each fixed $\theta$, ours by the pointwise result above. The same split applies to fluctuating signals, for which the best choice is again $\lambda=\lambda_{\min}(C_\nu)$, and the bound is that of the effective record with noise covariance $C_\nu+(e^{\lambda_{\min}}-1-\lambda_{\min})\id$. For short steps, as in continuous monitoring, $\lambda$ is of the order of the step and $e^\lambda-1-\lambda\simeq\lambda^2/2$ is negligible, so that the split brings no gain there and the record has the noise spectrum $N_Q+S_\nu(\Omega)$.

\subsection*{Errors of stationary linear sensors}
The block-diagonal data bound implies $\vec v^{\TT}\mat J^D_{\mathcal C}\vec v\le\int J_Q\,v(t)^2\dd t$ for any direction $v(t)$. For a stationary linear Gaussian record, the Fisher information does not depend on the trajectory, and the left-hand side is $\int\frac{\dd\Omega}{2\pi}F_{\mathcal C}(\Omega)|v(\Omega)|^2$. Directions concentrated near a frequency give~\eqref{eq:FC}. For smoothing, the optimal (non-causal Wiener) estimate is $\est\theta(\Omega)=h_{\mathcal C}(\Omega)\,y_{\mathcal C}(\Omega)/T(\Omega)$ with $h_{\mathcal C}(\Omega)=S_\theta(\Omega)/[S_\theta(\Omega)+N_{\mathcal C}(\Omega)]$, which gives~\eqref{eq:epsS}~\cite{wiener1949extrapolation,kailath2000linear}. For filtering the estimate must be causal, and the optimum follows from a Wiener--Hopf factorization. For the Ornstein--Uhlenbeck signal and a response that is minimum phase up to a latency $\tau_{\rm lat}$,
\begin{subequations}\label{eq:epsF}
\begin{align}
\epsilon_F^{\mathcal C}&=C_\theta\Big[1-e^{-2\chi\tau_{\rm lat}}\exp\big\langle\ln h_{\mathcal C}\big\rangle\Big],\\
\langle g\rangle&:=\frac{1}{C_\theta}\int\frac{\dd\Omega}{2\pi}S_\theta(\Omega)\,g(\Omega),
\end{align}
\end{subequations}
for any shape of $F_{\mathcal C}$. Causality replaces the arithmetic mean of $h_{\mathcal C}$ in~\eqref{eq:epsS} by its geometric mean. For the bounding model, $N_{\mathcal C}=N_Q$, Eq.~\eqref{eq:epsS} gives the smoothing error in~\eqref{eq:freqbounds}, and the minimum causal error of a signal in white noise gives the filtering error~\cite{yovits1955linear}. For a Gaussian signal these errors are the bounds, since the bound is then the error of the conditional mean. For $S_\theta(\Omega)=\kappa^{p-1}/|\Omega|^p$ with $p>1$, the resolved band has half-width $\Delta\Omega_Q=(\kappa^{p-1}/N_Q)^{1/p}$. Substituting $\Omega=\Delta\Omega_Q u$ in~\eqref{eq:freqbounds}, and using $\int_0^\infty\ln(1+u^{-p})\,\dd u=p\int_0^\infty\dd u/(1+u^p)=\pi/\sin(\pi/p)$, gives, for long records,
\begin{equation}
\epsilon_F^Q=\frac{N_Q\Delta\Omega_Q}{\sin(\pi/p)}=\frac{(\kappa N_Q)^{(p-1)/p}}{\sin(\pi/p)},\qquad
\epsilon_S^Q=\frac{\epsilon_F^Q}{p}.
\label{eq:powerlaw}
\end{equation}
When the rate grows linearly with a resource $R$, for example the number of probes with independent noise or the photon flux, the bounds thus fall as $R^{-(p-1)/p}$. For light with loss, coherent states already reach this scaling~\cite{berry2002adaptive,berry2013stochastic}, and noise rules out the stochastic Heisenberg scaling $\mathcal N^{-2(p-1)/(p+1)}$, which noiseless optical sensing can reach~\cite{berry2015quantum}.  The chain~\eqref{eq:chain} holds because a record with a lower noise spectrum can simulate one with a higher noise spectrum, by adding independent noise and applying the causal response $T$, so that its errors are lower for both tasks. For a low-pass sensor, the delay is
\begin{equation}
\tau_{\mathcal C}=\frac1\pi\int_0^\infty\frac{\dd\Omega}{\Omega^2}\ln\frac{F_{\max}}{F_{\mathcal C}(\Omega)}+\tau_{\rm lat},
\label{eq:bode}
\end{equation}
and for a minimum-phase Lorentzian pass band without latency, $\tau_{\mathcal C}=1/\Delta\Omega_{\mathcal C}$. Comparing the sensor with a flat sensor at its level, once without and once with its data delayed by $\tau_{\mathcal C}$, gives~\eqref{eq:sandwich}. Since $\epsilon_F^Q(F_{\max})=\sigma^2/(\chi+\zeta)$, with $\zeta=(\chi^2+\sigma^2F_{\max})^{1/2}\le\zeta_Q\simeq\Delta\Omega_Q$ at high signal-to-noise ratio, the delay raises the filtering error by at most a fraction $(\chi+\zeta)\tau_{\mathcal C}\lesssim\Delta\Omega_Q\tau_{\mathcal C}$. For symmetric band-pass sensors and signals at a carrier frequency, the same holds to leading order with the delay of the envelope. The closed forms for Lorentzian pass bands, which give~\eqref{eq:excess} and Fig.~\ref{fig:sv}b, and the worked examples are in Supplementary Note~6.

\subsection*{Atomic magnetometry}
Following Refs.~\cite{amoros-binefa_noisy_2021,amoros-binefa_noisy_2025}, the state conditioned on the photocurrent $I$ obeys $\dd\rho=-i[\omega(t)+u(t)]\,[\hat J_z,\rho]\,\dd t+\frac{\kappa_l}2\sum_i\mathcal D[\hat\sigma_z^{(i)}]\rho\,\dd t+\kappa_c\mathcal D[\hat J_z]\rho\,\dd t+M\mathcal D[\hat J_y]\rho\,\dd t+\sqrt{\eta M}\,\mathcal H[\hat J_y]\rho\,\dd W$ and $\dd I=2\eta\sqrt M\,\langle\hat J_y\rangle\,\dd t+\sqrt\eta\,\dd W$, with $\mathcal H[\hat c]\rho=\hat c\rho+\rho\hat c^\dagger-{\rm Tr}[(\hat c+\hat c^\dagger)\rho]\rho$, $\dd W$ the innovation and $u$ a feedback field. The dephasing gives the rate $J_Q=1/(\kappa_c+2\kappa_l/N)$ of Table~\ref{tab:rates} (Supplementary Note~7), and the terms in $M$ describe the probe light. Without prior information, Eq.~\eqref{eq:OUt} gives $\epsilon_F^Q(t)=N_Q/t$ for a static field, as in Ref.~\cite{amoros-binefa_noisy_2025}, and $\epsilon_F^Q(t)=\sigma N_Q^{1/2}\coth(\sigma t/N_Q^{1/2})$ for a diffusing field, $\chi=0$, as in Ref.~\cite{amoros-binefa_tracking_2025}. Local dephasing takes the state out of the symmetric subspace, and we use the co-moving Gaussian description of Ref.~\cite{amoros-binefa_noisy_2025}, which closes the equations for the moments of $\hat{\vec J}$ at second order and was checked there against the exact dynamics. For $N\gg1$ and $rt\ll1$ the mean spin is $\langle\hat J_x\rangle=Je^{-rt/2}$, with $J=N/2$ and $r=M+\kappa_c+2\kappa_l$~\cite{amoros-binefa_noisy_2025}. The field-compensating feedback $u=-\est\omega$ of Ref.~\cite{amoros-binefa_noisy_2025} keeps $\omega+u$ and $\langle\hat J_y\rangle$ small, so that the moment equations reduce to a linear model (Supplementary Note~7). For a field $\dd\omega=-\chi\omega\,\dd t+\sigma\,\dd W_\omega$ the state $x=(\langle\hat J_y\rangle,\omega)$, which the KF estimates from $I$, obeys $\dd x=Fx\,\dd t+Gu\,\dd t+B\,\dd w$ and $\dd I=Hx\,\dd t+\dd v$, with 
\begin{subequations}\label{eq:atomsmodel}
\begin{align}
F&=\begin{pmatrix}-\kappa_l&Je^{-rt/2}\\0&-\chi\end{pmatrix},\qquad G=\begin{pmatrix}Je^{-rt/2}\\0\end{pmatrix},\\
B&=\begin{pmatrix}2\sqrt{\eta M}\,V&0\\0&1\end{pmatrix},\qquad H=2\eta\sqrt M\,(1,\,0),
\end{align}
\end{subequations}
$\dd w=(\dd W,\sigma\,\dd W_\omega)^{\TT}$ and $\dd v=\sqrt\eta\,\dd W$, so that $\langle\dd w\,\dd w^{\TT}\rangle=Q\,\dd t$, $\langle\dd v^2\rangle=R\,\dd t$ and $\langle\dd w\,\dd v\rangle=S\,\dd t$, with $Q={\rm diag}(1,\sigma^2)$, $R=\eta$ and $S=(\sqrt\eta,0)^{\TT}$. The variance $V$ of $\hat J_y$ obeys $\dot V=-4\eta MV^2+\kappa_cJ^2e^{-rt}+\kappa_l N/2-2\kappa_l V$, with $V(0)=J/2$, the projection noise. We neglect the damping of $V$ and $\langle\hat J_y\rangle$ by the collective dephasing, of relative order $\kappa_ct^*$, but keep its diffusion. Within this linear model the feedback is a known input, which leaves the error covariances of the KF and the RTS unchanged. The errors of $\omega$ are therefore those of the KF and RTS of this linear model with correlated noises (Supplementary Note~4), started from the stationary variance $C_\omega=\sigma^2/2\chi$ of the field, as the bounding model (Fig.~\ref{fig:atoms}a). This model has the same innovation, hence the same statistics of the record, as a classical record of the precession angle, whose noise referred to the field is $N_{\mathcal C}=N_Q+(\Omega^2+\kappa_l^2)/(\eta MN^2)$, the form of the main text up to $\kappa_l^2t^{*2}=1.3\times10^{-7}$ for Fig.~\ref{fig:atoms} (Supplementary Note~7). For $rt\ll1$ and $\chi t^*\ll1$ the stationary errors of the KF and the RTS are then 
\begin{subequations}\label{eq:atomsclosed}
\begin{align}
\frac{\epsilon_F}{\epsilon_F^Q}&=(1+2\zeta_Qt^*)^{1/2},\\
\frac{\epsilon_S}{\epsilon_S^Q}&=\frac{1+\zeta_Qt^*}{(1+2\zeta_Qt^*)^{1/2}},
\end{align}
\end{subequations}
whose leading terms are Eq.~\eqref{eq:excess} (exact forms in Supplementary Note~7). The factors $e^{-rt/2}$ replace $t^*$ by $t^*e^{rt/2}$. Without feedback the back-action rotates the spin about $y$ by a random angle, so that $\hat J_x$, which sets the response to the field, fluctuates with a relative variance of about $(Mt)^2/2$. This adds an error of about $C_\omega(Mt)^2/2$, which for Fig.~\ref{fig:atoms} becomes comparable to $\epsilon_F^Q$ by the end of the record (Fig.~\ref{fig:atoms}a, Supplementary Note~7). 

\subsection*{Optical phase tracking: comparison with experiments}
For each experiment we take the signal model, the efficiency, the coherent fluxes and the measured squeezing levels from the original papers and their supplements (Supplementary Tables~\ref{S-tab:werrors}--\ref{S-tab:ierrors}), and read the reported errors and their error bars from the vector graphics of the original figures.

In Iwasawa et al.~\cite{iwasawa2013quantum} the phase is $\theta=gq$, with $q(\Omega)=H(\Omega)f(\Omega)$ and $H(\Omega)=1/[m(\omega_m^2-\Omega^2-i\gamma\Omega)]$, where $g$ converts the displacement $q$ of the mirror into a phase, $m$, $\omega_m$ and $\gamma$ are its effective mass, frequency and damping rate, and the force $f$ is an Ornstein--Uhlenbeck process of relaxation rate $\chi$. The bound for the mirror uses the noise spectra of Supplementary Eq.~\eqref{S-eq:Nmirror} with $J_Q$ in place of $J_{\mathcal C}$.

For the error of the whole waveform, Theorem~\ref{thm:main} gives $\epsilon_W\ge(n+1)^{-1}\Tr\,(\mat J^\uparrow)^{-1}$. This bound is convex in the local information $\bigoplus_k\mat J^{Q}_k$, since matrix inversion is operator convex, and for a stationary prior it is invariant under time shifts. 
Jensen's inequality over the shifts then replaces $\mathcal N_k$ by its time average $\bar{\mathcal N}$, exactly on a periodic window and asymptotically for long records (Supplementary Corollary~\ref{S-cor:meanflux}). This argument does not apply to filtering, whose error involves only the past, but for an Ornstein--Uhlenbeck signal a second corollary (Supplementary Corollary~\ref{S-cor:meanfluxF}) gives the same result for the time-averaged filtering error.

Every bound and strategy uses the time-averaged photon flux at the phase shifter, $\bar{\mathcal N}=|\alpha_{\rm in}|^2+\mathcal N_{\rm sq}$, where $|\alpha_{\rm in}|^2=|\alpha|^2/\eta$ is the coherent flux, $|\alpha|^2$ the detected flux and $\mathcal N_{\rm sq}$ the squeezed-photon flux across the full OPO band (Supplementary Note~\ref{S-sn:optical}). The model of each experiment, Eq.~\eqref{eq:JCexp}, uses the noise levels at the detector, $R_\mp=\eta S_\mp+1-\eta$ with $S_\mp$ the levels at the phase shifter, taken at the sideband frequency that carries the signal, and the lock error $\epsilon_F$ of its own filter, found together with $J_{\mathcal C}$ (Supplementary Eq.~\eqref{S-eq:FClock}). The lock raises the errors of the model by $5$--$12\%$ for the phase and by $1$--$3\%$ for the mirror. The effective flux $\mathcal N_{\rm eff}$ counts $|\alpha_{\rm in}|^2$ and only the squeezed photons within $\Delta\Omega_{\rm r}$ of the sidebands (Supplementary Note~\ref{S-sn:optical}). 

The magenta curves keep the OPO, the sidebands, $\bar{\mathcal N}$ and $\eta$ of each experiment and vary only the pump amplitude $\xi$, the square root of the pump power over its threshold value. The pump sets the squeezing levels and the squeezed flux, and the coherent beam carries the rest of $\bar{\mathcal N}$. We choose the $\xi$ that maximizes the rate~\eqref{eq:JCexp}. At each $\xi$ we find this rate self-consistently, as in the model, since the lock error $\epsilon_F$ depends on the rate and mixes antisqueezed noise into $\bar R$ (Supplementary Note~\ref{S-sn:optical}). Since the noise of the current is white, all filtering and smoothing errors decrease as $J_{\mathcal C}$ grows, so the same pump minimizes every plotted error. It is an optimization within the setup, not a bound. The bound of Tsang~\cite{tsang2013quantum} is evaluated for the coherent beam and the squeezed vacuum of the experiment (Supplementary Eq.~\eqref{S-eq:tsang}). %

\subsection*{Optomechanical force sensing}

\emph{Model and rate.} In the frame of the laser, $H=-\hbar\hat a^\dagger\hat a\,\Delta+\hbar\omega_m\hat b^\dagger\hat b-\hbar g_0\hat a^\dagger\hat a(\hat b+\hat b^\dagger)+H_{\rm d}-f(t)\hat x$, with $\hat a$ and $\hat b$ the annihilation operators of the cavity and mechanical modes, $\Delta=\omega_l-\omega_c$ the detuning of the laser frequency $\omega_l$ from the cavity frequency $\omega_c$, $H_{\rm d}=i\hbar(E\hat a^\dagger-E^*\hat a)$ the laser drive, of amplitude $E$, $g_0$ the single-photon coupling and $\hat x=x_{\rm zpf}(\hat b+\hat b^\dagger)$, $x_{\rm zpf}^2=\hbar/2m\omega_m$~\cite{aspelmeyer2014cavity}. With the quadratures $\hat x_m=(\hat b+\hat b^\dagger)/\sqrt2$ and $\hat p_m=-i(\hat b-\hat b^\dagger)/\sqrt2$, the signal term is $\hbar\lambda(t)\hat x_m$, with $\lambda=-\sqrt2x_{\rm zpf}f/\hbar$, and the state obeys
\begin{subequations}\label{eq:Lth-new}
\begin{align}
\frac{\dd\rho}{\dd t}&=-\frac i\hbar\Big[H+\frac{\hbar\gamma}4\{\hat x_m,\hat p_m\},\rho\Big]+{}\nonumber\\
&+\kappa\mathcal D[\hat a]\rho+\mathcal D[\hat L_{\rm th}]\rho,\\
\hat L_{\rm th}&=\sqrt{D_{\rm th}}\,\hat x_m+\frac{i\gamma}{2\sqrt{D_{\rm th}}}\,\hat p_m,
\end{align}
\end{subequations}
the master equation of quantum Brownian motion at high temperature in Lindblad form~\cite{diosi1993high}, where $\kappa$ is the decay rate of the cavity and $D_{\rm th}=\gamma(2n_{\rm th}+1)$. In the zeroing-gauge condition, neither the cavity operator nor the products $L_\nu^\dagger L_\mu$ can produce $\hat x_m$. Hence only the bath operator represents $\hat x_m=(\hat L_{\rm th}+\hat L_{\rm th}^\dagger)/2\sqrt{D_{\rm th}}$, which gives $F_Q=1/D_{\rm th}$ for $\lambda$, and $(\partial_f\lambda)^2=1/\hbar m\omega_m$ gives $J_Q=1/N_Q=1/(\hbar m\omega_mD_{\rm th})$.

\emph{Linear model and noise.} For a strong drive the dynamics and the homodyne record are linear~\cite{aspelmeyer2014cavity}, and we compute the noise referred to the force in the frequency domain (Supplementary Note~\ref{S-sn:optomech}). For a resonant drive and a broad cavity, in units of $\lambda$, that is, divided by $\hbar m\omega_m$, it is the sum of the thermal noise, the back-action, the imprecision and their correlation~\cite{kimble2001conversion,kampel2017improving,mason2019continuous},
\begin{subequations}\label{eq:NCbroad-new}
\begin{align}
N_{\mathcal C}(\Omega)&=D_{\rm th}+\frac{D_{\rm ba}}2+\frac{|V_0(\Omega)|^2}{2\eta D_{\rm ba}\cos^2\phi}-{}\nonumber\\
&-\tan\phi\,{\rm Re}\,V_0(\Omega),\\
V_0(\Omega)&=\frac{\omega_m^2-\Omega^2-i\gamma\Omega}{\omega_m},
\end{align}
\end{subequations}
where $V_0$ is the inverse response of the mirror and $\phi$ the phase of the local oscillator relative to the quadrature that carries the mirror motion. The back-action diffuses the momentum at the rate $D_{\rm ba}/2$, with $D_{\rm ba}=4g^2/\kappa$ and $g$ the effective coupling, which grows with the drive power. A detuned drive would also shift and damp the mirror without affecting $J_Q$ (see Supplementary Note~9 for the general expressions). At $\phi=0$, Eq.~\eqref{eq:NCbroad-new} is Eq.~\eqref{eq:NCom-new} with $\vartheta=1$, $u(\Omega)=|V_0(\Omega)|/D_{\rm th}$ and $\varepsilon=D_{\rm ba}/(2D_{\rm th})$, proportional to the drive power. Near the resonance, $|V_0(\Omega)|^2\simeq4(\Omega-\omega_m)^2+\gamma^2$, which gives Eq.~\eqref{eq:window}. The best phase, found by completing the square in $\tan\phi$, is $\tan\phi^*=\eta D_{\rm ba}{\rm Re}\,V_0(\Omega)/|V_0(\Omega)|^2$ and gives $\vartheta(\Omega)=1-\eta\cos^2\psi(\Omega)$, with $\cos\psi(\Omega)={\rm Re}\,V_0(\Omega)/|V_0(\Omega)|$. 
Supplementary Note~\ref{S-sn:optomech} states the validity conditions of these resonant broad-cavity expressions and shows that, for $\Delta=0$ and $\phi=0$, the envelope of Fig.~\ref{fig:offres}a holds for any $\kappa$, as for the micromirror~\cite{wieczorek2015optimal}.

\emph{Phase of the readout.} Near the resonance $ {\rm Re}\,V_0\simeq2(\omega_m-\Omega)$ changes sign, and so does the correlation term of Eq.~\eqref{eq:NCbroad-new}. A line at the resonance is read through the average of the noise at $\omega_m\pm\delta$, in which this term cancels, so that a rotated phase only raises the imprecision by $1/\cos^2\phi$. For the $0.5\,$Hz line of Fig.~\ref{fig:force-new} at $\varepsilon=0.01$, a rotation by $0.3\,$rad raises the excess of the KF from $1.37\%$ to $1.42\%$, and by $1\,$rad to $2.2\%$. At the resonance we thus read the quadrature of the mirror motion. On one side of the resonance, for $|\Omega-\omega_m|\gg\gamma$, $\cos^2\psi\simeq1$ and the best phase gives $\vartheta\simeq1-\eta$. Since $\phi^*$ depends on $\Omega$ and on the power, no fixed phase is the best over a whole band~\cite{kimble2001conversion}. The curves of Fig.~\ref{fig:offres}b take $\phi^*$ at each frequency.

\emph{Schemes that reduce the back-action.} The best phase subtracts the correlated part of the back-action from the record, except the part carried by the undetected light~\cite{kimble2001conversion}. A reference oscillator of negative mass instead keeps the back-action away from the measured variable~\cite{tsang2010coherent,tsang2012evading,polzik2015trajectories,moller2017quantum}. For a reference with $H_r/\hbar=-\omega_m(\hat x_r^2+\hat p_r^2)/2+g\,\hat x_c\hat x_r$, its own bath, of momentum diffusion $D_r$, and a response matched to that of the mirror over the band, the light reads $\hat x_m+\hat x_r$, whose equations do not contain the back-action. The back-action and the correlation then drop out, and $D_r$ adds to $D_{\rm th}$. For a broad cavity and the quadrature that carries $\hat x_m+\hat x_r$,
\begin{equation}
N_{\mathcal C}(\Omega)=D_{\rm th}+D_r+\frac{|V_0(\Omega)|^2}{2\eta D_{\rm ba}},
\label{eq:NCref}
\end{equation}
which is Eq.~\eqref{eq:NCom-new} with $\vartheta=2D_r/D_{\rm ba}=1/C_r$, with $C_r$ the quantum cooperativity of the reference. Since $C_r$ grows with the power, $\vartheta\varepsilon=D_r/D_{\rm th}$ stays fixed, and the map of Fig.~\ref{fig:offres}a, drawn for constant $\vartheta$, does not apply directly.  The bath of the reference acts only on the reference and cannot produce $\hat x_m$, so the rate $J_Q$ is unchanged.

\emph{Tracking.} We take $\lambda(t)=\lambda_c(t)\cos\omega_ft+\lambda_s(t)\sin\omega_ft$, where the quadratures are independent Ornstein--Uhlenbeck processes of relaxation rate $\chi$ and variance $\sigma^2$, $\dd\lambda_{c,s}=-\chi\lambda_{c,s}\,\dd t+\sqrt{2\chi}\,\sigma\,\dd W_{c,s}$, with peak spectrum $8N_Q$. After demodulation at $\omega_f$, $\lambda_c$ drives one quadrature of the mirror motion, which the light reads with the noise of Eq.~\eqref{eq:NCom-new}. For lines at the resonance, $\omega_f=\omega_m$, read at $\phi=0$, we use the two-state model of this quadrature and $\lambda_c$. Its stationary KF error follows from the Riccati equation, and its stationary RTS error from the Wiener smoother with the noise of Eq.~\eqref{eq:window}. The time traces of Fig.~\ref{fig:force-new}b come from the KF and the RTS~\cite{kalman1960new,RTS} of the same model, on a grid of $25\,\mu$s, starting from the stationary prior of the force, as in the bounding model, with the mirror in its thermal state. In units of $\sigma^2$, the bounds are $1/2$ for filtering, $1/3$ for smoothing and $1-1/2e$ for the prediction a time $1/2\chi$ ahead, for any width of the line. For the line $5.9\,$kHz above the resonance in Fig.~\ref{fig:offres}c, $N_{\mathcal C}$ varies by $0.13\%$ within $\pm5\,$Hz and the mirror follows the force within $27\,\mu$s, so that the errors are those of the bounding model with $N_Q$ replaced by $N_{\mathcal C}(\omega_f)$. At the best power, the excess for a line at the resonance depends only on $\Delta\Omega_Q/B$ and its peak spectrum, which gives the map of Supplementary Fig.~\ref{S-fig:map}. It holds for any constant $\vartheta$, provided that $\Delta\Omega_{\mathcal C}\gg\gamma$ (Supplementary Note~\ref{S-sn:optomech}).

\subsection*{Use of AI tools}
The project started in October 2025, and we developed its theoretical framework and results without AI tools before October 2026. From October to December 2026 we used the large language models Claude Opus 5 and 5.5 (Anthropic) to derive the refined rates for combined local and collective noise in Table~\ref{tab:rates}, to check calculations, to assist in writing code for numerical checks and figures, to search the literature, to read data from published figures and to edit the text. We did not use generative image models. The authors verified all results and take full responsibility for the content.

\backmatter

\bmhead{Data availability}
This theoretical work did not generate experimental data. The experimental values used in Figs.~\ref{fig:exp}-\ref{fig:offres} were taken from Refs.~\cite{wheatley2010adaptive,yonezawa2012quantum,iwasawa2013quantum,wieczorek2015optimal,mason2019continuous,magrini2021real} and are listed in Supplementary Tables~\ref{S-tab:werrors}--\ref{S-tab:devvalues}. The errors reported in Refs.~\cite{wheatley2010adaptive,yonezawa2012quantum,iwasawa2013quantum} and their error bars were read from the vector graphics of the published figures. The numerical results can be reproduced from the equations given in the paper and in the Supplementary Information.

\bmhead{Code availability}
The Python and Mathematica code used for the numerical results and figures is available upon request and will be deposited in a public repository on publication.

\bmhead{Supplementary information}
Supplementary Notes~\ref{S-sn:bcrb}--\ref{S-sn:optomech}, Supplementary Figures~\ref{S-fig:lorentz}--\ref{S-fig:map} and Supplementary Tables~\ref{S-tab:werrors}--\ref{S-tab:devvalues}.

\bibliographystyle{naturemag-doi}
\bibliography{nc_refs}
\makeatletter\def\@currentlabel{70}\label{LastBibItem}\makeatother

\bmhead{Acknowledgements}
E.R.-S. thanks the Institute of Physics of the Polish Academy of Sciences for its hospitality during her research stay. This work was supported by the National Science Centre, Poland under grant no. 2023/50/E/ST2/00457, by the Spanish Agencia Estatal de Investigaci\'on, project PID2022-141283NB-I00, with the support of FEDER funds, and by the Generalitat de Catalunya through the AGAUR grant 2025 SGR 00751. E.R.-S. was supported by the FI AGAUR grant Joan Or\'o (ref.\ 2024 FI-3 00410). J.C. acknowledges support from the ICREA Academia award.

\bmhead{Author contributions}
J.K. and J.C. supervised the project.
E.R.-S. performed all the calculations and numerical simulations. All authors contributed to the theoretical framework, discussed the results and wrote the manuscript.

\bmhead{AI use declaration}
{We used large language models in this work, as described in Methods. The authors take full responsibility for the content of the paper and its Supplementary Information.}

\bmhead{Competing interests}
The authors declare no competing interests.

\clearpage
\let\addcontentsline\SIaddcontentsline
\setcounter{equation}{0}\setcounter{figure}{0}\setcounter{table}{0}\setcounter{section}{0}
\renewcommand{\theequation}{S\arabic{equation}}\renewcommand{\theHequation}{S\arabic{equation}}
\renewcommand{\thefigure}{\arabic{figure}}\renewcommand{\theHfigure}{S\arabic{figure}}
\renewcommand{\thetable}{\arabic{table}}\renewcommand{\theHtable}{S\arabic{table}}
\renewcommand{\thesection}{\arabic{section}}\renewcommand{\theHsection}{S\arabic{section}}
\renewcommand{\thesubsection}{\thesection.\arabic{subsection}}\expandafter\let\csname p@subsection\endcsname\empty\renewcommand{\theHsubsection}{S\thesection.\arabic{subsection}}
\makeatletter\renewcommand{\fnum@figure}{Supplementary Figure~\thefigure}\renewcommand{\fnum@table}{Supplementary Table~\thetable}\makeatother
\onecolumngrid

\begin{center}
{\Large\bfseries Supplementary Information}\\[4pt]
{\large Ultimate limits for tracking stochastic signals with noisy quantum probes}\\[4pt]
Elisabet Roda-Salichs, Jan Ko\l{}ody\'nski and John Calsamiglia
\end{center}

\noindent The notation is that of the main text. Equation numbers with the prefix S refer to this document, and those without it to the main text. $\mat F$ denotes information matrices at a fixed trajectory and $\mat J$ their averages over the prior. 

\begin{center}\small\bfseries CONTENTS\end{center}

\twocolumngrid
\SItoc

\snote{Bayesian Cram\'er--Rao bound for a trajectory}\label{S-sn:bcrb}

\subsection{\texorpdfstring{Proof of the bound}{Proof of the bound}}
The trajectory $\vec\theta=\vec\theta_{0:m}$, with $m=\max(\ell,n)$, has $d(m+1)$ components, and the record $\vec y=\vec y_{0:n}$ contains all outcomes of the strategy, including intermediate ones. The joint density is $p(\vec y,\vec\theta)=p(\vec y|\vec\theta_{0:n})\,p(\vec\theta)$ and the joint score is $\vec s:=\nabla_{\vec\theta}\ln p(\vec y,\vec\theta)$.

\begin{lemma}[Bayesian Cram\'er--Rao bound~\citeSI{S:trees_detection_2001,S:vanTrees2007bayesian}]\label{S-lem:bcrb}
Let $p(\vec y,\vec\theta)$ be differentiable in $\vec\theta$, let $\int\partial_i[(\est\theta_j(\vec y)-\theta_j)\,p(\vec y,\vec\theta)]\,\dd\vec\theta=0$ for all $i,j$ and $\vec y$ (this holds, e.g., if the prior vanishes at the boundary of its support and the integrals converge), and let $\mat J:=\expect[\vec s\vec s^{\TT}]$ be finite and invertible. Then $\cov(\est{\vec\theta})\ge\mat J^{-1}$ for every estimator, biased or not.
\end{lemma}
\begin{proof}
Integration by parts gives $\expect[(\est\theta_j-\theta_j)s_i]=\delta_{ij}$. For any vector $\vec a$, the Cauchy--Schwarz inequality with $\vec b=\mat J^{-1}\vec a$ gives $(\vec a^{\TT}\mat J^{-1}\vec a)^2=(\expect[\vec a^{\TT}(\est{\vec\theta}-\vec\theta)\,\vec s^{\TT}\vec b])^2\le\vec a^{\TT}\cov(\est{\vec\theta})\vec a\;\vec a^{\TT}\mat J^{-1}\vec a$.
\end{proof}

Since $\vec s=\nabla\ln p(\vec y|\vec\theta_{0:n})+\nabla\ln p(\vec\theta)$ and $\expect_{\vec y|\vec\theta}[\nabla\ln p(\vec y|\vec\theta_{0:n})]=0$, the cross terms vanish and
\begin{subequations}\label{S-eq:Jsplit}
\begin{align}
\mat J&=\mat J^P+\big(\mat J^D_{\mathcal C}\oplus\mat 0\big),\\
\mat J^P&=\expect\big[\nabla\ln p(\vec\theta)\,\nabla\ln p(\vec\theta)^{\TT}\big],\\
\mat J^D_{\mathcal C}&=\expect_{\vec\theta}\,\mat F[p(\vec y|\vec\theta_{0:n})],
\end{align}
\end{subequations}
where the zero block accounts for the steps $n<k\le m$, on which the likelihood does not depend. The block of step $\ell$ of Lemma~\ref{S-lem:bcrb} is Eq.~(\ref{eq:bcrb}). If $\mat J^D_{\mathcal C}\le\mat J^{Q}$, then $\mat J\le\mat J^\uparrow:=\mat J^P+\big(\mat J^{Q}\oplus\mat 0\big)$, hence $\mat J^{-1}\ge(\mat J^\uparrow)^{-1}$ and the same order holds for every diagonal block, which gives Eq.~(\ref{eq:finalbound}).

\subsection{Meaning of \texorpdfstring{$\mat J^\uparrow_{\ell|n}$}{J}} Write $\mat J^\uparrow=\big(\begin{smallmatrix}\mat A&\mat B\\\mat B^{\TT}&\mat C\end{smallmatrix}\big)$ with $\mat A$ the block of step $\ell$. Then $\mat J^\uparrow_{\ell|n}=([(\mat J^\uparrow)^{-1}]_{\ell\ell})^{-1}=\mat A-\mat B\mat C^{-1}\mat B^{\TT}$, and 
\begin{equation}
\vec u^{\TT}\mat J^\uparrow_{\ell|n}\vec u=\min_{\vec w}\,(\vec u^{\TT},\vec w^{\TT})\,\mat J^\uparrow\begin{pmatrix}\vec u\\\vec w\end{pmatrix}.
\label{S-eq:varSchur}
\end{equation}
This is the information on $\vec\theta_\ell$ along $\vec u$ when the other steps are shifted in the least favourable way. The Bayesian information of the marginal model $p(\vec y,\vec\theta_\ell)$ is never larger. Its score is $\vec s_m=\expect[\vec s_\ell|\vec y,\vec\theta_\ell]=\expect[\vec s_\ell-\mat K\vec s_{\neg\ell}|\vec y,\vec\theta_\ell]$ for any $\mat K$, since $\expect[\vec s_{\neg\ell}|\vec y,\vec\theta_\ell]=0$, so that $\expect[\vec s_m\vec s_m^{\TT}]\le\expect[(\vec s_\ell-\mat K\vec s_{\neg\ell})(\vec s_\ell-\mat K\vec s_{\neg\ell})^{\TT}]$, whose minimum over $\mat K$ is the Schur complement. Equality holds when the residual score is a function of $(\vec y,\vec\theta_\ell)$, e.g.\ for Gaussian models.

\snote{Bound on the data information}\label{S-sn:data}

\subsection{Setting} A comb~\citeSI{S:kurdzialek2023using} starts from a state $\rho_0$ of probe and ancillas. At step $k$ the probe undergoes the channel $\Lambda_{\vec\theta_k}$, with Kraus operators $K^{(k)}_\mu$, followed by a control operation on probe and ancillas with Kraus operators $C^{(k)}_\nu$ that do not depend on the signal. Outcomes are stored in classical registers, which are part of the ancillas, so that feedback is included. Before the final measurement the state is
\begin{subequations}
\begin{align}
\rho_{\vec\theta}&=\sum_{\mathbf j}W_{\mathbf j}\rho_0W_{\mathbf j}^\dagger,\qquad \mathbf j=(\mu_0,\nu_0,\dots,\mu_n,\nu_n),\\
W_{\mathbf j}&=C^{(n)}_{\nu_n}K^{(n)}_{\mu_n}\cdots C^{(0)}_{\nu_0}K^{(0)}_{\mu_0}.
\end{align}
\end{subequations}
For a direction $\vec v$ in the space of trajectories, $\partial_{\vec v}=\sum_{a,k}v_k^a\,\partial/\partial\theta^a_k$.

\begin{lemma}[Purification bound~\citeSI{S:fujiwara2008fibre,S:escher2011general,S:demkowicz-dobrzanski_elusive_2012}]\label{S-lem:purif}
For every Hermitian matrix $H$ indexed by $\mathbf j$,
\begin{subequations}\label{S-eq:purif}
\begin{align}
\vec v^{\TT}\mat F[p(\vec y|\vec\theta)]\,\vec v&\le4\sum_{\mathbf j}\Tr\big[\rho_0\dot W_{\mathbf j}^\dagger\dot W_{\mathbf j}\big],\\
\dot W_{\mathbf j}&=\partial_{\vec v}W_{\mathbf j}-i\sum_{\mathbf j'}H_{\mathbf j\mathbf j'}W_{\mathbf j'}.
\end{align}
\end{subequations}
\end{lemma}
\begin{proof}
The Fisher information of any measurement is at most the quantum Fisher information (QFI) of $\rho_{\vec\theta}$~\citeSI{S:braunstein1994statistical}, which is at most the QFI of any purification, by monotonicity under the partial trace. For pure $\rho_0=|\psi_0\rangle\langle\psi_0|$, the states $|\Psi\rangle=(\id\otimes u)\sum_{\mathbf j}W_{\mathbf j}|\psi_0\rangle|\mathbf j\rangle_E$ purify $\rho_{\vec\theta}$ for every unitary $u$ on the environment. Choosing $u$ with $u=\id$ and $\partial_{\vec v}u=-iH$ at the trajectory considered, the pure-state QFI is $4(\langle\partial\Psi|\partial\Psi\rangle-|\langle\Psi|\partial\Psi\rangle|^2)\le4\sum_{\mathbf j}\langle\psi_0|\dot W_{\mathbf j}^\dagger\dot W_{\mathbf j}|\psi_0\rangle$. A mixed $\rho_0$ is purified with a reference system.
\end{proof}

\subsection{Local gauge and block structure} Choose $H=\sum_{a,k}v^a_k\,h_a[k]$, with $h_a[k]$ Hermitian and acting only on the index $\mu_k$. Writing $W_{\mathbf j}=F_{\mathbf f}K^{(k)}_{\mu_k}P_{\mathbf p}$, with $P_{\mathbf p}$ the operations before the channel of step $k$ and $F_{\mathbf f}$ those after it, $\dot W_{\mathbf j}=\sum_{a,k}v^a_k\,F_{\mathbf f}\dot K^{(a,k)}_{\mu_k}P_{\mathbf p}$ with
\begin{equation}
\dot K^{(a,k)}_\mu=\partial_aK^{(k)}_\mu-i\sum_\nu h^{(a)}_{\mu\nu}[k]\,K^{(k)}_\nu .
\label{S-eq:Kdot}
\end{equation}
The right-hand side of Eq.~\eqref{S-eq:purif} is then a quadratic form $\vec v^{\TT}\mat F^{Q}_{\mathcal C}\vec v$, and since the gauge does not depend on $\vec v$, $\mat F[p(\vec y|\vec\theta)]\le\mat F^{Q}_{\mathcal C}$ as matrices. The gauge may depend on the trajectory and on the comb. This is the argument of the Methods written with Kraus operators. The isometries $P$, $M$ and $F$ of Fig.~\ref{fig:proof}b have the Kraus operators $P_{\mathbf p}$, $M_{\mathbf m}$ and $F_{\mathbf f}$ used here, e.g.\ $P=\sum_{\mathbf p}P_{\mathbf p}\otimes|\mathbf p\rangle$.

\begin{lemma}[Blocks]\label{S-lem:blocks}
Let $\alpha^{ab}[k]:=\sum_\mu\dot K^{(a,k)\dagger}_\mu\dot K^{(b,k)}_\mu$, $\rho_k:=\sum_{\mathbf p}P_{\mathbf p}\rho_0P_{\mathbf p}^\dagger$, of which only the reduced state of the probe enters since $\alpha^{ab}[k]$ acts on the probe, and $\hat\beta_a[k]:=i\sum_\mu\dot K^{(a,k)\dagger}_\mu K^{(k)}_\mu$. Then $[\mat F^{Q}_{\mathcal C}]^{ab}_{kk}=4\,\mathrm{Re}\Tr[\rho_k\alpha^{ab}[k]]$, and for $k<\ell$
\begin{equation}
\big|[\mat F^{Q}_{\mathcal C}]^{ab}_{k\ell}\big|\le4\,\big(\Tr[\rho_\ell\hat\beta_b[\ell]^2]\big)^{1/2}\big(\Tr[\rho_k\alpha^{aa}[k]]\big)^{1/2}.
\label{S-eq:offdiag}
\end{equation}
\end{lemma}
\begin{proof}
For the diagonal blocks, sum over $\mathbf f$ using $\sum_{\mathbf f}F_{\mathbf f}^\dagger F_{\mathbf f}=\id$. For $k<\ell$, write $W_{\mathbf j}=F_{\mathbf f}K^{(\ell)}_{\mu_\ell}M_{\mathbf m}K^{(k)}_{\mu_k}P_{\mathbf p}$. Summing over $\mathbf f$ and then over $\mu_\ell$ leaves $\sum_\mu K^{(\ell)\dagger}_\mu\dot K^{(b,\ell)}_\mu=i\hat\beta_b[\ell]$, where we used that $\hat\beta$ is Hermitian (below). The block is $4\,\mathrm{Re}\sum_i\langle a_i|i\hat\beta_b[\ell]|b_i\rangle$ with $|a_i\rangle=M_{\mathbf m}\dot K^{(a,k)}_{\mu_k}P_{\mathbf p}|\psi_0\rangle$ and $|b_i\rangle=M_{\mathbf m}K^{(k)}_{\mu_k}P_{\mathbf p}|\psi_0\rangle$, $i=(\mathbf p,\mu_k,\mathbf m)$. The Cauchy--Schwarz inequality with $\sum_i\|\hat\beta_b[\ell]|b_i\rangle\|^2=\Tr[\rho_\ell\hat\beta_b[\ell]^2]$, since $\sum_i|b_i\rangle\langle b_i|=\rho_\ell$, and $\sum_i\||a_i\rangle\|^2=\Tr[\rho_k\alpha^{aa}[k]]$ gives Eq.~\eqref{S-eq:offdiag}.
\end{proof}

\subsection{Zeroing condition} Let $\hat G_a[k]:=i\sum_\mu\partial_aK^{(k)\dagger}_\mu K^{(k)}_\mu$. Differentiating $\sum_\mu K^\dagger_\mu K_\mu=\id$ shows that $\hat G_a[k]$ is Hermitian. Inserting Eq.~\eqref{S-eq:Kdot},
\begin{equation}
\hat\beta_a[k]=\hat G_a[k]-\sum_{\mu\nu}h^{(a)}_{\nu\mu}[k]\,K^{(k)\dagger}_\nu K^{(k)}_\mu ,
\label{S-eq:betaG}
\end{equation}
which is Hermitian as well. As $h^{(a)}[k]$ runs over the Hermitian matrices, the sum runs over all Hermitian operators in the complex span of the $K^{(k)\dagger}_\nu K^{(k)}_\mu$, since replacing the coefficients $c$ of a Hermitian $\sum_{\mu\nu}c_{\nu\mu}K^{(k)\dagger}_\nu K^{(k)}_\mu$ by $(c+c^\dagger)/2$ leaves it unchanged. A zeroing gauge, $\hat\beta_a[k]=0$, therefore exists if and only if Eq.~(\ref{eq:zeroing}) holds for component $a$.

\begin{sproposition}[Data bound]\label{S-prop:data}
Let the channels be independent once the trajectory is fixed, the channel at step $k$ depending only on $\vec\theta_k$, and let a zeroing gauge exist for every component at every step. Then, for every comb and every trajectory, $\mat F[p(\vec y|\vec\theta)]\le\bigoplus_k\mat F^{Q}_{\mathcal C}[k]$ with $[\mat F^{Q}_{\mathcal C}[k]]_{ab}=4\,\mathrm{Re}\Tr[\rho_k\alpha^{ab}[k]]$, for any choice of zeroing gauges. For $d=1$ and the minimizing gauge, $F^{Q}_{\mathcal C}[k]=4\min_{h[k]:\hat\beta_k=0}\Tr[\rho_k\alpha[k]]\le F^{Q}[k]=4\min_{h[k]:\hat\beta_k=0}\|\alpha[k]\|$. Averaging over the prior, $\mat J^D_{\mathcal C}\le\bigoplus_k\mat J^{Q}_k$, with $\mat J^{Q}_k$ the prior average of $\mat F^{Q}[k]$, or of $\mat F^{Q}_{\mathcal C}[k]$ for a given comb.
\end{sproposition}
\begin{proof}
With zeroing gauges, Lemma~\ref{S-lem:blocks} gives vanishing off-diagonal blocks. For $d=1$ each diagonal block depends only on $h[k]$, which can be chosen separately for each $k$, and $\Tr[\rho_kX]\le\|X\|$ for $X\ge0$. Averaging preserves the matrix order.
\end{proof}

For a static parameter, $\vec v=(1,\dots,1)$ gives $F\le\sum_kF^{Q}[k]$, the bound for adaptive strategies with $\hat\beta=0$~\citeSI{S:demkowicz2014using,S:demkowicz2017adaptive,S:kurdzialek2023using}. The state-dependent form contains $\rho_k$, which depends on the comb and on $\vec\theta_{0:k-1}$.

\subsection{Several parameters} For $d>1$ the block $\mat F^{Q}_{\mathcal C}[k]$ is a real part of a Gram matrix, hence positive semidefinite, with diagonal entries $4\Tr[\rho_k\alpha^{aa}[k]]\le4\|\alpha^{aa}[k]\|$. A comb-independent bound is any matrix that exceeds $\mat F^{Q}_{\mathcal C}[k]$ for all $\rho_k$. Since the set of these blocks need not have a largest element, such a bound is not unique. A valid choice follows from $\mat M\le d\,\mathrm{diag}(\mat M)$ for $\mat M\ge0$ (a zero diagonal entry of $\mat M\ge0$ makes its row and column vanish, and on the support of the diagonal the matrix $\mathrm{diag}(\mat M)^{-1/2}\mat M\,\mathrm{diag}(\mat M)^{-1/2}$ has unit diagonal, so its largest eigenvalue is at most $d$):
\begin{subequations}
\begin{align}
\mat F^{Q}[k]&=d\,\mathrm{diag}\big(F^{Q}_1[k],\dots,F^{Q}_d[k]\big),\\
F^{Q}_a[k]&=4\min_{h_a[k]:\hat\beta_a[k]=0}\|\alpha^{aa}[k]\|.
\end{align}
\end{subequations}
If only one component enters the channel, the other rows vanish (take $h_a=0$, so that $\dot K^{(a,k)}=0$), and the factor $d$ is not needed. This is the case of a resonant signal, or of a signal with a nuisance that enters as $s=A\theta+\nu$ (Supplementary Note~\ref{S-sn:memory}).

\subsection{Unbounded generators: photon loss} For a phase $\phi$ on a bosonic mode followed by loss with transmission $\eta$, the Kraus operators are $K_r=E_re^{-i\phi\hat n}$, $E_r=[(1-\eta)^r/r!]^{1/2}\eta^{\hat n/2}\hat a^r$, $r=0,1,\dots$ Since $\hat a^r\hat n=(\hat n+r)\hat a^r$, $\partial_\phi K_r=-i(\hat n+r)K_r$. The diagonal gauge $h_{rr'}=-\delta_{rr'}\,r/(1-\eta)$ gives $\dot K_r=-i[\hat n-\eta r/(1-\eta)]K_r$, and with $\sum_rE_r^\dagger\hat nE_r=\eta\hat n$ and $\sum_r rE_r^\dagger E_r=(1-\eta)\hat n$, $\hat\beta=-\sum_rK_r^\dagger[\hat n-\eta r/(1-\eta)]K_r=0$. On a Fock state $|N\rangle$, $r$ is binomial with mean $(1-\eta)N$ and variance $\eta(1-\eta)N$, and $\hat n-\eta r/(1-\eta)$ acts on the output as $N-r/(1-\eta)$, so that
\begin{subequations}\label{S-eq:loss}
\begin{align}
\sum_r\dot K_r^\dagger\dot K_r&=\sum_r K_r^\dagger\Big(\hat n-\frac{\eta r}{1-\eta}\Big)^2K_r=\frac{\eta\,\hat n}{1-\eta},\\
F^{Q}_{\mathcal C}[k]&\le\frac{4\eta\langle\hat n_k\rangle}{1-\eta},
\end{align}
\end{subequations}
where $\langle\hat n_k\rangle=\Tr[\rho_k\hat n]$ is the expected photon number entering the lossy phase shifter at step $k$, and the operator is diagonal in the Fock basis by phase covariance. This is the channel-extension bound of Refs.~\citeSI{S:escher2011general,S:demkowicz-dobrzanski_elusive_2012}. It is linear in the state, so its average over the prior and over the history of the comb depends only on the expected photon number.

\subsection{Lindblad dynamics} For $\dd\rho/\dd t=-i[H,\rho]+\sum_\mu\mathcal D[L_\mu]\rho$, with $H$ and $L_\mu$ depending on $\vec\theta_k$ during step $k$, the Kraus operators of a step can be chosen as $K_0=\id-(iH+\tfrac12\sum_\mu L_\mu^\dagger L_\mu)\dd t+O(\dd t^2)$ and $K_\mu=L_\mu\sqrt{\dd t}+O(\dd t^{3/2})$. Following Ref.~\citeSI{S:demkowicz2017adaptive}, take the gauge $h_{00}=h_0\dd t$, $h_{\mu0}=h_{0\mu}^*=g_\mu\sqrt{\dd t}$, $h_{\mu\nu}=\mathfrak h_{\mu\nu}$ ($\mu,\nu\ge1$), with $h_0$ real, $g_\mu$ complex and $\mathfrak h$ Hermitian. Expanding Eq.~\eqref{S-eq:betaG} gives $\hat G=-\Gamma\,\dd t+O(\dd t^2)$, with $\Gamma=\partial_\theta H-\frac i2\sum_\mu(\partial_\theta L_\mu^\dagger L_\mu-L_\mu^\dagger\partial_\theta L_\mu)$, and
\begin{equation}
\begin{split}
\hat\beta&=-\dd t\Big[\Gamma+h_0\id+\sum_\mu\big(g_\mu^*L_\mu+g_\mu L_\mu^\dagger\big)+{}\\
&+\sum_{\mu\nu}\mathfrak h_{\nu\mu}L_\nu^\dagger L_\mu\Big]+O(\dd t^2).
\end{split}
\label{S-eq:betaL}
\end{equation}
There are no terms of order $\dd t^{3/2}$, because the corrections of order $\dd t^{3/2}$ to $K_\mu$ enter only multiplied by $\sqrt{\dd t}$. The bracket vanishes for some coefficients if and only if $\Gamma\in\mathcal S=\mathrm{span}_{\mathbb R}\{\id,\allowbreak L_\mu^{\rm H},\allowbreak iL_\mu^{\rm AH},\allowbreak(L_\mu^\dagger L_\nu)^{\rm H},\allowbreak i(L_\mu^\dagger L_\nu)^{\rm AH}\}$, since $g^*L+gL^\dagger=2\,\mathrm{Re}(g)L^{\rm H}-2\,\mathrm{Im}(g)\,iL^{\rm AH}$ and similarly for $\mathfrak h$. As $\Gamma$ is Hermitian, $\mathcal S$ may be replaced by the complex span of $\id,L_\mu,L_\mu^\dagger,L_\mu^\dagger L_\nu$, which is Eq.~(\ref{eq:HLSmain}). With these coefficients, $\dot K_0=O(\dd t)$ and $\dot K_\mu=-i\sqrt{\dd t}\,X_\mu+O(\dd t)$ with $X_\mu=g_\mu\id+\sum_\nu\mathfrak h_{\mu\nu}L_\nu+i\partial_\theta L_\mu$, so that
\begin{subequations}\label{S-eq:rateS}
\begin{align}
\alpha&=\dd t\sum_\mu X_\mu^\dagger X_\mu+O(\dd t^{3/2}),\\
F_Q&=4\min\Big\|\sum_\mu X_\mu^\dagger X_\mu\Big\|,
\end{align}
\end{subequations}
the minimum being over the coefficients that make the bracket in Eq.~\eqref{S-eq:betaL} vanish. The remaining $\hat\beta=O(\dd t^2)$ couples different steps. By Eq.~\eqref{S-eq:offdiag} each off-diagonal block is $O(\dd t^{5/2})$, so the off-diagonal part of $\mat F^{Q}_{\mathcal C}$ over a record of $n=T/\dd t$ steps has norm at most $n\,O(\dd t^{5/2})=O(T\dd t^{3/2})$. Adding this norm to every diagonal block gives a block-diagonal bound with $F^{Q}[k]\le F_Q(t_k)\dd t+o(\dd t)$ per step, and $\mat J^{Q}_k=\mat J_Q(t_k)\dd t+o(\dd t)$ with $\mat J_Q(t)$ the prior average of $\mat F_Q$. These estimates assume that $H$, $L_\mu$ and their derivatives are bounded along the trajectory. For unbounded operators, such as those of an oscillator, the same expansion is applied to the state-dependent bound, which assumes moments of $\rho_k$ that are finite and bounded over the record. If the signal enters the noise only through rates, $L_\mu=\sqrt{\kappa_\mu(\vec\theta)}L_\mu^0$, then $\partial L_\mu$ is proportional to $L_\mu$ with a real coefficient, $\Gamma=\partial_\theta H$, and the rates change $F_Q$ only through $i\partial_\theta L_\mu$ in $X_\mu$.

A useful special case is $\Gamma=\sum_\mu c_\mu L_\mu$ with Hermitian $L_\mu$ that do not depend on the signal, as for dephasing or for the back-action of a position measurement. With $\mathfrak h=0$ and real $g_\mu$, the condition reads $2\sum_\mu g_\mu L_\mu=-\Gamma$, and $\sum_\mu X_\mu^\dagger X_\mu=\sum_\mu g_\mu^2\,\id$. Minimizing $\sum_\mu g_\mu^2$ under a linear constraint $\sum_\mu a_\mu g_\mu=e$ gives $e^2/\sum_\mu a_\mu^2$ (more generally, $\min\sum_\mu A_\mu x_\mu^2$ under $\sum_\mu a_\mu x_\mu=e$ is $e^2/\sum_\mu(a_\mu^2/A_\mu)$), which we use in Supplementary Notes~\ref{S-sn:qubits}.

\snote{Recursions, Riccati equations and closed forms}\label{S-sn:recursions}

\subsection{Recursions} For a Markovian signal, each transition contributes to $\mat J^P$ the block $\big(\begin{smallmatrix}\mat R_k&\mat K_k\\\mat K_k^{\TT}&\mat S_k\end{smallmatrix}\big)$ on the steps $(k-1,k)$, the Fisher information of $p(\vec\theta_k|\vec\theta_{k-1})$, and $\mat S_0$ is the prior information on $\vec\theta_0$. With the block-diagonal data bound, $\mat J^\uparrow$ is block tridiagonal, $[\mat J^\uparrow]_{kk}=\mat S_k+\mat R_{k+1}+\mat J^{Q}_k$ (with $\mat R_{m+1}=0$) and $[\mat J^\uparrow]_{k-1,k}=\mat K_k$. Eliminating the steps before $k$ one at a time by Schur complements gives the filtering recursion, Eq.~(\ref{eq:recF}). Eliminating also the steps after $\ell$, starting from $n$, gives the backward recursion, Eq.~(\ref{eq:recS}), and $\mat J^\uparrow_{\ell|n}=\mat J^\uparrow_{\ell|\ell}+\mat J^\uparrow_{B,\ell}$, since the two eliminations act on different off-diagonal blocks of step $\ell$. Prediction is the filtering recursion with $\mat J^{Q}_k=0$ for $k>n$~\citeSI{S:Tichavsky,S:vsimandl2001filtering,S:bergman1999recursive}.

\subsection{Gauss--Markov signals} For $\vec\theta_k=\Phi\vec\theta_{k-1}+\vec w_k$ with $\vec w_k\sim\mathcal N(0,\mat C)$, $\mat R=\Phi^{\TT}\mat C^{-1}\Phi$, $\mat K=-\Phi^{\TT}\mat C^{-1}$ and $\mat S=\mat C^{-1}$. The Woodbury identity turns the recursions into
\begin{subequations}
\begin{align}
\mat J^\uparrow_{k|k}&=\mat J^{Q}_k+\big(\mat C+\Phi(\mat J^\uparrow_{k-1|k-1})^{-1}\Phi^{\TT}\big)^{-1},\\
\mat J^\uparrow_{B,\ell}&=\Phi^{\TT}\big(\mat C+(\mat J^{Q}_{\ell+1}+\mat J^\uparrow_{B,\ell+1})^{-1}\big)^{-1}\Phi,
\end{align}
\end{subequations}
the information form of the Kalman filter and of the Rauch--Tung--Striebel smoother~\citeSI{S:kalman1960new,S:RTS} for the record $\vec y_k=\vec\theta_k+\vec n_k$ with $\cov(\vec n_k)=(\mat J^{Q}_k)^{-1}$. For a Gaussian prior and this record, the posterior is Gaussian with inverse covariance $\mat J^\uparrow$, so the bound is attained by the conditional mean. For $\dd\vec\theta=\mat A\vec\theta\dd t+\mat B\dd\vec W$, $\Phi=\id+\mat A\dd t+O(\dd t^2)$, $\mat C=\mat D\dd t+O(\dd t^2)$ with $\mat D=\mat B\mat B^{\TT}$, and $\mat J^{Q}_k=\mat J_Q\dd t$. Expanding to first order gives Eqs.~(\ref{eq:riccati}) and~(\ref{eq:riccatiB}), with $\mat J_B=0$ at $t=T$ and $\mat J(t|T)=\mat J_F(t)+\mat J_B(t)$.

\subsection{Ornstein--Uhlenbeck signal} For $\mat A=-\chi$, $\mat D=\sigma^2$ and constant $J_Q$, the Riccati equation $\dot J_F=J_Q+2\chi J_F-\sigma^2J_F^2$ is solved by Eq.~(\ref{eq:OUt}), which has the correct initial value, derivative and limit $(\chi+\zeta_Q)/\sigma^2$. The backward equation $\dd J_B/\dd s=J_Q-2\chi J_B-\sigma^2J_B^2$, $s=T-t$, is solved by Eq.~(\ref{eq:OUB}), with limit $(\zeta_Q-\chi)/\sigma^2$. The stationary errors $\epsilon_F^Q=\sigma^2/(\chi+\zeta_Q)$ and $\epsilon_S^Q=\sigma^2/2\zeta_Q$ follow. Without data, $J_Q=0$, the variance evolves as $C_\theta-(C_\theta-\epsilon_0)e^{-2\chi\tau}$, which gives the prediction bound. The stationary Kalman gain is $\epsilon_F^QJ_Q=\zeta_Q-\chi$, so that $\dot{\est\theta}=-\zeta_Q\est\theta+(\zeta_Q-\chi)y$, an exponential average with memory time $1/\zeta_Q$.

\subsection{Power-law spectra} For a stationary signal and white noise of spectrum $N_Q$, the stationary errors are given by Eq.~(\ref{eq:freqbounds})~\citeSI{S:wiener1949extrapolation,S:yovits1955linear}. For $S_\theta=\kappa^{p-1}/|\Omega|^p$, $p>1$, both integrals converge, and we define the bounds as the limits of those for spectra regularized at low frequency, $\kappa^{p-1}/(|\Omega|^p+\varepsilon^p)$, $\varepsilon\to0$. The substitution $\Omega=(\kappa^{p-1}/N_Q)^{1/p}u$ and $\int_0^\infty\ln(1+u^{-p})\dd u=p\int_0^\infty\frac{\dd u}{1+u^p}=\frac{\pi}{\sin(\pi/p)}$ give Eq.~(\ref{eq:powerlaw}). For $p=2$, $\kappa=\sigma^2$, this agrees with the Ornstein--Uhlenbeck result at $\chi=0$, $\epsilon_F^Q=\sigma N_Q^{1/2}$ and $\epsilon_S^Q=\epsilon_F^Q/2$.

\snote{Kalman filter and Rauch–Tung–Striebel smoother}\label{S-sn:kf}

\subsection{Continuous time} 

 Consider a linear model $\dd\vec x=F\vec x\,\dd t+B\,\dd\vec w$, $\dd y=H\vec x\,\dd t+\dd v$, with $\langle\dd\vec w\,\dd\vec w^{\TT}\rangle=Q\,\dd t$, $\langle\dd v\,\dd v^{\TT}\rangle=R\,\dd t$ and $\langle\dd\vec w\,\dd v^{\TT}\rangle=S\,\dd t$. When $S\neq0$ the noise of the dynamics is correlated with that of the record. Since $\dd v=\dd y-H\vec x\,\dd t$, we may add $BSR^{-1}(\dd y-H\vec x\,\dd t-\dd v)=0$ to the dynamics,
\begin{equation}
\dd\vec x=G\vec x\,\dd t+BSR^{-1}\dd y+B\big(\dd\vec w-SR^{-1}\dd v\big),
\end{equation}
in which the record enters as a known input and the new noise is uncorrelated with $\dd v$~\citeSI{S:anderson2005optimal}. Its covariance is $N\,\dd t$, and
\begin{subequations}\label{S-eq:GNC}
\begin{align}
G&=F-BSR^{-1}H,\qquad C=H^{\TT}R^{-1}H,\\
N&=B\big(Q-SR^{-1}S^{\TT}\big)B^{\TT}.
\end{align}
\end{subequations}
The covariance of the filtering error obeys the Riccati equation, and the smoothed covariance the backward Rauch--Tung--Striebel equation~\citeSI{S:kalman1960new,S:RTS},
\begin{subequations}\label{S-eq:KFRTScont}
\begin{align}
\dot\Sigma_f&=G\Sigma_f+\Sigma_fG^{\TT}+N-\Sigma_fC\Sigma_f,\\
\dot\Sigma_s&=A_s\Sigma_s+\Sigma_sA_s^{\TT}-N,\quad A_s=G+N\Sigma_f^{-1},
\end{align}
\end{subequations}
the latter integrated backwards from $\Sigma_s(T_f)=\Sigma_f(T_f)$. The gain of the filter is $(\Sigma_fH^{\TT}+BS)R^{-1}$. Equivalently, the smoothed covariance follows from the two-filter form $\Sigma_s^{-1}=\Sigma_f^{-1}+\Lambda$, with $\Lambda$ the information of the data after the time considered~\citeSI{S:mayne1966solution,S:fraser1969optimum},
\begin{equation}
-\dot\Lambda=G^{\TT}\Lambda+\Lambda G-\Lambda N\Lambda+C,\qquad \Lambda(T_f)=0 .
\label{S-eq:backinfo}
\end{equation}
After $T_f$ there are no data, and the covariance of the prediction evolves with the model alone. For an Ornstein--Uhlenbeck signal it is the prediction of Supplementary Note~\ref{S-sn:recursions}, with $\epsilon_0=\Sigma_f(T_f)$. For constant matrices, the stationary $\Sigma_f$ and $\Lambda$ are the stabilizing solutions of Eqs.~\eqref{S-eq:KFRTScont} and~\eqref{S-eq:backinfo} with the derivatives set to zero.

\subsection{Discrete time} Consider a linear model in steps $k$, with matrices that may depend on the step, dynamics and record
\begin{equation}
\vec z_{k+1}=A_k\vec z_k+\vec w_k,\qquad \vec y_k=C_k\vec z_k+\vec v_k,
\label{S-eq:discmodel}
\end{equation}
and zero-mean Gaussian noises, independent between steps, with $\langle\vec w_k\vec w_k^{\TT}\rangle=Q_k$, $\langle\vec v_k\vec v_k^{\TT}\rangle=R_k$ and $\langle\vec w_k\vec v_k^{\TT}\rangle=S_k$. As in continuous time, adding $S_kR_k^{-1}(\vec y_k-C_k\vec z_k-\vec v_k)=0$ to the dynamics removes the correlation,
\begin{subequations}
\begin{align}
\vec z_{k+1}&=\bar A_k\vec z_k+S_kR_k^{-1}\vec y_k+\big(\vec w_k-S_kR_k^{-1}\vec v_k\big),\\
\bar A_k&=A_k-S_kR_k^{-1}C_k,\\
\bar Q_k&=Q_k-S_kR_k^{-1}S_k^{\TT},
\end{align}
\end{subequations}
with $\bar Q_k$ the covariance of the new noise, which is uncorrelated with $\vec v_k$~\citeSI{S:anderson2005optimal}. The KF updates the covariance $P^-_k$ at step $k$ with the record $\vec y_k$ and propagates it,
\begin{equation}
\begin{aligned}
P_k&=P^-_k-P^-_kC_k^{\TT}\big(C_kP^-_kC_k^{\TT}+R_k\big)^{-1}C_kP^-_k,\\
P^-_{k+1}&=\bar A_kP_k\bar A_k^{\TT}+\bar Q_k,
\end{aligned}
\label{S-eq:KFdisc}
\end{equation}
and without data $P^-_{k+1}=A_kP^-_kA_k^{\TT}+Q_k$. The RTS runs backwards from the last step, $P^{\rm s}_k=P_k+L_k(P^{\rm s}_{k+1}-P^-_{k+1})L_k^{\TT}$, with the gain $L_k=P_k\bar A_k^{\TT}(P^-_{k+1})^{-1}$~\citeSI{S:kalman1960new,S:RTS}. For $\Delta t\to0$, with $\bar A_k\simeq1+G\Delta t$, these become Eqs.~\eqref{S-eq:KFRTScont}.

\snote{Noise with classical memory}\label{S-sn:memory}

\subsection{Joint information and Schur complement}\label{S-sn:joint}
Let $\vec\xi_k=(\vec\theta_k,\vec\nu_k)$, with independent priors on $\vec\theta$ and $\vec\nu$, and let the channels satisfy the assumptions of Proposition~\ref{S-prop:data} with respect to $\vec\xi$, so that the data information of $\vec\xi$ is bounded as a full matrix, $\mat J^D_\xi\le\mat J^Q$. The Bayesian information matrix of $\vec\xi$ is the sum of the prior information, which is block diagonal, and the data information,
\begin{equation}
\mat J_{\xi\xi}=\mat J^P_\theta\oplus\mat J^P_\nu+\mat J^D_\xi=\begin{pmatrix}\mat J_{\theta\theta}&\mat J_{\theta\nu}\\\mat J_{\nu\theta}&\mat J_{\nu\nu}\end{pmatrix}.
\label{S-eq:Jxixi}
\end{equation}
The BCRB for $\vec\xi$ bounds the error on $\vec\theta$ by the $\theta\theta$ block of the inverse of $\mat J_{\xi\xi}$, which is the inverse of its Schur complement,
\begin{equation}
\begin{split}
\cov(\est{\vec\theta})&\ge\big[\mat J_{\xi\xi}^{-1}\big]_{\theta\theta}=\big(\mat J_{\theta\theta}-\mat J_{\theta\nu}\mat J_{\nu\nu}^{-1}\mat J_{\nu\theta}\big)^{-1}=\\
&=\big(\mat J^P_\theta+\mat J^D_{\rm eff}\big)^{-1}.
\end{split}
\label{S-eq:bcrbxi}
\end{equation}
Here $\mat J^D_{\rm eff}=\mat J^D_{\theta\theta}-\mat J^D_{\theta\nu}(\mat J^P_\nu+\mat J^D_{\nu\nu})^{-1}\mat J^D_{\nu\theta}$ is the effective data information on $\vec\theta$, with $\mat J^D_{\theta\theta}$, $\mat J^D_{\theta\nu}$ and $\mat J^D_{\nu\nu}$ the blocks of $\mat J^D_\xi$. The Schur complement $\mat J_{\theta\theta}-\mat J_{\theta\nu}\mat J_{\nu\nu}^{-1}\mat J_{\nu\theta}$ is monotone in $\mat J_{\xi\xi}$ in the matrix order, but not in its blocks separately, so the data bound must hold for the joint matrix. With $\mat J^D_\xi\le\mat J^Q$, it gives $\mat J^D_{\rm eff}\le\mat J_{\rm eff}$ and the final bound
\begin{subequations}\label{S-eq:finalxi}
\begin{align}
\cov(\est{\vec\theta})&\ge(\mat J^P_\theta+\mat J_{\rm eff})^{-1},\\
\mat J_{\rm eff}&=\mat J^Q_{\theta\theta}-\mat J^Q_{\theta\nu}(\mat J^P_\nu+\mat J^Q_{\nu\nu})^{-1}\mat J^Q_{\nu\theta},
\end{align}
\end{subequations}
which is Eq.~(\ref{eq:JeffGen}).

\subsection{Additive nuisance}\label{S-sn:additive}
If the channels depend only on $\vec s=A\vec\theta+\vec\nu$, the record depends on $\vec\xi$ only through $\vec s=M\vec\xi$, with $M=(A,\id)$. Its distribution is then $p(\vec y|\vec\xi)=q(\vec y|M\vec\xi)$, with $q(\vec y|\vec s)$ the distribution of the record given $\vec s$, and by the chain rule its score is $\nabla_{\vec\xi}\ln p(\vec y|\vec\xi)=M^{\TT}\nabla_{\vec s}\ln q(\vec y|\vec s)$. For each trajectory, the Fisher information about $\vec\xi$ is therefore
\begin{equation}
\mat F_\xi=M^{\TT}\mat F_sM,
\label{S-eq:FxiMFM}
\end{equation}
with $\mat F_s$ the Fisher information about $\vec s$. Averaging, $\mat J^D_\xi\le M^{\TT}\mat J^Q_sM$ for any bound $\mat J^Q_s$ on the averaged data information about $\vec s$. With $\mat J^Q=M^{\TT}\mat J^Q_sM$, whose blocks are $\mat J^Q_{\theta\theta}=A^{\TT}\mat J^Q_sA$, $\mat J^Q_{\theta\nu}=A^{\TT}\mat J^Q_s$ and $\mat J^Q_{\nu\nu}=\mat J^Q_s$, Eq.~(\ref{S-eq:finalxi}) gives
\begin{equation}
\begin{split}
\mat J_{\rm eff}&=A^{\TT}\big[\mat J^Q_s-\mat J^Q_s(\mat J^Q_s+\mat J^P_\nu)^{-1}\mat J^Q_s\big]A=\\
&=A^{\TT}\big((\mat J^Q_s)^{-1}+(\mat J^P_\nu)^{-1}\big)^{-1}A,
\end{split}
\label{S-eq:Jeffadd}
\end{equation}
which is Eq.~(\ref{eq:Jeff}). The second equality uses $X-X(X+Y)^{-1}X=(X^{-1}+Y^{-1})^{-1}$ for invertible $X$ and $Y$, which holds because $(X^{-1}+Y^{-1})\big[X-X(X+Y)^{-1}X\big]=\id$. Since matrix inversion reverses the order and $(\mat J^Q_s)^{-1}\ge0$, the last form shows that $\mat J_{\rm eff}$ increases with $\mat J^Q_s$ and that $\mat J_{\rm eff}\le A^{\TT}\mat J^P_\nu A$, the second bound in Eq.~(\ref{eq:Jeff}). Equality holds in the limit $\mat J^Q_s\to\infty$, that is $(\mat J^Q_s)^{-1}\to0$, which is perfect knowledge of $\vec s$. The same bound follows from data processing for any channels that depend only on $\vec s$, with or without a zeroing gauge. Since $\vec\theta\to\vec s\to\vec y$ is a Markov chain, the Bayesian information of the record about $\vec\theta$ is at most that of $\vec s=A\vec\theta+\vec\nu$, which is $\mat J^P_\theta+A^{\TT}\mat J^P_\nu A$. For a Gaussian nuisance, $\mat J^P_\nu=C_\nu^{-1}$ and $\mat J_{\rm eff}=A^{\TT}((\mat J^Q_s)^{-1}+C_\nu)^{-1}A$, the information of the effective record $\vec y=A\vec\theta+\vec\nu+\vec n$ with $\cov(\vec n)=(\mat J^Q_s)^{-1}$. In the continuum limit, with $A_k=1$, a stationary signal and nuisance and a constant rate, it reads $y(t)=\theta(t)+\nu(t)+n(t)$ and has noise spectrum $N_Q+S_\nu(\Omega)$. Once $S_\nu$ exceeds $N_Q$ over the resolved band, a better sensor helps less and less, and the errors approach the second bound in Eq.~(\ref{eq:Jeff}) (Fig.~\ref{fig:OU}b).

\subsection{\texorpdfstring{Bayesian and pointwise bounds}{Bayesian and pointwise bounds}}\label{S-sn:pointwise}
The BCRB of Supplementary Note~\ref{S-sn:joint} bounds the error through the Bayesian information of $\vec\xi$. Here we bound the Fisher information of the record alone, with a random nuisance $\vec\nu$, at each fixed trajectory $\vec\theta$, and we show that this pointwise bound and the Bayesian one imply one another. With a random nuisance, the record has the distribution $p(\vec y|\vec\theta)=\int\dd\vec\nu\,p(\vec\nu)\,p(\vec y|\vec\nu,\vec\theta)$ and the Fisher information $\mat F(\vec\theta)=\mat F[p(\vec y|\vec\theta)]$, whose average over the prior $p(\vec\theta)$ is the data information $\mat J^D_{\mathcal C}$. At a fixed trajectory $\vec\theta$, we take $\vec\nu$ as random, with its prior, as for hybrid parameters~\citeSI{S:trees_detection_2001}, and define the joint information matrix of $\vec\xi=(\vec\theta,\vec\nu)$ by averaging the Fisher information of the record about $\vec\xi$ over $\vec\nu$ and adding the prior information of $\vec\nu$ in the $\nu\nu$ block,
\begin{equation}
\bar{\mat J}_{\xi\xi}(\vec\theta)=\expect_\nu\mat F_\xi+0\oplus\mat J^P_\nu=\begin{pmatrix}\bar{\mat J}_{\theta\theta}&\bar{\mat J}_{\theta\nu}\\\bar{\mat J}_{\nu\theta}&\bar{\mat J}_{\nu\nu}\end{pmatrix}.
\label{S-eq:Fbarxi}
\end{equation}
Averaging over $p(\vec\theta)$ and adding the prior information of $\vec\theta$ gives back $\mat J_{\xi\xi}$ of Eq.~(\ref{S-eq:Jxixi}), $\mat J_{\xi\xi}=\mat J^P_\theta\oplus0+\expect_\theta\bar{\mat J}_{\xi\xi}(\vec\theta)$, with $\expect_\theta\bar{\mat J}_{\xi\xi}(\vec\theta)=\mat J^D_\xi+0\oplus\mat J^P_\nu$. The information on $\vec\theta$ that remains with a random $\vec\nu$ is, as in Eq.~(\ref{S-eq:bcrbxi}) but without the prior on $\vec\theta$, the inverse of the $\theta\theta$ block of its inverse,
\begin{equation}
\bar{\mat J}_{\rm eff}(\vec\theta)=\Big(\big[\bar{\mat J}_{\xi\xi}(\vec\theta)^{-1}\big]_{\theta\theta}\Big)^{-1}=\bar{\mat J}_{\theta\theta}-\bar{\mat J}_{\theta\nu}\bar{\mat J}_{\nu\nu}^{-1}\bar{\mat J}_{\nu\theta}.
\label{S-eq:Jbareff}
\end{equation}

\begin{sproposition}[Pointwise bound]\label{S-prop:pointwise}
Let $p(\vec y,\vec\nu|\vec\theta)=p(\vec y|\vec\nu,\vec\theta)\,p(\vec\nu)$ be differentiable in $\vec\theta$ and $\vec\nu$, let derivatives in $\vec\theta$ pass under $\int\dd\vec\nu$, and let $\int\dd\vec\nu\,\nabla_{\vec\nu}\,p(\vec y,\vec\nu|\vec\theta)=0$ for all $\vec y$ (this holds, e.g., if the prior $p(\vec\nu)$ vanishes at the boundary of its support and the integrals converge). Then, for any strategy and measurement, the following bounds hold at each fixed trajectory $\vec\theta$,
\begin{equation}
\mat F(\vec\theta)\le\bar{\mat J}_{\rm eff}(\vec\theta)\le\mat J_{\rm eff},
\label{S-eq:pointwiseF}
\end{equation}
with $\bar{\mat J}_{\rm eff}(\vec\theta)$ of Eq.~(\ref{S-eq:Jbareff}) and $\mat J_{\rm eff}$ of Eq.~(\ref{S-eq:Jeffadd}). The second inequality needs a single data bound for all trajectories, $\mat F_s\le\mat J^Q_s$.
\end{sproposition}

\begin{proof}
\textit{Scores and two properties.}\enspace Fix $\vec\theta$ and let expectations run over $\vec y$ and $\vec\nu$. The proof uses three scores, that of the record, that of the record at known nuisance, and the prior-augmented score of the nuisance,
\begin{subequations}\label{S-eq:scores}
\begin{align}
\vec u&=\nabla_{\vec\theta}\ln p(\vec y|\vec\theta),\\
\vec u_\theta&=\nabla_{\vec\theta}\ln p(\vec y|\vec\nu,\vec\theta),\\
\vec u_\nu&=\nabla_{\vec\nu}\ln p(\vec y,\vec\nu|\vec\theta).
\end{align}
\end{subequations}
Since the priors are independent, $\vec u_\nu=\nabla_{\vec\nu}\ln p(\vec y|\vec\nu,\vec\theta)+\nabla_{\vec\nu}\ln p(\vec\nu)$. Differentiating $p(\vec y|\vec\theta)=\int\dd\vec\nu\,p(\vec y,\vec\nu|\vec\theta)$ under the integral and dividing by $p(\vec y|\vec\theta)$ gives the first of the two properties
\begin{align}
\expect[\vec u_\theta|\vec y]&=\vec u,\label{S-eq:scorepropA}\\
\expect[\vec u_\nu|\vec y]&=\int\dd\vec\nu\,p(\vec\nu|\vec y,\vec\theta)\,\nabla_{\vec\nu}\ln p(\vec y,\vec\nu|\vec\theta)=\nonumber\\
&=\frac{1}{p(\vec y|\vec\theta)}\int\dd\vec\nu\,\nabla_{\vec\nu}\,p(\vec y,\vec\nu|\vec\theta)=0.\label{S-eq:scorepropB}
\end{align}
Equation~(\ref{S-eq:scorepropA}) says that the score of the record is the mean, given the record, of its score at known nuisance. In Eq.~(\ref{S-eq:scorepropB}), the posterior $p(\vec\nu|\vec y,\vec\theta)=p(\vec y,\vec\nu|\vec\theta)/p(\vec y|\vec\theta)$ turns the mean of the score into the integral of a gradient, which vanishes by the assumption of Proposition~\ref{S-prop:pointwise}. By the divergence theorem, it is the integral of $p(\vec y|\vec\nu,\vec\theta)\,p(\vec\nu)$ over the boundary of the support of $p(\vec\nu)$, at infinity for an unbounded support, and it vanishes when the prior vanishes there. This is where the prior score is needed. Without it, the conditional mean would be $-\expect[\nabla_{\vec\nu}\ln p(\vec\nu)|\vec y]$, which does not vanish in general.

\textit{A positive matrix.}\enspace The covariance matrix of the three scores is positive by construction. Its blocks in the first row and column follow from the two properties. Equation~(\ref{S-eq:scorepropA}) gives $\expect[\vec u\,\vec u_\theta^{\TT}]=\expect\big[\vec u\,\expect[\vec u_\theta|\vec y]^{\TT}\big]=\mat F(\vec\theta)$, and Eq.~(\ref{S-eq:scorepropB}) gives the zero blocks, $\expect[\vec u\,\vec u_\nu^{\TT}]=\expect\big[\vec u\,\expect[\vec u_\nu|\vec y]^{\TT}\big]=0$. Hence
\begin{equation}
\setlength{\arraycolsep}{1.5pt}\thickmuskip=2.5mu
\mat\Gamma(\vec\theta)=\expect\!\left[\begin{pmatrix}\vec u\\\vec u_\theta\\\vec u_\nu\end{pmatrix}\!\begin{pmatrix}\vec u\\\vec u_\theta\\\vec u_\nu\end{pmatrix}^{\!\!\TT}\right]=\begin{pmatrix}\mat F&\mat F&0\\\mat F&\bar{\mat J}_{\theta\theta}&\bar{\mat J}_{\theta\nu}\\0&\bar{\mat J}_{\nu\theta}&\bar{\mat J}_{\nu\nu}\end{pmatrix}\ge0.
\label{S-eq:Gamma}
\end{equation}
Its lower block, the covariance of $(\vec u_\theta,\vec u_\nu)$, is $\bar{\mat J}_{\xi\xi}(\vec\theta)$ of Eq.~(\ref{S-eq:Fbarxi}). The cross terms between the scores of $p(\vec y|\vec\xi)$ and of $p(\vec\nu)$ vanish, since the former has zero mean at each $\vec\xi$.

\textit{Schur complement.}\enspace The Schur complement of a positive matrix is positive. For $\mat\Gamma(\vec\theta)$ and its first block, this gives
\begin{equation}
\mat F-\mat F\mat K\mat F\ge0,\qquad\mat K=\big[\bar{\mat J}_{\xi\xi}^{-1}\big]_{\theta\theta}=\bar{\mat J}_{\rm eff}(\vec\theta)^{-1}.
\label{S-eq:FKF}
\end{equation}
With $\mat G=\mat K^{1/2}\mat F\mat K^{1/2}$, this reads $\mat G-\mat G^2\ge0$, so that $\mat G\le\id$, that is $\mat F(\vec\theta)\le\bar{\mat J}_{\rm eff}(\vec\theta)$.

\textit{Bound by $\mat J_{\rm eff}$.}\enspace Let a single matrix $\mat J^Q_s$ bound the Fisher information about $\vec s$ at every trajectory, $\mat F_s\le\mat J^Q_s$. Proposition~\ref{S-prop:data} gives a bound at every trajectory, and a single one when it does not depend on $\vec s$, i.e.\ neither on the signal nor on the nuisance, as in our examples, where $\vec s$ enters through a unitary that commutes with the noise. Otherwise its maximum over $\vec s$ can be used. Equation~(\ref{S-eq:FxiMFM}) then gives $\mat F_\xi=M^{\TT}\mat F_sM\le M^{\TT}\mat J^Q_sM$ at every $\vec\xi$, so that $\bar{\mat J}_{\xi\xi}(\vec\theta)\le M^{\TT}\mat J^Q_sM+0\oplus\mat J^P_\nu$. The Schur complement of the right-hand side is $\mat J_{\rm eff}$ of Eq.~(\ref{S-eq:Jeffadd}), and the monotonicity of the Schur complement gives $\bar{\mat J}_{\rm eff}(\vec\theta)\le\mat J_{\rm eff}$.
\end{proof}

\textit{From pointwise to Bayesian.}\enspace Averaging Eq.~(\ref{S-eq:pointwiseF}) over the prior $p(\vec\theta)$ gives the first inequality in Eq.~(\ref{eq:Jeff}), $\mat J^D_{\mathcal C}\le\mat J_{\rm eff}$, and the BCRB of the record then gives $\cov(\est{\vec\theta})\ge(\mat J^P_\theta+\mat J_{\rm eff})^{-1}$. This bound has two refinements. The first averages only the first inequality in Eq.~(\ref{S-eq:pointwiseF}), which gives $\mat J^D_{\mathcal C}\le\expect_\theta\bar{\mat J}_{\rm eff}(\vec\theta)$. The second averages $\mat\Gamma(\vec\theta)$, which stays positive, with $\mat J^D_{\mathcal C}$ in its first block and $\mat J^D_\xi+0\oplus\mat J^P_\nu$ in its lower block. The step of Eq.~(\ref{S-eq:FKF}) then gives $\mat J^D_{\mathcal C}\le\mat J^D_{\rm eff}$, the effective data information of Eq.~(\ref{S-eq:bcrbxi}). The first refinement is at least as tight as the second, and in summary
\begin{align}
\cov(\est{\vec\theta})&\ge(\mat J^P_\theta+\mat J^D_{\mathcal C})^{-1}\ge\big(\mat J^P_\theta+\expect_\theta\bar{\mat J}_{\rm eff}(\vec\theta)\big)^{-1}\ge\nonumber\\
&\ge(\mat J^P_\theta+\mat J^D_{\rm eff})^{-1}\ge(\mat J^P_\theta+\mat J_{\rm eff})^{-1}.
\label{S-eq:bayesrecord}
\end{align}
Here $(\mat J^P_\theta+\mat J^D_{\rm eff})^{-1}=[\mat J_{\xi\xi}^{-1}]_{\theta\theta}$ is the bound on $\vec\theta$ from the joint BCRB for $\vec\xi=(\vec\theta,\vec\nu)$, Eq.~(\ref{S-eq:bcrbxi}). The BCRB of the record, with $\vec\nu$ integrated out, is at least as tight. The inequality $\expect_\theta\bar{\mat J}_{\rm eff}(\vec\theta)\le\mat J^D_{\rm eff}$ follows from the variational form of the Schur complement. As in Eq.~(\ref{S-eq:varSchur}) for $\mat J^\uparrow_{\ell|n}$, for any vector $\vec v$
\[
\vec v^{\TT}\bar{\mat J}_{\rm eff}(\vec\theta)\vec v=\min_{\vec w}\,(\vec v^{\TT},\vec w^{\TT})\,\bar{\mat J}_{\xi\xi}(\vec\theta)\begin{pmatrix}\vec v\\\vec w\end{pmatrix},
\]
the information on $\vec\theta$ along $\vec v$ when $\vec\nu$ is shifted in the least favourable way. The average of a minimum is at most the minimum of the average, and $\expect_\theta\bar{\mat J}_{\xi\xi}(\vec\theta)=\mat J^D_\xi+0\oplus\mat J^P_\nu$ has the Schur complement $\mat J^D_{\rm eff}$ of Eq.~(\ref{S-eq:bcrbxi}), so $\vec v^{\TT}\expect_\theta\bar{\mat J}_{\rm eff}(\vec\theta)\vec v\le\vec v^{\TT}\mat J^D_{\rm eff}\vec v$. The refinements need no data bound, and the last step, $\mat J^D_{\rm eff}\le\mat J_{\rm eff}$ of Supplementary Note~\ref{S-sn:joint}, needs only the averaged one, $\mat J^D_\xi\le M^{\TT}\mat J^Q_sM$. A bound that holds at every trajectory also bounds the average, so the same $\mat J_{\rm eff}$ serves both forms.

\textit{From Bayesian to pointwise.}\enspace Conversely, the Bayesian bound also implies the pointwise bound, but this direction needs stronger conditions than the other. First, $\cov(\est{\vec\theta})\ge(\mat J^P_\theta+\mat J_{\rm eff})^{-1}$ must hold for every prior on $\vec\theta$ with the same matrix $\mat J_{\rm eff}$. This is the case when $\mat J^Q_s$ is the same for all priors, as for a single data bound valid at every trajectory, since $\mat J_{\rm eff}$ then depends only on $\mat J^Q_s$ and on the prior of $\vec\nu$. Second, $p(\vec y|\vec\theta)$ must be smooth enough in $\vec\theta$ for the expansions below. To recover the pointwise bound at a trajectory $\vec\theta_0$, we choose a particular prior, a Gaussian of mean $\vec\theta_0$ and covariance $\epsilon^2\Sigma$, whose prior information is $\mat J^P_\theta=(\epsilon^2\Sigma)^{-1}$. For this prior, the posterior mean $\est{\vec\theta}$ has the smallest error covariance in the matrix order, and this covariance lies between the BCRB and the error covariance of any particular estimator. We take $\vec\theta_0+\epsilon^2\Sigma\,\vec u$, with $\vec u$ the score at $\vec\theta_0$, whose error covariance is $\epsilon^2\Sigma-\epsilon^4\Sigma\mat F(\vec\theta_0)\Sigma+o(\epsilon^4)$. Expanding the BCRB in $\epsilon$ then gives
\begin{equation}
\begin{split}
&\epsilon^2\Sigma-\epsilon^4\Sigma\mat J_{\rm eff}\Sigma+o(\epsilon^4)=(\mat J^P_\theta+\mat J_{\rm eff})^{-1}\le\\
&\quad\le\cov(\est{\vec\theta})\le\epsilon^2\Sigma-\epsilon^4\Sigma\mat F(\vec\theta_0)\Sigma+o(\epsilon^4).
\end{split}
\label{S-eq:narrow}
\end{equation}
Subtracting $\epsilon^2\Sigma$, dividing by $\epsilon^4$ and letting $\epsilon\to0$ gives $\Sigma\mat F(\vec\theta_0)\Sigma\le\Sigma\mat J_{\rm eff}\Sigma$, that is $\mat F(\vec\theta_0)\le\mat J_{\rm eff}$, the pointwise bound. Under these conditions, the two forms imply one another.

\textit{Static phase.}\enspace For $\theta_k=\theta$, the trajectory is $\theta\vec 1$, and Eq.~(\ref{S-eq:pointwiseF}) gives $F(\theta)=\vec 1^{\TT}\mat F(\theta\vec 1)\vec 1\le\vec 1^{\TT}\mat J_{\rm eff}\vec 1$. Since this holds for every measurement, it also bounds the quantum Fisher information at each $\theta$, the quantity bounded in Ref.~\citeSI{S:ghosh_optimal_2025}.

\subsection{Ornstein--Uhlenbeck nuisance}\label{S-sn:OU}
Let the signal and the nuisance be Ornstein--Uhlenbeck processes, $\dd\theta=-\chi\theta\,\dd t+\sigma\,\dd W_\theta$ and $\dd\nu=-\chi_\nu\nu\,\dd t+\sigma_\nu\,\dd W_\nu$. For the second bound in Eq.~(\ref{eq:Jeff}), which no strategy can beat, the errors are those of the noiseless record $y=\theta+\nu$,
\begin{subequations}\label{S-eq:OUnuis}
\begin{align}
\epsilon_S&=\frac{\sigma^2\sigma_\nu^2}{2D},\qquad \epsilon_F=\frac{D-\sigma^2\chi_\nu-\sigma_\nu^2\chi}{(\chi_\nu-\chi)^2},\\
D&=\sqrt{(\sigma^2+\sigma_\nu^2)(\sigma^2\chi_\nu^2+\sigma_\nu^2\chi^2)},
\end{align}
\end{subequations}
where $\epsilon_F$ tends to $\sigma^2\sigma_\nu^2/[2\chi(\sigma^2+\sigma_\nu^2)]$ for $\chi_\nu\to\chi$. The smoothing error is the integral over $\Omega/2\pi$ of $S_\theta S_\nu/(S_\theta+S_\nu)=\sigma^2\sigma_\nu^2/[(\sigma^2+\sigma_\nu^2)\Omega^2+\sigma^2\chi_\nu^2+\sigma_\nu^2\chi^2]$. For filtering, the record $y=\theta+\nu$ gives $\dd y+\chi_\nu y\,\dd t=(\chi_\nu-\chi)\theta\,\dd t+\sigma\,\dd W_\theta+\sigma_\nu\,\dd W_\nu$, an observation of $\theta$ whose noise is correlated with that of the signal, and $\epsilon_F$ is the stationary solution of the corresponding Riccati equation. For the parameters of Fig.~\ref{fig:OU}b, $\epsilon_S=0.0353\,C_\theta(0)$ and $\epsilon_F=0.0406\,C_\theta(0)$, the dotted lines there.

\subsection{Correlated dephasing}\label{S-sn:corr}
For a static qubit phase, $\theta_k=\theta$, with Gaussian dephasing of covariance $C_\nu$ over $n$ steps, $(C_\nu)_{ij}=\sigma^2c^{|i-j|}$, we follow Ref.~\citeSI{S:ghosh_optimal_2025} and split the noise uniformly, $C_\nu=\lambda\id+C_\lambda$ with $0\le\lambda\le\lambda_{\min}(C_\nu)$, so that $C_\lambda\ge0$. The part $\lambda\id$ is memoryless dephasing with coherence factor $e^{-\lambda/2}$ per step whose zeroing-gauge bound is $e^{-\lambda}/(1-e^{-\lambda})=(e^\lambda-1)^{-1}$ per step~\citeSI{S:escher2011general,S:demkowicz-dobrzanski_elusive_2012},  also for sequential strategies~\citeSI{S:demkowicz2017adaptive,S:kurdzialek2023using}. The correlated part is a random Gaussian nuisance $\vec\nu_\lambda$ of covariance $C_\lambda$. With $A=\id$, Supplementary Note~\ref{S-sn:additive} then gives the effective record $\theta\vec 1+\vec n+\vec\nu_\lambda$, with $\cov(\vec n)=(\mat J^Q_s)^{-1}=(e^\lambda-1)\id$ and $\cov(\vec\nu_\lambda)=C_\lambda$. The static phase is the trajectory $\theta\vec 1$, so Eq.~(\ref{eq:Jeff}) bounds its data information by the sum of all entries of $\mat J_{\rm eff}$,
\begin{equation}
\begin{split}
J_{\rm eff}(\lambda)&=\vec 1^{\TT}\big[(e^\lambda-1)\id+C_\lambda\big]^{-1}\vec 1=\\
&=\vec 1^{\TT}\big[C_\nu+(e^\lambda-1-\lambda)\id\big]^{-1}\vec 1,
\end{split}
\label{S-eq:Jefflambda}
\end{equation}
for $0<\lambda<\lambda_{\min}(C_\nu)$ and by continuity at the end points. Since $e^\lambda-1-\lambda\ge0$ increases with $\lambda$, $J_{\rm eff}(\lambda)$ decreases with $\lambda$. The tightest uniform split is therefore at $\lambda=\lambda_{\min}(C_\nu)$, and the loosest, at $\lambda=0$, is $\vec 1^{\TT}C_\nu^{-1}\vec 1=[n(1-c)+2c]/[(1+c)\sigma^2]$, the classical-simulation bound.

The refined bound of Ref.~\citeSI{S:ghosh_optimal_2025} splits the signal between the two parts of the noise. In general, let $\vec y=\theta\vec v+\sum_j\vec n_j$, with independent Gaussian $\vec n_j$ of covariances $C_j>0$, so that $\vec y$ has covariance $C=\sum_jC_j$. Any split $\sum_j\vec x_j=\vec v$ makes $\vec y$ the sum of the independent records $\vec y_j=\theta\vec x_j+\vec n_j$, so by data processing the Fisher informations about $\theta$ of $\vec y$ and of the $\vec y_j$ obey
\begin{equation}
F=\vec v^{\TT}C^{-1}\vec v\le\sum_jF_j,\qquad F_j=\vec x_j^{\TT}C_j^{-1}\vec x_j.
\label{S-eq:splitbound}
\end{equation}
The excess is $\sum_jF_j-F=\sum_j(\vec x_j-\vec x_j^\star)^{\TT}C_j^{-1}(\vec x_j-\vec x_j^\star)$, with $\vec x_j^\star=C_jC^{-1}\vec v$, so $F$ is the minimum of $\sum_jF_j$, reached at the split $\vec x_j^\star$. This is the variational formula for the parallel sum of positive definite matrices~\citeSI{S:anderson1969series},
\begin{equation}
\vec v^{\TT}\Big(\sum_jX_j^{-1}\Big)^{-1}\vec v=\min_{\sum_j\vec x_j=\vec v}\,\sum_j\vec x_j^{\TT}X_j\vec x_j,
\label{S-eq:parallelvar}
\end{equation}
here with $X_j=C_j^{-1}$. For the effective record, with $\vec v=\vec 1$, $C_1=(e^\lambda-1)\id$ and $C_2=C_\lambda$, it gives
\[
J_{\rm eff}(\lambda)=\min_{\vec x_1+\vec x_2=\vec 1}\Big(\frac{\vec x_1^{\TT}\vec x_1}{e^\lambda-1}+\vec x_2^{\TT}C_\lambda^{-1}\vec x_2\Big),
\]
with the best split $\vec x_1^\star=(e^\lambda-1)\big[(e^\lambda-1)\id+C_\lambda\big]^{-1}\vec 1$. Restricting to $\vec x_1=q\vec 1$, the same share at every time step, gives the refined bound of Ref.~\citeSI{S:ghosh_optimal_2025}, $[(e^\lambda-1)/n+(\vec 1^{\TT}C_\lambda^{-1}\vec 1)^{-1}]^{-1}$, which is therefore never smaller, and equal only when $\vec 1$ is an eigenvector of $C_\lambda$, as for $n=2$.

Figure~\ref{fig:OU}c compares the three bounds for $\sigma^2=0.3$ and $c=-0.5$, with the refined bound and ours, which split the noise uniformly,
minimized over $\lambda$. For $n\to\infty$, both split bounds tend to Eq.~(38) of Ref.~\citeSI{S:ghosh_optimal_2025}, $[e^{\lambda_*}-1+4c\sigma^2/(1-c^2)]^{-1}$ per step for $c>0$ and $(e^{\lambda_*}-1)^{-1}$ for $c\le0$, with $\lambda_*=\sigma^2(1-|c|)/(1+|c|)$ the limit of $\lambda_{\min}(C_\nu)$.

\snote{Frequency-domain analysis}\label{S-sn:freq}

\subsection{White bound} Consider a stationary strategy whose record is linear in the signal with Gaussian noise independent of the signal, $y_{\mathcal C}(\Omega)=T(\Omega)\theta(\Omega)+n_{\rm out}(\Omega)$. Its Fisher information about the trajectory does not depend on the trajectory, and along a direction $v(t)$ it is $\int\frac{\dd\Omega}{2\pi}F_{\mathcal C}(\Omega)|v(\Omega)|^2$ with $F_{\mathcal C}=|T|^2/N_{\rm out}$. Proposition~\ref{S-prop:data} with a constant rate gives at most $J_Q\int v(t)^2\dd t=J_Q\int\frac{\dd\Omega}{2\pi}|v(\Omega)|^2$. Since this holds for all $v$, $F_{\mathcal C}(\Omega)\le J_Q$ at almost every frequency, which is Eq.~(\ref{eq:FC}).

\subsection{Errors of a linear sensor} Referred to the signal, the record is $\theta+n_{\mathcal C}$ with noise spectrum $N_{\mathcal C}=1/F_{\mathcal C}$. The smoothing error is that of the non-causal Wiener filter, Eq.~(\ref{eq:epsS}). The filtering error is that of the causal Wiener filter, obtained by spectral factorization of the record~\citeSI{S:wiener1949extrapolation,S:kailath2000linear}. For an Ornstein--Uhlenbeck signal, $S_\theta=\sigma^2/(\Omega^2+\chi^2)$, write $S_\theta+N_{\mathcal C}=|\Psi(\Omega)|^2$ with $\Psi$ causal and minimum phase. The causal Wiener filter then has the error
\begin{equation}
\epsilon_F^{\mathcal C}=C_\theta-\frac{C_\theta^2}{2\chi|\Psi(i\chi)|^2},
\label{S-eq:epsFPsi}
\end{equation}
with $\Psi$ evaluated at the point $i\chi$ of the half-plane in which it is analytic and nonzero, and the Poisson formula gives $\ln|\Psi(i\chi)|^2=\langle\ln(S_\theta+N_{\mathcal C})\rangle$, since the weight $S_\theta/(2\pi C_\theta)$ of the average $\langle\cdot\rangle$ of Eq.~(\ref{eq:epsF}) is the Poisson kernel at $i\chi$. With $e^{\langle\ln S_\theta\rangle}=C_\theta/2\chi$ this is Eq.~(\ref{eq:epsF}) for a response that is minimum phase. A latency $\tau_{\rm lat}$ turns filtering into prediction a time $\tau_{\rm lat}$ ahead, which gives the factor $e^{-2\chi\tau_{\rm lat}}$. For white noise of spectrum $N$ it gives $\sigma^2/(\chi+\zeta)$, with $\zeta=(\chi^2+\sigma^2/N)^{1/2}$, as does the formula of Ref.~\citeSI{S:yovits1955linear}.

\subsection{Chain and criteria} A record with noise spectrum $N_1\le N_2$ can simulate a record with $N_2$, by adding independent Gaussian noise of spectrum $N_2-N_1$ and applying the causal response of the second sensor. Hence its smoothing and filtering errors are not larger, which gives Eq.~(\ref{eq:chain}) with $N_1=N_Q\le N_{\min}=1/F_{\max}$ and $N_2=N_{\mathcal C}$. For a low-pass sensor with a minimum-phase response, Bode's gain--phase relation fixes the group delay at zero frequency, Eq.~(\ref{eq:bode})~\citeSI{S:bode1945network}. For a Lorentzian information spectrum, $F_{\mathcal C}=F_{\max}/(1+\Omega^2/\Delta\Omega_{\mathcal C}^2)$, $\int_0^\infty\ln(1+x^2)\,\dd x/x^2=\pi$ gives $\tau_{\mathcal C}=1/\Delta\Omega_{\mathcal C}$. The upper bound of Eq.~(\ref{eq:sandwich}) follows from Eq.~(\ref{eq:epsF}). Since $N_{\mathcal C}\ge N_{\min}$, $\ln h_{\mathcal C}\ge\ln h_{\max}+\ln(F_{\mathcal C}/F_{\max})$ with $h_{\max}=S_\theta/(S_\theta+N_{\min})$, and since $S_\theta\le\sigma^2/\Omega^2$ and $\ln(F_{\mathcal C}/F_{\max})\le0$, Eq.~(\ref{eq:bode}) gives $\langle\ln(F_{\mathcal C}/F_{\max})\rangle\ge-2\chi(\tau_{\mathcal C}-\tau_{\rm lat})$. Inserting both in Eq.~(\ref{eq:epsF}),
\begin{equation}
\begin{split}
\epsilon_F^{\mathcal C}&\le C_\theta-\big(C_\theta-\epsilon_F^Q(F_{\max})\big)e^{-2\chi\tau_{\mathcal C}}\le\\
&\le\epsilon_F^Q(F_{\max})+\sigma^2\tau_{\mathcal C},
\end{split}
\end{equation}
where the middle term is the error of a flat sensor at level $F_{\max}$ whose data are delayed by $\tau_{\mathcal C}$, i.e.\ of predicting its filtered estimate a time $\tau_{\mathcal C}$ ahead.

\subsection{Lorentzian pass band} 
\begin{figure}[ht]
\centering
\includegraphics[width=\linewidth]{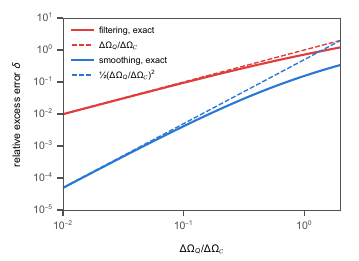}
\caption{\label{S-fig:lorentz}Relative excess error of filtering and smoothing for an Ornstein--Uhlenbeck signal ($\chi=\sigma=1$, $J_Q=10^4$) tracked by a sensor with a Lorentzian low-pass information spectrum at the level $F_{\max}=J_Q$, versus $\Delta\Omega_Q/\Delta\Omega_{\mathcal C}$. Solid lines: exact errors (steady-state Kalman filter and Eq.~(\ref{eq:epsS})). Dashed lines: leading terms of Eq.~(\ref{eq:excess}).}
\end{figure}

At high signal-to-noise ratio, $S_\theta\simeq\sigma^2/\Omega^2$ in the resolved band. For $F_{\max}=J_Q$ and $N_{\mathcal C}=N_Q(1+\Omega^2/\Delta\Omega_{\mathcal C}^2)$, the substitution $\Omega=\zeta_Qu$ in Eq.~(\ref{eq:epsS}) gives
\begin{subequations}
\begin{align}
\frac{\epsilon_S^{\mathcal C}}{\epsilon_S^Q}&=\frac1\pi\int_{-\infty}^{\infty}\frac{1+x^2u^2}{1+u^2+x^2u^4}\,\dd u=\nonumber\\
&=1+\frac{x^2}{2}+o(x^2),\\
x&=\frac{\zeta_Q}{\Delta\Omega_{\mathcal C}}\simeq\frac{\Delta\Omega_Q}{\Delta\Omega_{\mathcal C}},
\end{align}
\end{subequations}
using $\int u^2(1+u^2)^{-2}\dd u=\pi/2$. For filtering, Eq.~(\ref{eq:sandwich}) gives $\delta_F\le x$, and the exact error, computed from Eq.~(\ref{eq:epsF}) or from the Kalman filter, approaches this value for $x\to0$. A level below the rate multiplies both errors by $(J_Q/F_{\max})^{1/2}$ at high signal-to-noise ratio, since they scale as $J^{-1/2}$. Together these give Eq.~(\ref{eq:excess}) to leading order. Supplementary Figure~\ref{S-fig:lorentz} compares the leading terms with the exact excess errors. At $x=0.2$ they overestimate the exact excess by about $10\%$ for filtering and $40\%$ for smoothing, and at $x=0.05$ by about $3\%$ and $10\%$. For a sensor at a level below the rate, let $Y:=N_{\min}/N_Q-1$ be its excess noise and $w:=\Delta\Omega_Q/[\Delta\Omega_{\mathcal C}(1+Y)^{1/2}]$ the ratio of the band that it resolves to its pass band. At high signal-to-noise ratio the relative errors are then
\begin{subequations}\label{S-eq:lorclosed}
\begin{align}
1+\delta_F&=(1+Y)^{1/2}(1+2w)^{1/2},\\
1+\delta_S&=(1+Y)^{1/2}\,\frac{1+w}{(1+2w)^{1/2}},
\end{align}
\end{subequations}
whose leading terms are Eq.~(\ref{eq:excess}). The stationary Riccati equation of the low-pass model $\dot x_{\mathcal C}=\Delta\Omega_{\mathcal C}(\theta-x_{\mathcal C})$, read out with white noise, gives the first form, and the integral above gives the second. Both forms are exact at high signal-to-noise ratio and give the contours of Fig.~\ref{fig:sv}b.

\subsection{Two examples} (a)~A low-pass sensor with $F_{\max}=F_{\mathcal C}(0)=J_Q$ but $\Delta\Omega_{\mathcal C}<\Delta\Omega_Q$ fails criteria (ii) and (iii). By Supplementary Fig.~\ref{S-fig:lorentz}, its filtering error exceeds the bound by more than $70\%$, although its Fisher information on a static parameter is the largest possible. (b)~A resonant sensor centred at the frequency $\Omega_0$ of a narrow signal line, with $F_{\mathcal C}(\Omega_0)\simeq J_Q$ and a pass band wider than the resolved band around $\Omega_0$, approaches both bounds, although $F_{\mathcal C}(0)$ may be arbitrarily small. For band-pass sensors the same results hold for the envelope. Let the signal be a line at $\Omega_0$, $\theta=\theta_c\cos\Omega_0t+\theta_s\sin\Omega_0t$, with independent quadratures of spectrum $S_q$, so that $S_\theta(\Omega_0+\delta)\simeq\frac12S_q(\delta)$, and let $N_{\mathcal C}(\Omega_0+\delta)=N_{\mathcal C}(\Omega_0-\delta)$ over the band. Demodulation at $\Omega_0$ turns the record referred to the signal into two independent records of the quadratures, with the noise spectrum $2N_{\mathcal C}(\Omega_0+\delta)$, up to terms at $2\Omega_0$ that are negligible when all bandwidths are small compared with $\Omega_0$, and it turns the bounding model into two records with the white noise $2N_Q$. Each quadrature is then a low-pass problem with the information spectrum $F_{\mathcal C}(\Omega_0+\delta)/2$, whose delay~(\ref{eq:bode}) is the delay of the envelope, and the relative excess errors of the line are those of its quadratures. Equations~(\ref{eq:sandwich}) and~(\ref{eq:excess}) and the closed forms~\eqref{S-eq:lorclosed} therefore hold for a pass band symmetric about $\Omega_0$, as in example (b).  An asymmetric pass band couples the two quadratures.

\snote{Ensembles of qubits}\label{S-sn:qubits}

Atomic ensembles, one of the main platforms of quantum sensing, suffer dephasing, depolarization and relaxation, from collisions, inhomogeneous fields and the light that pumps and probes them, acting either on each atom or on the whole ensemble~\citeSI{S:budker2007optical}. Here we compute the rates for $N$ qubits of Table~\ref{tab:rates}. We take $H=\omega(t)\hat J_z$, with $\hat J_\gamma=\frac12\sum_i\hat\sigma_\gamma^{(i)}$, where $\gamma=x,y,z$, and $\hat J_\mp=\hat J_x\mp i\hat J_y=\sum_i\hat\sigma_\mp^{(i)}$. Since the noise operators do not depend on $\omega$, the zeroing condition is that the bracket of Eq.~\eqref{S-eq:betaL} vanish for $\Gamma=\hat J_z$, with a real $h_0$, complex $g_\mu$ and a Hermitian matrix $\mathfrak h$, ${\rm Re}\,\mathfrak h$ symmetric and ${\rm Im}\,\mathfrak h$ antisymmetric~\citeSI{S:demkowicz2017adaptive}. For Hermitian $L_\mu$, as for dephasing and depolarization, this reads
\begin{equation}
\begin{split}
&\hat J_z+h_0\id+2\sum_\mu{\rm Re}(g_\mu)\,L_\mu+{}\\
&+\frac12\sum_{\mu\nu}{\rm Re}(\mathfrak h_{\nu\mu})\{L_\nu,L_\mu\}+{}\\
&+\frac i2\sum_{\mu\nu}{\rm Im}(\mathfrak h_{\nu\mu})[L_\nu,L_\mu]=0,
\end{split}
\label{S-eq:zeroingqubits}
\end{equation}
and the rate is Eq.~\eqref{S-eq:rateS}, with $X_\mu=g_\mu\id+\sum_\nu\mathfrak h_{\mu\nu}L_\nu$.   

\subsection{Dephasing} 
The noise operators $L_i=\sqrt{\kappa_l/2}\,\hat\sigma_z^{(i)}$ and $L_c=\sqrt{\kappa_c}\,\hat J_z$ commute, so ${\rm Im}\,\mathfrak h$ does not enter, and the only anticommutator of one qubit is $\{L_i,L_i\}=\kappa_l\id$. Since the bound is convex in the coefficients, we take the gauge invariant under the permutations of the qubits, $g_i=g$ and ${\rm Re}(\mathfrak h_{ii})=s$ for all $i$, with $g_c$ for the collective operator. The imaginary parts of $g$ and $g_c$ do not enter Eq.~\eqref{S-eq:zeroingqubits} and only add a positive multiple of $\id$ to $\sum_\mu X_\mu^\dagger X_\mu$, so we take $g$ and $g_c$ real. The anticommutators contribute $N\kappa_l s\,\id/2$, which $h_0=-N\kappa_l s/2$ cancels, and, with $\sum_i\hat\sigma_z^{(i)}=2\hat J_z$, Eq.~\eqref{S-eq:zeroingqubits} reduces to $\frac12+\sqrt{2\kappa_l}\,g+\sqrt{\kappa_c}\,g_c=0$. With $X_i=g\id+sL_i$ and $X_c=g_c\id$, $\sum_\mu X_\mu^\dagger X_\mu=(Ng^2+N\kappa_l s^2/2+g_c^2)\id+2\sqrt{2\kappa_l}\,gs\,\hat J_z$. The eigenvalues of $\hat J_z$ range from $-N/2$ to $N/2$, so, whatever the signs of $g$ and $s$, one of them has the sign of $gs$, and the norm is $Ng^2+N\kappa_l s^2/2+g_c^2+N\sqrt{2\kappa_l}\,|gs|\ge Ng^2+g_c^2$, with equality at $s=0$. The best gauge thus has $s=0$ and $h_0=0$, and the rate follows from minimizing $Ng^2+g_c^2$ under the constraint above. This is the minimization at the end of Supplementary Note~\ref{S-sn:data}, $\min\sum_\mu A_\mu x_\mu^2$ under $\sum_\mu a_\mu x_\mu=e$, with $\bm x=(g,g_c)$, $\bm A=(N,1)$, $\bm a=(\sqrt{2\kappa_l},\sqrt{\kappa_c})$ and $e=-\frac12$, whose minimum $e^2/\sum_\mu(a_\mu^2/A_\mu)=1/[4(2\kappa_l/N+\kappa_c)]$ gives $J_Q=1/(\kappa_c+2\kappa_l/N)$.

\subsection{Depolarization} The noise operators are $L_{i\gamma}=\sqrt{\kappa_l/2}\,\hat\sigma_\gamma^{(i)}$ and $L_{c\gamma}=\sqrt{\kappa_c}\hat J_\gamma$, with $\gamma=x,y,z$. Operators of different qubits commute, so that $\hat\sigma_z^{(i)}$ can come only from $L_{iz}$, $L_{cz}$ and the commutators $[\hat\sigma_x^{(i)},\hat\sigma_y^{(i)}]=2i\hat\sigma_z^{(i)}$, $[\hat J_x,\hat J_y]=i\hat J_z$ and $[\hat\sigma_x^{(i)},\hat J_y]=[\hat J_x,\hat\sigma_y^{(i)}]=i\hat\sigma_z^{(i)}$, the last two present only when both noises act. The invariant gauge built on them has $g_{iz}=g$, $g_{cz}=g_c$, ${\rm Im}(\mathfrak h_{(ix),(iy)})=-y$, ${\rm Im}(\mathfrak h_{(cx),(cy)})=-y_c$, ${\rm Im}(\mathfrak h_{(ix),(cy)})={\rm Im}(\mathfrak h_{(cx),(iy)})=-w/2$ and, for the anticommutators of one qubit, ${\rm Re}(\mathfrak h_{(ix),(ix)})={\rm Re}(\mathfrak h_{(iy),(iy)})=s$ and ${\rm Re}(\mathfrak h_{(iz),(iz)})=s'$, with all other coefficients zero. Equation~\eqref{S-eq:zeroingqubits} holds if $h_0=-N\kappa_l(s+s'/2)$ and $\frac12+\sqrt{2\kappa_l}\,g+\kappa_l y+\sqrt{\kappa_c}\,g_c+\frac{\kappa_c}2y_c+\sqrt{\frac{\kappa_l\kappa_c}2}\,w=0$. The expression for $X_\mu$ gives
\begin{equation}
\begin{split}
\sum_\mu X_\mu^\dagger X_\mu&=C\,\id+K\big(\hat J^2-\hat J_z^2\big)+{}\\
&+N\kappa_l\big(s^2+\tfrac12s'^2\big)\id+2b\hat J_z,
\end{split}
\label{S-eq:depolsum}
\end{equation}
with $C=Ng^2+N\kappa_l y^2+g_c^2$, $K=\big(\sqrt{\kappa_c}\,y_c+\sqrt{\kappa_l/2}\,w\big)^2+\frac14N\kappa_cw^2+\sqrt{2\kappa_l\kappa_c}\,yw$ and $b=s\big(2\kappa_l y+\sqrt{\kappa_l\kappa_c/2}\,w\big)+\sqrt{2\kappa_l}\,gs'$. Its eigenvalues on the states $|j,m\rangle$ of $\hat J^2$ and $\hat J_z$ are $C+N\kappa_l(s^2+\frac12s'^2)+\xi K+2bm$, with $\xi=j(j+1)-m^2$, and the norm is the largest of them. The states with $m$ and $-m$ have the same $\xi$, and one of them has $bm\ge0$. Its eigenvalue is therefore at least $C+\xi K$, which is the eigenvalue at $s=s'=0$, where $b=0$. The norm is therefore smallest at $s=s'=0$, which, with $h_0=0$, is a valid gauge. The values of $\xi$ range from $\xi_{\min}$, which is $0$ for even and $\frac12$ for odd $N$, to $\xi_{\max}$, which is $\frac14N(N+2)$ for even and $\frac14[N(N+2)-1]$ for odd $N$. Since $C+\xi K$ is linear in $\xi$, the norm is $C+\xi_{\max}K$ if $K\ge0$ and $C+\xi_{\min}K$ if $K<0$, so that it is at least $C+\upsilon K$ for every $\upsilon\in[\xi_{\min},\xi_{\max}]$. Minimizing over the coefficients $\bm x=(g,y,g_c,y_c,w)$ that satisfy the constraint, and then maximizing over $\upsilon$,
\begin{equation}
\begin{split}
J_Q&=4\min_{\bm x}\Big\|\sum_\mu X_\mu^\dagger X_\mu\Big\|\ge\\
&\ge 4\max_{\upsilon\in[\xi_{\min},\xi_{\max}]}\min_{\bm x}\,(C+\upsilon K)=\\
&=4\min_{\bm x}\,(C+\bar\upsilon K),
\end{split}
\end{equation}
where $\bar\upsilon$ is the value of $\upsilon$ at which the maximum is reached. With $C+\upsilon K=\bm x^\TT A\bm x$ and the constraint written as $\bm a^\TT\bm x=e$, where $\bm a=(\sqrt{2\kappa_l},\kappa_l,\sqrt{\kappa_c},\kappa_c/2,\sqrt{\kappa_l\kappa_c/2})$ and $e=-\frac12$, this is the minimization at the end of Supplementary Note~\ref{S-sn:data} with the diagonal $A_\mu$ replaced by the matrix $A$. The minimum, reached at $\bm x^*(\upsilon)=eA^{-1}\bm a/\bm a^\TT A^{-1}\bm a$, is $e^2/\bm a^\TT A^{-1}\bm a=1/4[\kappa_c+2\kappa_l/N+f(\upsilon)]$, with
\begin{equation}
f(\upsilon)=\frac{N^2\kappa_c+2N\kappa_l+\upsilon\,[4\kappa_l(N-2)-2\kappa_c]}{4\upsilon(N^2-2\upsilon)}.
\end{equation}
The function $f$ has a single minimum, at $\upsilon_*=N^2/[2(1+R)]$, with $R=(N-1)\sqrt{2\kappa_l/(2\kappa_l+N\kappa_c)}$ and $f(\upsilon_*)=(\kappa_c+2\kappa_l/N)(1+R)^2/2N^2$, and decreases for $\upsilon<\upsilon_*$. Since $R\le N-1$, $\upsilon_*\ge N/2>\xi_{\min}$. The bound $J_Q\ge[\kappa_c+2\kappa_l/N+f(\upsilon)]^{-1}$, valid for every $\upsilon\in[\xi_{\min},\xi_{\max}]$, is largest where $f$ is smallest on this interval. If $\upsilon_*\le\xi_{\max}$, the minimum of $f$ lies in $[\xi_{\min},\xi_{\max}]$ (since $R\le N-1$, $\upsilon_*\ge N/2>\xi_{\min}$), and the best bound is at $\bar\upsilon=\upsilon_*$. If $\upsilon_*>\xi_{\max}$, $f$ decreases over the whole of $[\xi_{\min},\xi_{\max}]$, so its smallest value there is $f(\xi_{\max})$, and the best bound is at $\bar\upsilon=\xi_{\max}$.

The gauge $\bm x^*(\bar\upsilon)$ gives equality in $J_Q\ge[\kappa_c+2\kappa_l/N+f(\bar\upsilon)]^{-1}$. To see this, we need the sign of $K$ at $\bm x^*(\upsilon)$. By the chain rule,
\begin{equation}
\begin{split}
&\frac{\mathrm d}{\mathrm d\upsilon}\Big[C\big(\bm x^*(\upsilon)\big)+\upsilon K\big(\bm x^*(\upsilon)\big)\Big]=\\
&\quad=K\big(\bm x^*(\upsilon)\big)+2A\bm x^*(\upsilon)\cdot\frac{\mathrm d\bm x^*(\upsilon)}{\mathrm d\upsilon}=\\
&\quad=K\big(\bm x^*(\upsilon)\big),
\end{split}
\end{equation}
since the gradient $2A\bm x^*$ is parallel to $\bm a$, whereas $\mathrm d\bm x^*/\mathrm d\upsilon$ is orthogonal to $\bm a$, as $\bm a^\TT\bm x^*(\upsilon)=e$ for every $\upsilon$. With the minimum above, $K(\bm x^*(\upsilon))=-f'(\upsilon)/4[\kappa_c+2\kappa_l/N+f(\upsilon)]^2$. If $\bar\upsilon=\upsilon_*$, then $f'=0$ and $K(\bm x^*)=0$, so that Eq.~\eqref{S-eq:depolsum} is proportional to $\id$ and its norm is $C$. If $\bar\upsilon=\xi_{\max}<\upsilon_*$, then $f'<0$ and $K(\bm x^*)>0$, so that the norm is $C+\xi_{\max}K$. Therefore
\begin{equation}
J_Q=\begin{cases}\dfrac1{(\kappa_c+2\kappa_l/N)\big[1+\frac{(1+R)^2}{2N^2}\big]},&\upsilon_*\le\xi_{\max},\\[12pt]\dfrac1{\kappa_c+2\kappa_l/N+f(\xi_{\max})},&\upsilon_*>\xi_{\max}.\end{cases}
\label{S-eq:depolJQ}
\end{equation}
Since $R$ decreases from $N-1$ at $\kappa_c=0$ to $0$ for $\kappa_c/\kappa_l\to\infty$, the second regime, $R<N^2/2\xi_{\max}-1$, is that of a strong collective noise, $\kappa_c\gg\kappa_l$. It never occurs for $N=2$, for which $N^2/2\xi_{\max}=1$. For local depolarization alone, $\kappa_c=0$, the first case gives $J_Q=N/3\kappa_l$. For collective depolarization alone, $\kappa_l=0$, the second gives $f(\xi_{\max})=\kappa_c/4\xi_{\max}$ and $J_Q=1/[(1+1/4\xi_{\max})\kappa_c]$. Equation~\eqref{S-eq:depolJQ} is the entry of Table~\ref{tab:rates}.

\subsection{Relaxation} The noise operators $L_i=\sqrt{\kappa_l/2}\,\hat\sigma_-^{(i)}$ are not Hermitian, and the condition is that the bracket of Eq.~\eqref{S-eq:betaL} vanish for $\Gamma=\hat J_z$, i.e.\ $\hat J_z+h_0\id+\sum_i\big(g_i^*L_i+g_iL_i^\dagger\big)+\sum_{ij}\mathfrak h_{ji}L_j^\dagger L_i=0$. Products over the qubits of $\id$, $\hat\sigma_\pm$ and $\hat\sigma_+\hat\sigma_-=|{\uparrow}\rangle\langle{\uparrow}|$ are linearly independent, so the coefficient of each must vanish. With $\hat J_z=\sum_i\hat\sigma_+^{(i)}\hat\sigma_-^{(i)}-\frac N2$, the identity gives $h_0=\frac N2$, the terms $\hat\sigma_\pm^{(i)}$ give $g_i=0$, the flip-flop terms $\hat\sigma_+^{(j)}\hat\sigma_-^{(i)}$, $i\ne j$, give $\mathfrak h_{ji}=0$, and the terms $\hat\sigma_+^{(i)}\hat\sigma_-^{(i)}$ give $\mathfrak h_{ii}=-2/\kappa_l$. The zeroing gauge is thus unique, $X_i=-\sqrt{2/\kappa_l}\,\hat\sigma_-^{(i)}$, and $\sum_iX_i^\dagger X_i=\frac2{\kappa_l}(\hat J_z+\frac N2)$, of norm $2N/\kappa_l$, so that $J_Q=8N/\kappa_l$. Excitation gives the same.

\subsection{Relaxation with collective noise} The noise operators are $L_i=\sqrt{\kappa_l/2}\,\hat\sigma_-^{(i)}$ and $L_c=\sqrt{\kappa_c}\,\hat J_-=\sqrt{\kappa_c}\sum_i\hat\sigma_-^{(i)}$. Together they give the dissipator $\sum_{ij}(\frac{\kappa_l}2\delta_{ij}+\kappa_c)\big(\hat\sigma_-^{(i)}\rho\,\hat\sigma_+^{(j)}-\frac12\{\hat\sigma_+^{(j)}\hat\sigma_-^{(i)},\rho\}\big)$, in which the coefficient $\frac{\kappa_l}2\delta_{ij}+\kappa_c$ of each pair $(i,j)$ forms the $N\times N$ matrix of rates $\frac{\kappa_l}2\id_N+\kappa_c\bm 1\bm 1^\TT$, with $\bm 1=(1,\dots,1)$. This matrix has the eigenvalue $\kappa_0=\frac{\kappa_l}2+N\kappa_c$ on $\bm u_0=\bm 1/\sqrt N$ and $\kappa_a=\frac{\kappa_l}2$ on $N-1$ orthonormal vectors $\bm u_a$ orthogonal to $\bm u_0$. We define $M_a=\sqrt{\kappa_a}\sum_iu_{ai}\hat\sigma_-^{(i)}$, $a=0,\dots,N-1$, so that $M_0=\sqrt{\kappa_0/N}\,\hat J_-$. Then $L_\mu=\sum_aU_{\mu a}M_a$, with $U_{ia}=u_{ai}\sqrt{\kappa_l/2\kappa_a}$ and $U_{ca}=\delta_{a0}\sqrt{N\kappa_c/\kappa_0}$, and the $N$ columns of this $(N+1)\times N$ matrix are orthonormal, $\sum_\mu U_{\mu a}U_{\mu b}=\delta_{ab}$. Hence $\sum_\mu L_\mu\rho L_\mu^\dagger=\sum_{ab}\sum_\mu U_{\mu a}U_{\mu b}M_a\rho M_b^\dagger=\sum_aM_a\rho M_a^\dagger$ and $\sum_\mu L_\mu^\dagger L_\mu=\sum_aM_a^\dagger M_a$, so that $\sum_\mu\mathcal D[L_\mu]=\sum_a\mathcal D[M_a]$. The bound is also the same. Inserting $L_\mu=\sum_aU_{\mu a}M_a$ in Eq.~\eqref{S-eq:betaL}, a gauge for the $L_\mu$ is one for the $M_a$ with $\bm g'=U^\TT\bm g$ and $\mathfrak h'=U^\TT\mathfrak hU$, for which $\bm X'=U^\TT\bm X$. Then $\sum_\mu X_\mu^\dagger X_\mu-\sum_aX_a'^\dagger X'_a=\sum_{\mu\nu}X_\mu^\dagger(\id-UU^\TT)_{\mu\nu}X_\nu$ is positive semidefinite, since $\id-UU^\TT$ is a projector, so the norm does not increase. Conversely, $\bm g=U\bm g'$ and $\mathfrak h=U\mathfrak h'U^\TT$ map a gauge for the $M_a$ to one for the $L_\mu$ with $\bm X=U\bm X'$ and, as $U^\TT U=\id_N$, the same $\sum X^\dagger X$. The minima are therefore equal, and we use the $M_a$.

In the zeroing condition with the $M_a$ in place of the $L_i$, the linear terms multiply $\hat\sigma_-^{(i)}$ by $\sum_a\sqrt{\kappa_a}\,g_a^*u_{ai}$, which vanishes for all $i$ only if $g_a=0$. The quadratic terms are $\sum_{ab}\mathfrak h_{ba}M_b^\dagger M_a=\sum_{ij}Q_{ij}\hat\sigma_+^{(i)}\hat\sigma_-^{(j)}$, with $Q_{ij}=\sum_{ab}u_{bi}\sqrt{\kappa_b}\,\mathfrak h_{ba}\sqrt{\kappa_a}\,u_{aj}$. As for local relaxation, they must cancel the flip-flop terms and give $-\hat J_z$, so that $Q=-\id_N$, i.e.\ $\mathfrak h_{ab}=-\delta_{ab}/\kappa_a$ since the $\bm u_a$ are orthonormal, with $h_0=\frac N2$. The zeroing gauge is again unique, with $X_a=-M_a/\kappa_a$, and no minimization is needed. Since the $\bm u_a$ form an orthonormal basis of $\mathbb R^N$, $\sum_au_{ai}u_{aj}=\delta_{ij}$, so that $\sum_aM_a^\dagger M_a/\kappa_a=\sum_{ij}\sum_au_{ai}u_{aj}\,\hat\sigma_+^{(i)}\hat\sigma_-^{(j)}=\sum_i\hat\sigma_+^{(i)}\hat\sigma_-^{(i)}=\hat J_z+\frac N2$. With this and $M_0^\dagger M_0/\kappa_0=\hat J_+\hat J_-/N$,
\begin{equation}
\begin{split}
\sum_aX_a^\dagger X_a&=\sum_a\frac{M_a^\dagger M_a}{\kappa_a^2}=\\
&=\frac2{\kappa_l}\Big(\hat J_z+\frac N2\Big)-\Big(\frac2{\kappa_l}-\frac1{\kappa_0}\Big)\frac{\hat J_+\hat J_-}{N}.
\end{split}
\end{equation}
Since $\hat J_+\hat J_-|j,m\rangle=(j+m)(j-m+1)|j,m\rangle$, the eigenvalues are $\frac2{\kappa_l}(m+\frac N2)-(\frac2{\kappa_l}-\frac1{\kappa_0})(j+m)(j-m+1)/N$. As $\frac2{\kappa_l}-\frac1{\kappa_0}\ge0$, they are convex in $m$ and largest at $m=\pm j$. At $m=-j$ the eigenvalue is $\frac2{\kappa_l}(\frac N2-j)$, and at $m=j$ it is $\frac2{\kappa_l}(j+\frac N2)-\frac{2j}N(\frac2{\kappa_l}-\frac1{\kappa_0})$, which is not smaller and, for $N\ge2$, increases with $j$. The norm is therefore reached at $j=m=\frac N2$, where it is $\frac2{\kappa_l}(N-1)+\frac1{\kappa_0}$, and
\begin{equation}
J_Q=\frac{8(N-1)}{\kappa_l}+\frac{8}{\kappa_l+2N\kappa_c},
\end{equation}
which is $8N/\kappa_l$ for $\kappa_c=0$ and decreases to $8(N-1)/\kappa_l$ for $\kappa_c\to\infty$: collective relaxation removes at most the contribution of one qubit. For collective relaxation alone, $\kappa_l=0$, the $\kappa_a$ with $a\ge1$ vanish, so that $Q$ has rank one and cannot equal $-\id_N$ for $N\ge2$: there is no zeroing gauge.
\subsection{\texorpdfstring{Comparison with static parameters and attainability}{Comparison with static parameters and attainability}} The rates are derived directly in continuous time. For local noise they recover the channel-extension bounds of Ref.~\citeSI{S:demkowicz-dobrzanski_elusive_2012} in the limit of short steps. A step of duration $\dd t$ is a channel with $\eta=e^{-\kappa_l\dd t}$ for dephasing (coherence), $\eta=e^{-2\kappa_l\dd t}$ for depolarization (Bloch radius) and $\eta=e^{-\kappa_l\dd t/2}$ for relaxation (excited population). The bounds per qubit and use on the information about the phase $\omega\,\dd t$, $\eta^2/(1-\eta^2)$, $2\eta^2/[(1-\eta)(1+2\eta)]$ and $4\eta/(1-\eta)$, multiplied by $\dd t^2$ and divided by $\dd t$, tend to $1/2\kappa_l$, $1/3\kappa_l$ and $8/\kappa_l$, the entries of Table~\ref{tab:rates} per qubit for local noise. These bounds are attained asymptotically in $N$ by parallel strategies with noiseless ancillas~\citeSI{S:zhou2021asymptotic}, and for dephasing also without ancillas, by spin-squeezed states~\citeSI{S:demkowicz2014using}. For general local noise, fast error correction turns each qubit, with a noiseless ancilla, into a logical qubit under dephasing, and spin squeezing of the logical qubits reaches the rate for optimized codes~\citeSI{S:zhou2020optimal,S:zhou2021asymptotic}. Codes that entangle many qubits do the same without ancillas~\citeSI{S:zhou2024achieving}. These results hold for a static parameter.

\subsection{Attainability for dephasing} Collective dephasing $\kappa_c\mathcal D[\hat J_z]$ is the average over a white random field $\xi(t)$, with $\expect[\xi(t)\xi(t')]=\kappa_c\delta(t-t')$, in $H=[\omega(t)+\xi(t)]\hat J_z$. No strategy can tell $\xi$ from the signal. Local dephasing $\frac{\kappa_l}2\sum_i\mathcal D[\hat\sigma_z^{(i)}]$ acts on each atom.  Its adjoint, $\mathcal D^\dagger(\hat A)=\frac{\kappa_l}2\sum_i\big(\hat\sigma_z^{(i)}\hat A\,\hat\sigma_z^{(i)}-\hat A\big)$, gives $\mathcal D^\dagger(\hat J_y)=-\kappa_l\hat J_y$ and $\mathcal D^\dagger(\hat J_y^2)=2\kappa_l(N/4-\hat J_y^2)$ for any $N$, so that it damps $\hat J_y$ at the rate $\kappa_l$ and makes it diffuse with the coefficient $\kappa_l N/2$. Together they give the floor $N_Q=\kappa_c+2\kappa_l/N$ of the bounding model. The probe light, which measures $\hat J_y$ with the measurement strength $M$ and the efficiency $\eta$, is part of the strategy, and so is a feedback field $u(t)\hat J_z$. 

\emph{Gaussian description.} The co-moving Gaussian equations of Ref.~\citeSI{S:amoros-binefa_noisy_2025} close the hierarchy of the moments of $\hat{\vec J}$ at second order, with the measurement, both dephasings and the feedback. 
With the field-compensating feedback $u=-\tilde\omega$ of that reference, $\omega+u$ and $\langle\hat J_y\rangle$ stay small, the coupling between $\hat J_y$ and the fluctuations of $\hat J_x$ becomes negligible, and the equations reduce to the linear model below.

\emph{Classical model.} In the linear Gaussian regime of the Methods, the mean and the variance $V$ of $\hat J_y$ obey the Kalman--Bucy equations~\citeSI{S:kalman1960new}, for an observer who knows $\omega$, of the classical model $\dd\varphi=e^{-rt/2}[(\omega+u)\,\dd t+\sqrt{\kappa_c}\,\dd W_c]+\sqrt{2\kappa_l/N}\,\dd W_l-\kappa_l\varphi\,\dd t$, $\dd y=N\sqrt{\eta M}\,\varphi\,\dd t+\dd W$, with $\dd y=\dd I/\sqrt\eta$, in which $\langle\hat J_y\rangle/J$ and $V/J^2$ are the estimate of the precession angle $\varphi$ and its error. Indeed, the conditional variance $P$ of $\varphi$ in that model obeys $\dot P=\kappa_ce^{-rt}+2\kappa_l/N-2\kappa_lP-\eta MN^2P^2$, which is the equation of $V=J^2P$, and $P(0)=1/N$ is the projection noise $V(0)=J/2$. The damping of $\langle\hat J_y\rangle$ and $V$ by the collective dephasing, of relative order $\kappa_ct^*$, is neglected, while its diffusion $\kappa_ce^{-rt}$ is kept.
The local noise is not multiplied by $e^{-rt/2}$, because it acts on each atom and not through the mean spin. The two descriptions have the same innovation, hence the same likelihood for any record~\citeSI{S:wiseman2009quantum}, so that the errors of any estimate of $\omega$ are those of the classical model with $\omega$ added to its state, for which the KF and the RTS smoother are optimal~\citeSI{S:kalman1960new,S:RTS}. The feedback enters as a known input and does not change their errors. This model gives, at all times, the filtering error of the equations of Refs.~\citeSI{S:amoros-binefa_noisy_2021,S:amoros-binefa_noisy_2025}, Eq.~(\ref{eq:atomsmodel}), for the state $(\langle\hat J_y\rangle,\omega)$ with correlated noises. Zhang and M{\o}lmer~\citeSI{S:zhang2020estimating} also used a linear Gaussian model to filter and smooth an Ornstein--Uhlenbeck field, without feedback. Both the sensor and the bounding model start from the stationary variance $C_\omega=\sigma^2/2\chi$ of the field. 

\emph{Noise referred to the signal.} For $rt\ll1$ the model is $\dot\varphi=\omega+u+\xi-\kappa_l\varphi$, with $\xi$ white of intensity $N_Q$, and $\dd y=N\sqrt{\eta M}\,\varphi\,\dd t+\dd W$. The dephasing makes the angle diffuse and the light reads it with the white imprecision $S_{\rm imp}=1/(\eta MN^2)$. Since $\varphi(\Omega)=[\omega(\Omega)+\xi(\Omega)]/(\kappa_l-i\Omega)$, the noise referred to the signal is $N_{\mathcal C}(\Omega)=N_Q+(\Omega^2+\kappa_l^2)S_{\rm imp}\simeq N_Q(1+\Omega^2t^{*2})$, up to $\kappa_l^2t^{*2}$, where $t^*=1/(N\sqrt{\eta MN_Q})$ is the time the measurement needs to resolve the diffusion of the angle, and 
\begin{subequations}
\begin{align}
F_{\mathcal C}(\Omega)&=\frac{1/N_Q}{1+\Omega^2t^{*2}},\\
\Delta\Omega_{\mathcal C}&=\frac1{t^*}=N\sqrt{\eta MN_Q}.
\end{align}
\end{subequations}
The level from the exact $N_C(\Omega)$ is $F_{\max}=J_Q/(1+\kappa_l^2t^{*2})\simeq J_Q$, criterion~(i), for any efficiency. For $\kappa_lt^*\ll1$ the whitened response $1/(\sqrt{N_Q}-i\Omega\sqrt{S_{\rm imp}})$ is minimum phase without latency, with the delay $\tau_{\mathcal C}=t^*$, so that the results of Supplementary Note~\ref{S-sn:freq} apply. The pass band and the delay improve with the number of atoms (Fig.~\ref{fig:atoms}b).
With the factor $e^{-rt/2}$ of the classical model kept, the local part of the floor referred to the field grows as $(2\kappa_l/N)e^{rt}$ as the mean spin shortens, by about $10\%$ at $rt=0.1$. The collective part stays constant, since it shrinks together with the signal.

\emph{Closed forms.} For an Ornstein--Uhlenbeck frequency, $S_\omega=\sigma^2/(\Omega^2+\chi^2)$, and with $w=\zeta_Qt^*$, $v=\chi t^*$, and up to corrections of order $\kappa_l^2t^{*2}$,
\begin{equation}
S_\omega+N_{\mathcal C}=N_Qt^{*2}\,\frac{(\Omega^2+p_1^2)(\Omega^2+p_2^2)}{\Omega^2+\chi^2},
\end{equation}
with $ p_1p_2=w/t^{*2}$, $p_1+p_2=Z/t^*$ and ${Z}=\big(1+2w+v^2\big)^{1/2}.$ 
Equation~(\ref{eq:epsS}) is then a sum of two elementary integrals which give $\epsilon_S=(\sigma^2/2\zeta_Q)(1+w)/{Z}$. For filtering, we take Supplementary Eq.~\eqref{S-eq:KFRTScont} for the state $(\varphi,\omega)$, with $S=0$ and $\kappa_l\to0$. In the stationary regime the KF whitens the record, so that the eigenvalues of its matrix $F-KH$ are the stable roots $-p_1$ and $-p_2$. This fixes the gain from which the stationary equation gives $\epsilon_F=N_Q\,Z\,(w-vZ+v^2)/t^*$.
With $\epsilon_F^Q=N_Q(\zeta_Q-\chi)$ these give $\epsilon_F/\epsilon_F^Q={Z}(w-v{Z}+v^2)/(w-v)$ and $\epsilon_S/\epsilon_S^Q=(1+w)/{Z}$, which reduce for $\chi t^*\ll1$ to the closed forms~(\ref{eq:atomsclosed}) of the Methods. The filtering error coincides with Eq.~(\ref{eq:epsF}) evaluated with $N_{\mathcal C}$, and  $\epsilon_S$ with the stationary value of the RTS equation in Supplementary Eq.~\eqref{S-eq:KFRTScont}. To leading order in $t^*$, $\delta_F=(\zeta_Q-\chi)\,t^*$ and $\delta_S=\frac12(\zeta_Q^2-\chi^2)\,t^{*2}$, i.e.\ Eq.~(\ref{eq:excess}) with $F_{\max}=J_Q$ and $\Delta\Omega_{\mathcal C}=1/t^*$ at high signal-to-noise ratio, where $\Delta\Omega_Q\simeq\zeta_Q\simeq\sigma/\sqrt{N_Q}$ and $\Delta\Omega_Qt^*\simeq\sigma/[\sqrt{\eta M}(N\kappa_c+2\kappa_l)]$. The KF and the RTS smoother therefore approach the bounds for $N\kappa_c+2\kappa_l\gg\sigma/\sqrt{\eta M}$ (Fig.~\ref{fig:atoms}b). For the parameters of the figure, $\Delta\Omega_Qt^*=0.158$ at $N=10^6$, and the excess is $14.7\%$ for filtering and $0.95\%$ for smoothing. When the local noise dominates, $\Delta\Omega_Qt^*\to\sigma/(2\kappa_l\sqrt{\eta M})=0.32$, independent of $N$, and the excess saturates at $28\%$ and $3.0\%$. A time $\tau$ after $T_f$ the prediction has the error $C_\omega-(C_\omega-\epsilon_F)e^{-2\chi\tau}$, with a relative excess below that of the KF. 

\emph{Validity.} The linear description holds for $N\gg1$ and $t\ll1/r$, the time over which the measurement and the dephasing shorten the mean spin. The back-action rotates the spin about $y$ by a random angle of variance $Mt$. This leaves $\hat J_y$ unchanged but makes the component $\hat J_x$ random, with a relative variance of about $(Mt)^2/2$. The precession $\dd\hat J_y=(\omega+u)\hat J_x\,\dd t$ thus carries a random gain, which the linear model replaces by its mean $e^{-Mt/2}$. Without feedback the record fixes only the product of $\omega$ and this gain, and the estimate of $\omega$ acquires an extra error of about $C_\omega(Mt)^2/2$. Relative to $\epsilon_F^Q\simeq\sigma^2/\zeta_Q$ this is $(\zeta_Q/4\chi)(Mt)^2$, which reaches one at $Mt=2(\chi/\zeta_Q)^{1/2}$, i.e.\ at $t\simeq0.4\,\mu$s for Fig.~\ref{fig:atoms}, close to $T_f=0.5\,\mu$s. Averaging over the filter memory lowers this estimate by the factor $1-3/(\zeta_Qt)$, to first order in $1/(\zeta_Qt)$, and moves the crossing to $T_f$. With the feedback the gain multiplies only the residual $\omega+u$, of variance close to $\epsilon_F$, and the extra error drops to about $\epsilon_F(Mt)^2/2$, below $0.2\%$ of $\epsilon_F$ up to $T_f$. 

Figure~\ref{fig:atoms}a shows both strategies. We compute its dotted curves, without feedback, exactly in this random-gain model, in which the error is linear in the fluctuations of the gain. 
The factors $e^{-rt/2}$ vary slowly on the time scales of the estimator, and to leading order in $r/\zeta_Q$ they replace $t^*$ by $t^*e^{rt/2}$. Tracking at the bound over many memory times therefore requires $r\ll\Delta\Omega_Q$. When the local noise dominates, the bound is approached only in the window $\sigma^2/4\eta\kappa_l^2\ll M$, $r\ll\Delta\Omega_Q$, which for Fig.~\ref{fig:atoms} at $N=10^6$ reads $10^4\ll M=10^5$ and $r=2\times10^5\ll2.2\times10^7\,$s$^{-1}.$ 

\snote{Optical phase tracking with loss}\label{S-sn:optical}

This note gives what is needed to obtain Fig.~\ref{fig:exp}. The three experiments, Wheatley et al.~\citeSI{S:wheatley2010adaptive}, Yonezawa et al.~\citeSI{S:yonezawa2012quantum} and Iwasawa et al.~\citeSI{S:iwasawa2013quantum}, share one setup. We first describe it and its photon budget. Its photon flux oscillates in time, and we prove two corollaries of Theorem~\ref{thm:main} that let the bounds use the time-averaged flux. We then present the model of the homodyne detection with a phase lock used in the experiments, find the pump that is best for the same setup, and give the bound of Tsang~\citeSI{S:tsang2013quantum} for a given light. Finally, we give the parameters of each experiment and compare them with the bounds.

\subsection{Setup and photon budget} 
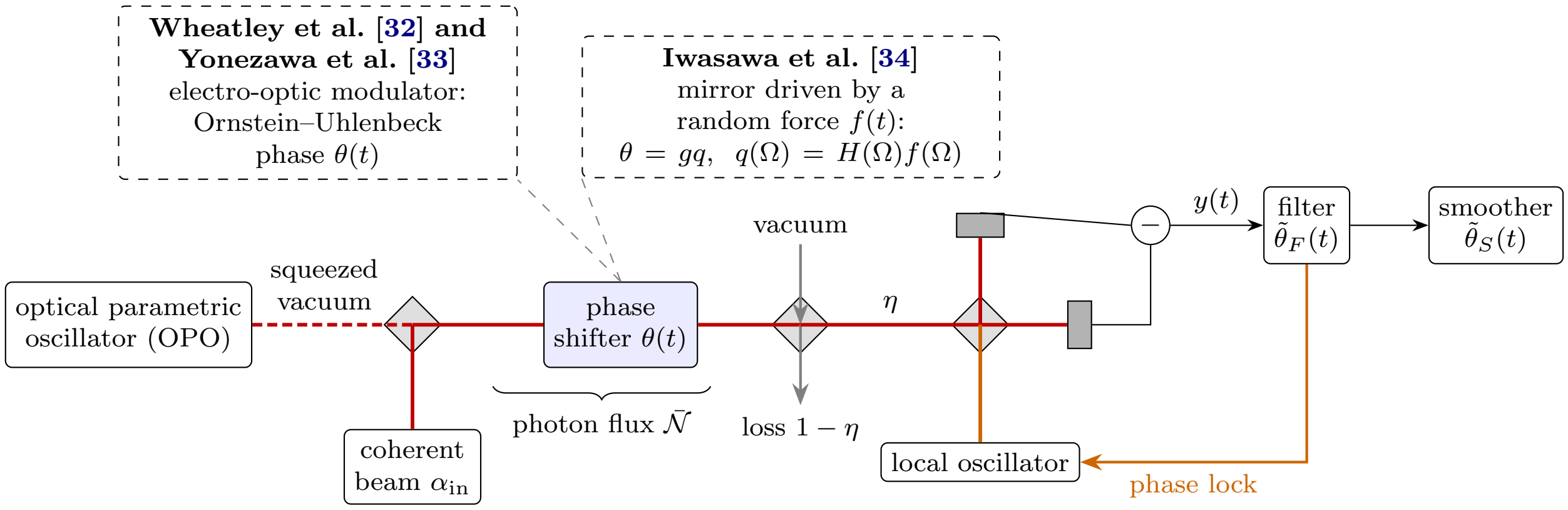
\begin{figure*}[t]
\centering
\begin{tikzpicture}[font=\footnotesize,>=Stealth,
  beam/.style={red!75!black,line width=1.1pt},
  sqz/.style={red!75!black,line width=1.1pt,dash pattern=on 3pt off 1.5pt},
  box/.style={draw,rounded corners=2pt,align=center,fill=white,inner sep=3pt},
  bs/.style={draw,fill=gray!25,minimum size=4.2mm,inner sep=0pt,rotate=45},
  det/.style={draw,fill=gray!60,minimum width=2.5mm,minimum height=5mm,inner sep=0pt}]
\node[box,minimum width=17mm,minimum height=9mm] (opo) at (0.3,0) {optical parametric\\oscillator (OPO)};
\node[bs] (bs1) at (3.3,0) {};
\draw[sqz] (opo.east) -- (bs1.center) node[pos=0.45,above=1pt,align=center,text=black]{squeezed\\vacuum};
\node[box] (coh) at (3.3,-1.5) {coherent\\beam $\alpha_{\rm in}$};
\draw[beam] (coh.north) -- (bs1.center);
\node[box,minimum width=13mm,minimum height=9mm,fill=blue!8] (ps) at (5.5,0) {phase\\shifter $\theta(t)$};
\draw[beam] (bs1.center) -- (ps.west);
\node[bs] (bs2) at (7.4,0) {};
\draw[beam] (ps.east) -- (bs2.center);
\draw[->,gray,line width=0.8pt] (7.4,0.85) node[above,text=black]{vacuum} -- (bs2.center);
\draw[->,gray,line width=0.8pt] (bs2.center) -- (7.4,-0.85) node[below,text=black]{loss $1-\eta$};
\node[bs] (bs3) at (9.3,0) {};
\draw[beam] (bs2.center) -- (bs3.center) node[midway,above,text=black]{$\eta$};
\node[det] (d1) at (10.35,0) {};
\node[det,rotate=90] (d2) at (9.3,1.05) {};
\draw[beam] (bs3.center) -- (d1.west);
\draw[beam] (bs3.center) -- (d2.west);
\node[box] (lo) at (9.3,-1.45) {local oscillator};
\draw[orange!80!black,line width=1.1pt] (lo.north) -- (bs3.center);
\node[draw,circle,inner sep=1pt] (minus) at (11.1,1.05) {$-$};
\draw (d1.east) -| (minus.south);
\draw (d2.east) -- (minus.west);
\node[box] (kf) at (12.75,1.05) {filter\\$\tilde\theta_F(t)$};
\node[box] (sm) at (14.75,1.05) {smoother\\$\tilde\theta_S(t)$};
\draw[->] (minus.east) -- node[above]{$y(t)$} (kf.west);
\draw[->] (kf.east) -- (sm.west);
\draw[->,orange!80!black,line width=0.8pt] (kf.south) |- node[pos=0.75,below]{phase lock} (lo.east);
\draw[decorate,decoration={brace,amplitude=4pt,mirror}] (4.15,-0.65) -- (6.45,-0.65) node[midway,below=4pt]{photon flux ${\bar{\mathcal N}}$};
\node[box,dashed,text width=40mm] (yz) at (2.3,2.45) {\textbf{Wheatley et al.~\citeSI{S:wheatley2010adaptive} and}\\ \textbf{Yonezawa et al.~\citeSI{S:yonezawa2012quantum}}\\ electro-optic modulator:\\ Ornstein--Uhlenbeck phase $\theta(t)$};
\node[box,dashed,text width=42mm] (iw) at (7.3,2.3) {\textbf{Iwasawa et al.~\citeSI{S:iwasawa2013quantum}}\\ mirror driven by a random force $f(t)$:\\ $\theta=gq$, $\;q(\Omega)=H(\Omega)f(\Omega)$};
\draw[dashed,gray] (ps.north) -- (yz.south east);
\draw[dashed,gray] (ps.north) -- (iw.south west);
\end{tikzpicture}
\caption{\textbf{Optical phase tracking in the experiments of Wheatley et al.~\citeSI{S:wheatley2010adaptive}, Yonezawa et al.~\citeSI{S:yonezawa2012quantum} and Iwasawa et al.~\citeSI{S:iwasawa2013quantum}.} An optical parametric oscillator (OPO), seeded with coherent sidebands, emits squeezed vacuum (dashed) displaced to the amplitude $\alpha_{\rm in}$; for clarity the seed is drawn as a beam added after the oscillator. Wheatley et al.\ use the same setup without the OPO. The phase shifter imprints the signal, which in Wheatley et al.\ and Yonezawa et al.\ is the phase itself and in Iwasawa et al.\ the position $q$ of a mirror driven by a random force (boxes). After the losses, a homodyne detector measures the light against a local oscillator, whose phase follows the filtered estimate (phase lock); the record is then smoothed.}
\label{S-fig:setup}
\end{figure*}

Each experiment imprints a fluctuating phase on a beam of light and estimates it from a homodyne record (Supplementary Fig.~\ref{S-fig:setup}). The coherent field consists of two sidebands at the frequencies $\pm\Omega_s$ from the laser frequency, without carrier. In Wheatley et al.~\citeSI{S:wheatley2010adaptive} it is the whole probe. In Yonezawa et al.~\citeSI{S:yonezawa2012quantum} and Iwasawa et al.~\citeSI{S:iwasawa2013quantum} it is injected into an optical parametric oscillator (OPO), inside its band of half width $\Delta\Omega_0$. The OPO emits squeezed vacuum, light without a mean field whose noise in one quadrature is below that of the vacuum, at the cost of a larger noise in the other, and its output is this squeezed vacuum displaced to the amplitude $\alpha_{\rm in}$. The light then passes the phase shifter, which imprints the signal $\theta(t)$. In Wheatley et al.\ and Yonezawa et al.\ this is an electro-optic modulator driven by a random voltage, so that $\theta$ is an Ornstein--Uhlenbeck process. In Iwasawa et al.\ it is a mirror on a mechanical oscillator driven by a random force $f(t)$, whose displacement $q$ lengthens the optical path, so that $\theta=gq$. The position follows the force through the response of a damped harmonic oscillator,
\begin{subequations}\label{S-eq:qH}
\begin{align}
q(\Omega)&=H(\Omega)f(\Omega),\\
H(\Omega)&=\frac{1}{m(\omega_m^2-\Omega^2-i\gamma\Omega)},
\end{align}
\end{subequations}
with effective mass $m$, resonance frequency $\omega_m$ and damping rate $\gamma$. A fraction $1-\eta$ of the light is then lost, in the optics and in the detection. The rest is mixed with a strong local oscillator at a homodyne detector, whose current, demodulated at $\Omega_s$, measures the quadrature set by the phase of the local oscillator. A filter turns the current into a real-time estimate of the phase, which is fed back to the phase of the local oscillator, so that the detector keeps measuring the quadrature that carries the phase; this feedback is the phase lock. The stored record is later smoothed. For every bound and strategy compared here, we count as the photon budget all the photons that pass the phase shifter per unit time, that is, the time-averaged total photon flux $\bar{\mathcal N}=|\alpha_{\rm in}|^2+\mathcal N_{\rm sq}$, with $|\alpha_{\rm in}|^2$ the coherent flux and $\mathcal N_{\rm sq}$ the photons of the squeezed vacuum over the whole band of the OPO, both counted before the losses.

The light is characterized by the noise spectra of its two quadratures relative to the noise of the vacuum, which is the shot-noise level: $S_-(\Omega)$ for the squeezed quadrature, which here is the phase quadrature, and $S_+(\Omega)$ for the antisqueezed one. Vacuum and coherent light have $S_\mp(\Omega)=1$. Squeezing means $S_-(\Omega)<1$, and it comes with antisqueezing, $S_+(\Omega)\ge1/S_-(\Omega)$, with equality for pure squeezing. Below threshold, the OPO gives at the phase shifter the Lorentzian spectra (Eq.~(24) of the Supplementary Materials of Ref.~\citeSI{S:yonezawa2012quantum})
\begin{equation}
S_\mp(\Omega)=1\mp\eta_0\,\frac{4\xi}{(1\pm\xi)^2+\Omega^2/\Delta\Omega_0^2},
\label{S-eq:Rlor}
\end{equation}
where $\Omega$ is measured from the laser frequency, which is the centre of the band, $\xi<1$ is the pump amplitude relative to threshold, and $\eta_0$ is the efficiency from inside the OPO to the phase shifter. The squeezed and antisqueezed excess noise have the half widths $w_\mp=(1\pm\xi)\Delta\Omega_0$. The loss then replaces a fraction $1-\eta$ of the light by vacuum, so that the detector measures the levels
\begin{equation}
\begin{split}
R_\mp(\Omega)&=\eta S_\mp(\Omega)+1-\eta=\\
&=1\mp\eta\eta_0\,\frac{4\xi}{(1\pm\xi)^2+\Omega^2/\Delta\Omega_0^2}.
\end{split}
\label{S-eq:Rdef}
\end{equation}
The two levels measured at one frequency $\Omega$ fix the two unknowns of Eq.~\eqref{S-eq:Rdef}, the pump $\xi$ and the overall efficiency of the squeezed light, $\eta_{\rm sq}=\eta\eta_0$, with all losses from inside the OPO to the detector. Inverting Eq.~\eqref{S-eq:Rdef} gives
\begin{subequations}\label{S-eq:Rinv}
\begin{align}
\frac{4\xi\eta_{\rm sq}}{R_+-1}&=(1-\xi)^2+\frac{\Omega^2}{\Delta\Omega_0^2},\\
\frac{4\xi\eta_{\rm sq}}{1-R_-}&=(1+\xi)^2+\frac{\Omega^2}{\Delta\Omega_0^2}.
\end{align}
\end{subequations}
Subtracting the first from the second, the right-hand side is $4\xi$, and dividing by $4\xi$ gives
\begin{equation}
\eta_{\rm sq}=\frac{(1-R_-)(R_+-1)}{R_++R_--2},
\label{S-eq:etasq}
\end{equation}
in which the frequency has cancelled, so it is the same whether the levels are taken at the centre or at the sidebands. Dividing the first by the second instead, with $\mathcal R=(1-R_-)/(R_+-1)$, gives the quadratic equation $(1-\xi)^2+\Omega^2/\Delta\Omega_0^2=\mathcal R\,[(1+\xi)^2+\Omega^2/\Delta\Omega_0^2]$. With $\mathcal X=(1+\mathcal R)^2-(1-\mathcal R)^2(1+\Omega^2/\Delta\Omega_0^2)$, its root below $1$ is
\begin{equation}
\xi=\frac{1+\mathcal R-\mathcal X^{1/2}}{1-\mathcal R}.
\label{S-eq:xi}
\end{equation}
At the centre of the band, $\Omega=0$, it reduces to $\xi=(1-\mathcal R^{1/2})/(1+\mathcal R^{1/2})$, so that $w_+/w_-=(1-\xi)/(1+\xi)=\mathcal R^{1/2}$. The photons of the OPO follow by integrating the photons per frequency mode, $n(\Omega)=[S_+(\Omega)+S_-(\Omega)-2]/4$, over the whole band, as in Eqs.~(26) and~(27) of the Supplementary Materials of Ref.~\citeSI{S:yonezawa2012quantum} and Eqs.~(65) and~(70) of the Supplemental Material of Ref.~\citeSI{S:iwasawa2013quantum}. Since $\int\frac{\dd\Omega}{2\pi}\frac{w^2}{w^2+\Omega^2}=\frac w2$, each Lorentzian of Eq.~\eqref{S-eq:Rlor} contributes its height at $\Omega=0$ times half its half width, so that
\begin{equation}
\begin{split}
\mathcal N_{\rm sq}&=\frac{[S_+(0)-1]\,w_++[S_-(0)-1]\,w_-}{8}=\\
&=\frac{\eta_0\,\xi^2\,\Delta\Omega_0}{1-\xi^2}.
\end{split}
\label{S-eq:Nsq}
\end{equation}

\subsection{Time-dependent flux} The ultimate bound for phase tracking with loss uses the rate $J_Q=4\eta\mathcal N/(1-\eta)$ of Table~\ref{tab:rates}, which assumes that at most $\mathcal N$ photons pass the phase shifter per unit time. Theorem~\ref{thm:main} bounds the information of each time step separately: if the expected flux through the phase shifter during the step, averaged over the state, the prior and the earlier outcomes, is $\mathcal N(t)$, the step contributes the rate $J_Q(t)=4\eta\mathcal N(t)/(1-\eta)$, and the constant rate $J_Q$ holds if $\mathcal N(t)\le\mathcal N$ at all times. In the experiments the flux is not constant. The coherent field has no carrier, only two equal sidebands at $\pm\Omega_s$, so its amplitude at the laser frequency is modulated as $\cos(\Omega_s t+\varphi/2)$, and its flux, the square of the amplitude, beats at $2\Omega_s$. The flux of the squeezed vacuum is stationary. The total flux is thus
\begin{equation}
\mathcal N(t)=\mathcal N_{\rm sq}+|\alpha_{\rm in}|^2\big[1+\cos(2\Omega_s t+\varphi)\big],
\label{S-eq:Nt}
\end{equation}
which oscillates between $\mathcal N_{\rm sq}$ and $\bar{\mathcal N}+|\alpha_{\rm in}|^2$ about its time average $\bar{\mathcal N}$, and between $0$ and $2\bar{\mathcal N}$ for coherent light. Applied pointwise, the bound would thus require the peak flux. This is needlessly conservative for the errors compared in Fig.~\ref{fig:exp}, which are averaged over a stationary record. For smoothing, a given average information gives the lowest bound when it is spread evenly in time, so that the time average suffices, as the following corollary shows. The second corollary shows the same for filtering.

\begin{corollary}[{Time-averaged rate for stationary smoothing}]\label{S-cor:meanflux}
Consider the waveform over the record, $m=n$, with a prior that is stationary on a periodic window of the $n+1$ steps, $\Pi\mat J^P\Pi^\TT=\mat J^P$ with $\Pi$ the cyclic shift of the steps, and let $\bar{\mat J}^{Q}=(n+1)^{-1}\sum_{k=0}^n\mat J^{Q}_k$. Then, for any comb and any estimator,
\begin{equation}
\begin{split}
\epsilon_W&=\frac{1}{n+1}\sum_{\ell=0}^{n}\Tr\cov(\est{\vec\theta}_{\ell|n})\ge\\
&\ge\frac{1}{n+1}\Tr\,(\mat J^\uparrow)^{-1}\ge\\
&\ge\frac{1}{n+1}\Tr\big[(\mat J^P+\id\otimes\bar{\mat J}^{Q})^{-1}\big],
\end{split}
\label{S-eq:meanflux}
\end{equation}
with $\mat J^\uparrow=\mat J^P+\bigoplus_k\mat J^{Q}_k$ the matrix of Eq.~(\ref{eq:finalbound}). With $T=(n+1)\dd t$, $\epsilon_W$ is the discrete form of the error of the whole waveform, $\epsilon_W(T)=\frac1{T}\int_0^{T}\epsilon(t|T)\,\dd t$.
\end{corollary}
\begin{proof}
The first inequality is Theorem~\ref{thm:main} summed over $\ell$. Matrix inversion is operator convex, so $X\mapsto\Tr\,(\mat J^P+X)^{-1}$ is convex, and it is invariant under $X\mapsto\Pi X\Pi^\TT$ because $\Pi\mat J^P\Pi^\TT=\mat J^P$. The average of $\Pi^s\big(\bigoplus_k\mat J^{Q}_k\big)\Pi^{-s}$ over the $n+1$ shifts is $\id\otimes\bar{\mat J}^{Q}$, and Jensen's inequality gives the second inequality.
\end{proof}

The same holds for the error of any component of the signal, such as the position or the force of a mirror, since $X\mapsto\Tr\,[W(\mat J^P+X)^{-1}W^\TT]$ is also convex and shift invariant for $W=\id\otimes w$, and in continuous time. On a periodic window Eq.~\eqref{S-eq:meanflux} is exact. On an open window the edges break the shift invariance. The covariance of a stationary signal on the window is then a (block) Toeplitz matrix, and $\mat J^P$, its inverse, differs from the circulant matrix with the same spectral density only near the edges. If the spectral density is bounded and bounded away from zero, the two sequences of matrices are asymptotically equivalent, and so are the inverses of $\mat J^\uparrow$ built with either, since $\bigoplus_k\mat J^{Q}_k$ is common to both~\citeSI{S:gray2006toeplitz,S:bottcher1999introduction}. Asymptotically equivalent sequences have the same normalized traces as $n\to\infty$, as used for the spin-noise sensor of Ref.~\citeSI{S:roda2025sequential}. The corollary therefore holds in the limit of long records, where $\epsilon_W(T)$ tends to the stationary smoothing error. It does not apply to filtering, whose error involves only causal blocks, but for an Ornstein--Uhlenbeck signal the next corollary reaches the same conclusion.

\begin{corollary}[{Time-averaged rate for filtering a stationary signal}]\label{S-cor:meanfluxF}
Let the signal be an Ornstein--Uhlenbeck process, $\dd\theta=-\chi\theta\,\dd t+\sigma\,\dd W$, and let $\langle\cdot\rangle$ denote the time average either (a)~over one period of a periodic rate $J_Q(t)$, in the periodic steady state, or (b)~over a record that starts from the stationary prior, for any rate $J_Q(t)\ge0$. Let $\bar J_Q=\langle J_Q\rangle$ be the mean rate. Then the filtering error of any strategy obeys
\begin{subequations}\label{S-eq:meanfluxF}
\begin{align}
\langle\epsilon(t|t)\rangle&\ge\epsilon_F(\bar J_Q)=\frac{\sigma^2}{\chi+\bar\zeta},\\
\bar\zeta&=(\chi^2+\sigma^2\bar J_Q)^{1/2},
\end{align}
\end{subequations}
the stationary filtering bound at the constant rate $\bar J_Q$.
\end{corollary}
\begin{proof}
By Theorem~\ref{thm:main}, $\epsilon(t|t)\ge1/J_F(t)$, where the filtering information of the bounding model obeys $\dot J_F=J_Q(t)+2\chi J_F-\sigma^2J_F^2$. In case (a), $J_F$ has the period of the rate. In case (b), $J_F(0)=2\chi/\sigma^2$, and at this value the Riccati equation gives $\dot J_F=J_Q(t)\ge0$, so $J_F$ cannot cross below it. In both cases $J_F$ is not lower at the end of the averaging window than at its start, so the average of $\dot J_F$ is non-negative, and averaging the Riccati equation gives $\sigma^2\langle J_F^2\rangle\le\bar J_Q+2\chi\langle J_F\rangle$. Since $\langle J_F^2\rangle\ge\langle J_F\rangle^2$, $\langle J_F\rangle$ cannot exceed the positive root of $\sigma^2x^2-2\chi x-\bar J_Q$, which is $(\chi+\bar\zeta)/\sigma^2=1/\epsilon_F(\bar J_Q)$. Jensen's inequality then gives $\langle\epsilon(t|t)\rangle\ge\langle1/J_F\rangle\ge1/\langle J_F\rangle\ge\epsilon_F(\bar J_Q)$.
\end{proof}

For the phase, the prior average of $F^{Q}_{\mathcal C}[k]$ is at most $4\eta\mathcal N_k\dd t/(1-\eta)$, with $\mathcal N_k$ the expected flux during step $k$ (Methods). By Theorem~\ref{thm:main} we can take these upper bounds as $\mat J^{Q}_k$, and both corollaries hold with them. Their time average is $4\eta\bar{\mathcal N}\dd t/(1-\eta)$, which gives the smoothing bounds of Fig.~\ref{fig:exp} and, by case (a) of Corollary~\ref{S-cor:meanfluxF}, the filtering bounds of Wheatley et al.~\citeSI{S:wheatley2010adaptive}.

\subsection{Model of the experiments: homodyne detection with a phase lock}
The homodyne detector measures the quadrature set by the phase $\phi$ of the local oscillator, and the phase lock sets $\phi=\tilde\theta_F$. At the detector the light is the squeezed vacuum displaced by the coherent amplitude $|\alpha|$, with $|\alpha|^2=\eta|\alpha_{\rm in}|^2$. The signal displaces the measured quadrature by $2|\alpha|\sin(\theta-\phi)$, so the current is linear in $\theta$ only while $\theta-\phi$ remains small. The lock ensures this, since the measured angle is then the filtering error $\theta-\tilde\theta_F$. Adding the known feedback $2|\alpha|\tilde\theta_F$ to the current gives a record that is linear in the phase, with Gaussian noise,
\begin{equation}
y(t)=2|\alpha|\theta(t)+n(t),
\label{S-eq:ylin}
\end{equation}
to which the KF and the RTS smoother apply. This record follows from the homodyne current given in Eq.~(2) of Ref.~\citeSI{S:yonezawa2012quantum} and in Eqs.~(19)--(25) of the Supplemental Material of Ref.~\citeSI{S:iwasawa2013quantum}, once the feedback is added back. Its noise $n(t)$ is that of the measured quadrature, which the lock keeps rotated from the squeezed one by the small angle $\theta-\tilde\theta_F$. The noise spectrum $R_-(\Omega)\cos^2(\theta-\tilde\theta_F)+R_+(\Omega)\sin^2(\theta-\tilde\theta_F)$ therefore contains part of the antisqueezed noise. Averaging over the lock error, $\langle(\theta-\tilde\theta_F)^2\rangle=\epsilon_F$, to second order in $\theta-\tilde\theta_F$ (Refs.~\citeSI{S:yonezawa2012quantum,S:iwasawa2013quantum}) gives the effective noise level of the record and its information spectrum,
\begin{equation}
\begin{aligned}
\bar R(\Omega)&=(1-\epsilon_F)R_-(\Omega)+\epsilon_FR_+(\Omega),\\
F_{\mathcal C}(\Omega)&=\frac{4|\alpha|^2}{\bar R(\Omega)}=J_Q\,\frac{|\alpha_{\rm in}|^2}{{\bar{\mathcal N}}}\,\frac{1-\eta}{\bar R(\Omega)},
\end{aligned}
\label{S-eq:FClock}
\end{equation}
with $J_Q=4\eta{\bar{\mathcal N}}/(1-\eta)$ the fundamental rate of Table~\ref{tab:rates}. Since $F_{\mathcal C}(\Omega)$ does not depend on the phase, its average over the prior is the same, and the rate of the record is $J_{\mathcal C}(\Omega)=F_{\mathcal C}(\Omega)$. For coherent light, $\bar R(\Omega)=1$ and ${\bar{\mathcal N}}=|\alpha_{\rm in}|^2$, so that $J_{\mathcal C}(\Omega)=(1-\eta)J_Q$ at all frequencies: the loss alone keeps the rate a factor $1-\eta$ below the fundamental rate. Squeezing lowers $\bar R(\Omega)$ below $1$ and can close part of this gap, which is what the experiments exploit.

The record is demodulated at the sideband frequency, so its noise at the frequency $\Omega$ of the record is $\bar R(\Omega_s+\Omega)$. When the resolved bands are far narrower than the band of the OPO, this noise is flat there, $\bar R(\Omega_s+\Omega)\simeq\bar R(\Omega_s)$, and the record is white with the rate of Eq.~(\ref{eq:JCexp}), $J_{\mathcal C}=4|\alpha|^2/\bar R(\Omega_s)$, with $R_\mp=R_\mp(\Omega_s)$. The errors of the record then follow from the bounds of the main text with $J_{\mathcal C}$ in place of $J_Q$. For an Ornstein--Uhlenbeck phase, they are Eqs.~(\ref{eq:OU}) with $J_{\mathcal C}$ in place of $J_Q$, $\epsilon_F=\sigma^2/(\chi+\zeta)$ and $\epsilon_S=\sigma^2/2\zeta$, with $\zeta=(\chi^2+\sigma^2J_{\mathcal C})^{1/2}$, which for Yonezawa et al.\ is their theoretical smoothing error, Eq.~(3) of Ref.~\citeSI{S:yonezawa2012quantum}. The lock error that enters $\bar R$ is this same filtering error, since the local oscillator follows the filtered estimate. It depends on the rate, which it also lowers through $\bar R$, so $J_{\mathcal C}$ and $\epsilon_F$ are found together.

At high rate, $\sigma^2J_{\mathcal C}\gg\chi^2$, the lock error is $\epsilon_F\simeq\sigma/J_{\mathcal C}^{1/2}\ge\sigma/J_Q^{1/2}$. For a given $\epsilon_F$, the noise of Eq.~\eqref{S-eq:FClock} is smallest for pure squeezing, $\bar R=\eta[(1-\epsilon_F)S_-+\epsilon_F/S_-]+1-\eta\ge2\eta[\epsilon_F(1-\epsilon_F)]^{1/2}+1-\eta$, with equality at $S_-=[\epsilon_F/(1-\epsilon_F)]^{1/2}$. Inserting both in Eq.~\eqref{S-eq:FClock} gives, for the Ornstein--Uhlenbeck phase and a small lock error,
\begin{equation}
\begin{split}
\frac{J_{\mathcal C}(\Omega)}{J_Q}&\lesssim\frac{|\alpha_{\rm in}|^2}{{\bar{\mathcal N}}}\Big[1+\frac{2\eta}{1-\eta}\Big(\frac{(1-\eta)\sigma^2}{4\eta{\bar{\mathcal N}}}\Big)^{1/4}\Big]^{-1}\simeq\\
&\simeq1-\frac{2\eta}{1-\eta}\Big(\frac{(1-\eta)\sigma^2}{4\eta{\bar{\mathcal N}}}\Big)^{1/4},
\end{split}
\label{S-eq:lockcrit}
\end{equation}
where the last form holds for $\bar{\mathcal N}\simeq|\alpha_{\rm in}|^2$ and a large flux. Squeezing can thus close the gap to the fundamental rate, but only as $\bar{\mathcal N}^{-1/4}$, and only with strong squeezing, $S_-\simeq\epsilon_F^{1/2}$, whose photons lower $|\alpha_{\rm in}|^2/\bar{\mathcal N}$.

For the mirror of Iwasawa et al.~\citeSI{S:iwasawa2013quantum}, the phase is $\theta=gq$, and the response $H(\Omega)$ links the position to the force. The record of the phase is thus a record of the position and of the force with the noise spectra
\begin{equation}
N_q(\Omega)=\frac{1}{g^2J_{\mathcal C}},\qquad N_f(\Omega)=\frac{1}{g^2|H(\Omega)|^2J_{\mathcal C}}.
\label{S-eq:Nmirror}
\end{equation}
Equation~(\ref{eq:epsS}) then gives the smoothing error of $x=q$ or $f$,
\begin{subequations}\label{S-eq:errmirror}
\begin{align}
\epsilon_S(x)&=\int\frac{\dd\Omega}{2\pi}\,\frac{S_x(\Omega)N_x(\Omega)}{S_x(\Omega)+N_x(\Omega)},\\
S_f(\Omega)&=\frac{\sigma^2}{\chi^2+\Omega^2},\quad S_q(\Omega)=|H(\Omega)|^2S_f(\Omega).
\end{align}
\end{subequations}
The lock is a Kalman filter of the mass--spring--damper model of the mirror, with the state $\vec x=(q,p,f)^\TT$,
\begin{subequations}\label{S-eq:mirrorstate}
\begin{align}
\dd\vec x&=A\vec x\,\dd t+\sigma\vec e_f\,\dd W,\\
A&=\begin{pmatrix}0&1/m&0\\-m\omega_m^2&-\gamma&1\\0&0&-\chi\end{pmatrix},
\end{align}
\end{subequations}
and $\vec e_f=(0,0,1)^\TT$. The record~\eqref{S-eq:ylin} measures $\theta=\vec c^\TT\vec x$, with $\vec c=(g,0,0)^\TT$, and white noise of intensity $1/J_{\mathcal C}$. The lock error is $\epsilon_F=g^2(\Sigma_f)_{qq}$, with $\Sigma_f$ the stationary solution of the Riccati equation~\eqref{S-eq:KFRTScont} of Supplementary Note~\ref{S-sn:kf} for this model, $F=A$, $B=\sigma\vec e_f$, $H=\vec c^\TT$, $R=1/J_{\mathcal C}$ and $S=0$.

For the Ornstein--Uhlenbeck phase, the record~\eqref{S-eq:ylin} resolves the band $|\Omega|<\Delta\Omega_{\rm r}$, with $\Delta\Omega_{\rm r}=(\sigma^2J_{\mathcal C}-\chi^2)^{1/2}$, the resolved band $\Delta\Omega_Q=(\sigma^2J_Q-\chi^2)^{1/2}$ of the main text with $J_{\mathcal C}$ in place of $J_Q$. For the mirror, by Eqs.~\eqref{S-eq:Nmirror} and~\eqref{S-eq:errmirror}, the ratio $S_x(\Omega)/N_x(\Omega)=g^2J_{\mathcal C}|H(\Omega)|^2S_f(\Omega)$ is the same for the position and the force, so both share the band, which we find numerically. The record therefore collects only the optical frequencies within $\Delta\Omega_{\rm r}$ of the two sidebands. The squeezed photons there follow from $n(\Omega)$ integrated over these windows instead of the whole band. If $\Delta\Omega_{\rm r}$ is far narrower than the band of the OPO, the spectra~\eqref{S-eq:Rlor} are flat in these windows, as we check for each experiment below, and $n(\Omega)$ equals its value at the sidebands, $n(\Omega_s)=[S_+(\Omega_s)+S_-(\Omega_s)-2]/4$. The two windows have the total width $4\Delta\Omega_{\rm r}$, so that, instead of Eq.~\eqref{S-eq:Nsq},
\begin{equation}
\begin{split}
\mathcal N_{\rm sq}^{\rm eff}&=\frac{4\Delta\Omega_{\rm r}}{2\pi}\,n(\Omega_s)=\\
&=\frac{\Delta\Omega_{\rm r}}{2\pi}\big[S_+(\Omega_s)+S_-(\Omega_s)-2\big]=\\
&=\frac{\Delta\Omega_{\rm r}}{2\pi\eta}\big[R_+(\Omega_s)+R_-(\Omega_s)-2\big],
\end{split}
\label{S-eq:Nsqeff}
\end{equation}
and the effective flux $\mathcal N_{\rm eff}=|\alpha_{\rm in}|^2+\mathcal N_{\rm sq}^{\rm eff}$ counts only the squeezed photons that the record uses. An OPO with a band close to the resolved one, with the signal at the centre of its band, would give the same squeezing there, and hence the same errors, with far fewer photons. The phase rotates the squeezed vacuum at all its frequencies, so the other squeezed photons also carry information about the signal, which homodyne detection at the sidebands does not use.

\subsection{Same setup with the best pump} The model describes the experiments with the pump they used. The pump amplitude $\xi$ sets both the levels of Eq.~\eqref{S-eq:Rdef} and the squeezed flux of Eq.~\eqref{S-eq:Nsq}. A stronger pump lowers $R_-(\Omega_s)$ but adds squeezed photons over the whole band of the OPO, and at a fixed $\bar{\mathcal N}$ these photons are taken from the coherent beam, $|\alpha_{\rm in}|^2=\bar{\mathcal N}-\mathcal N_{\rm sq}(\xi)$. We keep the OPO of each experiment, with its $\Delta\Omega_0$ and $\eta_0$, the sidebands, homodyne detection with a phase lock, $\bar{\mathcal N}$ and $\eta$, and vary only $\xi$. The record keeps the white noise of the model, with the rate
\begin{equation}
J_{\mathcal C}(\xi)=\frac{4\eta\,[\bar{\mathcal N}-\mathcal N_{\rm sq}(\xi)]}{(1-\epsilon_F)R_-(\Omega_s)+\epsilon_FR_+(\Omega_s)},
\label{S-eq:JCxi}
\end{equation}
where $\mathcal N_{\rm sq}(\xi)$ is Eq.~\eqref{S-eq:Nsq}, $R_\mp(\Omega_s)$ are the levels~\eqref{S-eq:Rdef} at this pump, and $\epsilon_F$ is the error of the filter of each signal at this rate, Eqs.~(\ref{eq:OU}) and~\eqref{S-eq:KFRTScont}. Since $\epsilon_F$ depends on $J_{\mathcal C}$, Eq.~\eqref{S-eq:JCxi} is solved self-consistently at each $\xi$, as in the model, and then maximized over $\xi$. Since the noise of the current is white, all filtering and smoothing errors decrease as $J_{\mathcal C}$ grows, so the best pump maximizes $J_{\mathcal C}$ and is the same for the phase and the mirror. This is an optimization within the setup, not a bound.

\subsection{Bound of Tsang for a given light} The model and the best pump above both keep the homodyne scheme of the experiments. To find how well the light of the experiments could track the signal with any adaptive measurement, we use the bound derived by Tsang~\citeSI{S:tsang2013quantum} for a given state of the light. It does not include feedback that changes the light before the phase shifter. Tsang models the loss as a beam splitter that mixes the light with vacuum, before or after the phase, includes the lost light in the description and chooses, within a one-parameter family of purifications of the lossy channel, the one that minimizes the resulting upper bound on the quantum Fisher information of the phase. For light with stationary statistics, this gives at each frequency an upper bound on the information rate,
\begin{equation}
J_{\rm in}(\Omega)=4\Big[\frac{1}{S_{\Delta\mathcal N}(\Omega)}+\frac{1-\eta}{\eta{\bar{\mathcal N}}}\Big]^{-1},
\label{S-eq:tsang}
\end{equation}
with ${\bar{\mathcal N}}$ the time average of the expected photon flux of the light and $S_{\Delta\mathcal N}(\Omega)$ the spectrum of its flux fluctuations, the only two properties of the state on which it depends. For coherent light, $S_{\Delta\mathcal N}(\Omega)={\bar{\mathcal N}}$ and $J_{\rm in}(\Omega)=4\eta{\bar{\mathcal N}}$. The flux noise of coherent light is white, so the optimal purification acts at each time separately. The information is then local in time, and the rate $4\eta{\bar{\mathcal N}}$ also bounds the filtering error. Since $1/J_{\rm in}=1/(4S_{\Delta\mathcal N})+1/J_Q$, the bound increases with the flux noise, which the mean flux does not limit, and approaches $J_Q$ as $S_{\Delta\mathcal N}(\Omega)\to\infty$. The rate $J_Q$ is thus the state-independent upper limit of the bound of Tsang at fixed mean flux. Theorem~\ref{thm:main} gives the same rate for every strategy, including feedback that changes the light before the phase shifter, a flux that varies in time, and filtering. For the light of the experiments, the flux noise is Eq.~\eqref{S-eq:SdN} below. It is Eq.~(69) of the Supplemental Material of Ref.~\citeSI{S:iwasawa2013quantum}, adapted to the light at the phase shifter, with the levels $S_\mp$ and the coherent amplitude carried by the sidebands. The beat of the two sidebands makes the flux oscillate at $2\Omega_s$, far above the resolved band, so the light is stationary on the time scales of the signal, and
\begin{equation}
\begin{split}
&S_{\Delta\mathcal N}(\Omega)=|\alpha_{\rm in}|^2S_+(\Omega_s)+\mathcal N_{\rm sq}+{}\\
&\quad+\frac18\left[\frac{[S_+(0)-1]^2w_+^3}{\Omega^2+4w_+^2}+\frac{[1-S_-(0)]^2w_-^3}{\Omega^2+4w_-^2}\right],
\end{split}
\label{S-eq:SdN}
\end{equation}
where the first term is the beating of the coherent amplitude with the antisqueezed quadrature, the second the mean flux of the squeezed vacuum, and the last the beating of the squeezed vacuum with itself. For a Gaussian stationary signal, the smoothing error of any strategy that measures this light, adaptively or otherwise, is then bounded by Eq.~(\ref{eq:epsS}) with the noise $1/J_{\rm in}(\Omega)$ for the phase, and by Eq.~\eqref{S-eq:errmirror} with $J_{\rm in}(\Omega)$ in place of $J_{\mathcal C}$ for the mirror.

\subsection{\texorpdfstring{Experiment of Wheatley et al.~\citeSI{S:wheatley2010adaptive}}{Experiment of Wheatley et al.}} The experiment uses coherent light, with sidebands at $\Omega_s=2\pi\times5\,$MHz, and an Ornstein--Uhlenbeck phase. The paper reports both the filtering and the smoothing errors at four photon fluxes. Its estimates are not those of the KF and the RTS smoother but exponential averages of the record over the past, for filtering, and the mean of the averages over the past and over the future, for smoothing, with an optimized bandwidth $c$, which sets how long the estimator remembers the record. With the record~\eqref{S-eq:ylin} of rate $J_{\mathcal C}$, their errors are
\begin{subequations}\label{S-eq:errW}
\begin{align}
\epsilon_F^{\rm W}&=\min_c\Big[\frac{\sigma^2}{2(c+\chi)}+\frac{c}{2J_{\mathcal C}}\Big],\\
\epsilon_S^{\rm W}&=\min_c\Big[\frac{\sigma^2(c+2\chi)}{4(c+\chi)^2}+\frac{c}{4J_{\mathcal C}}\Big].
\end{align}
\end{subequations}
With $\mathcal Y=\chi/(\sigma^2J_{\mathcal C})^{1/2}$, the minima of Eq.~\eqref{S-eq:errW} are $\epsilon_F^{\rm W}=(\sigma^2/J_{\mathcal C})^{1/2}(1-\mathcal Y/2)$ and $\epsilon_S^{\rm W}=(\sigma^2/J_{\mathcal C})^{1/2}[1/2-\mathcal Y^2/4+O(\mathcal Y^3)]$, while Eqs.~(\ref{eq:OU}) give $\epsilon_F=(\sigma^2/J_{\mathcal C})^{1/2}(\sqrt{1+\mathcal Y^2}-\mathcal Y)$ and $\epsilon_S=(\sigma^2/J_{\mathcal C})^{1/2}/(2\sqrt{1+\mathcal Y^2})$. Hence $\epsilon_F^{\rm W}/\epsilon_F=1+\mathcal Y/2+O(\mathcal Y^2)$ and $\epsilon_S^{\rm W}/\epsilon_S=1+O(\mathcal Y^3)$, so that their errors tend to those of the KF and the RTS smoother for $\chi^2\ll\sigma^2J_{\mathcal C}$.

The light is coherent, so $R_\mp=1$ and the lock error does not enter $\bar R$. We read the reported $|\alpha|^2$ as the coherent flux at the detector, after all the inefficiencies. The flux at the phase shifter is then $\bar{\mathcal N}=|\alpha_{\rm in}|^2=|\alpha|^2/\eta$, which is also the effective flux, and the record has the rate $J_{\mathcal C}=4|\alpha|^2$. We take the parameters of the Ornstein--Uhlenbeck phase, $\sigma^2=1.5868\times10^4\,$rad$^2\,$s$^{-1}$ and $\chi=6.1451\times10^4\,$s$^{-1}$, from the main text of Ref.~\citeSI{S:wheatley2010adaptive}, and the experimental points and their error bars from its Fig.~3 (Supplementary Table~\ref{S-tab:werrors}). The paper does not give an overall efficiency. It quotes an optical efficiency in excess of $\eta_{\rm opt}=0.89$, from the fringe visibility, the quantum efficiency of the photodiodes and the optical transmission, and an electronic noise floor $11\,$dB below the shot noise. We combine them as Yonezawa et al.~\citeSI{S:yonezawa2012quantum} and Iwasawa et al.~\citeSI{S:iwasawa2013quantum} do for their overall efficiencies and obtain $\eta_{\rm el}=0.921$ and $\eta=\eta_{\rm opt}\eta_{\rm el}=0.819$.

\begin{table*}[t]
\centering\footnotesize\setlength{\tabcolsep}{8pt}
\caption{Detected coherent fluxes $|\alpha|^2$ and measured filtering and smoothing errors of adaptive phase estimation by Wheatley et al.~\citeSI{S:wheatley2010adaptive}, read from Fig.~3 of Ref.~\citeSI{S:wheatley2010adaptive}. Each column is one flux.}\label{S-tab:werrors}
\begin{tabular}{@{}lcccc@{}}
\toprule
$|\alpha|^2$ ($10^6\,$s$^{-1}$) & $1.34$ & $3.60$ & $6.27$ & $14.1$\\
\midrule
$\epsilon_F$ (rad$^2$) & $0.0535\pm0.0008$ & $0.0349\pm0.0022$ & $0.0302\pm0.0004$ & $0.0192\pm0.0006$\\
$\epsilon_S$ (rad$^2$) & $0.0282\pm0.0008$ & $0.0182\pm0.0013$ & $0.0161\pm0.0008$ & $0.0107\pm0.0003$\\
\bottomrule
\end{tabular}
\end{table*}

\subsection{\texorpdfstring{Experiment of Yonezawa et al.~\citeSI{S:yonezawa2012quantum}}{Experiment of Yonezawa et al.}} The paper measures, both theoretically and experimentally, the smoothing error of an Ornstein--Uhlenbeck phase at four coherent fluxes. From its main text and Supplementary Materials we take the parameters of the phase, $\sigma^2=(1.9\pm0.1)\times10^4\,$rad$^2\,$s$^{-1}$ and $\chi=(5.9\pm0.5)\times10^4\,$s$^{-1}$, the efficiency $\eta=0.85$, the half width of the OPO, $\Delta\Omega_0=2\pi\times13\,$MHz, and the levels $R_-=0.479$ and $R_+=3.09$, and from the vector graphic of its Fig.~4 the experimental points and their error bars (Supplementary Table~\ref{S-tab:yerrors}). As for Wheatley et al., we read the reported $|\alpha|^2$ as the coherent flux at the detector, so that $|\alpha_{\rm in}|^2=|\alpha|^2/\eta$.

The levels $R_\mp=R_\mp(\Omega_s)$ are quoted around the sideband frequency, $\Omega_s=2\pi\times5\,$MHz, and include all the losses. The sidebands lie inside the band of the OPO, which is centred at the laser frequency, so we insert these levels in Eqs.~\eqref{S-eq:etasq} and~\eqref{S-eq:xi} at $\Omega=\Omega_s$, with $\Omega_s/\Delta\Omega_0=5/13$. This keeps the spectra~\eqref{S-eq:Rlor} centred where the OPO emits them, and with it the levels that Iwasawa et al.\ report at the centre, for the same OPO and pump, reproduce these ones (see below). The levels give $\xi=0.39$, $\eta_{\rm sq}\simeq0.70$, hence $\eta_0=\eta_{\rm sq}/\eta=0.82$, $w_+/w_-=0.44$ and the half widths $w_\pm/2\pi=7.9$ and $18\,$MHz. Equation~\eqref{S-eq:Nsq} then gives $\mathcal N_{\rm sq}=1.20\times10^7\,$s$^{-1}$, the same at the four coherent fluxes because the pump is fixed. The lock error follows from Eqs.~(\ref{eq:JCexp}) and~(\ref{eq:OU}). At the four fluxes the band resolved by the record is $\Delta\Omega_{\rm r}/2\pi=55$--$147\,$kHz, far narrower than the band of the OPO, and $\mathcal N_{\rm sq}^{\rm eff}=0.10$--$0.27\times10^6\,$s$^{-1}$, less than $3\%$ of $\mathcal N_{\rm sq}$.

\begin{table*}[t]
\centering\footnotesize\setlength{\tabcolsep}{8pt}
\caption{Detected coherent fluxes $|\alpha|^2$ and measured smoothing errors of the squeezed-light points of Yonezawa et al.~\citeSI{S:yonezawa2012quantum}, from Fig.~4 of Ref.~\citeSI{S:yonezawa2012quantum}. Each column is one flux.}\label{S-tab:yerrors}
\begin{tabular}{@{}lcccc@{}}
\toprule
$|\alpha|^2$ ($10^6\,$s$^{-1}$) & $0.96\pm0.03$ & $1.61\pm0.13$ & $2.85\pm0.08$ & $5.97\pm0.14$\\
\midrule
$\epsilon_S$ (rad$^2$) & $0.0273\pm0.0023$ & $0.0213\pm0.0019$ & $0.0158\pm0.0019$ & $0.0111\pm0.0011$\\
\bottomrule
\end{tabular}
\end{table*}

\subsection{\texorpdfstring{Experiment of Iwasawa et al.~\citeSI{S:iwasawa2013quantum}}{Experiment of Iwasawa et al.}} The paper measures, both theoretically and experimentally, the smoothing errors of the position, the momentum and the force of the mirror at four coherent fluxes. From its text we take the parameters of the Ornstein--Uhlenbeck force, $\chi=5.84\times10^4\,$s$^{-1}$ and $\sigma^2=1.67\times10^3\,$N$^2\,$s$^{-1}$, which are $\lambda$ and $\kappa$ in Ref.~\citeSI{S:iwasawa2013quantum}, the efficiency $\eta=0.871$, the half width of the OPO, $\Delta\Omega_0=2\pi\times13\,$MHz, and the levels with all losses, $R_-=0.435\pm0.026$ and $R_+=3.98\pm0.14$, and from the vector graphic of its Fig.~3 the experimental points and their error bars (Supplementary Table~\ref{S-tab:ierrors}). We read the reported $|\alpha|^2$ as in the other experiments. Iwasawa et al.\ use the setup of Ref.~\citeSI{S:yonezawa2012quantum} with the same pump power, $80\,$mW. They do not state where their levels are measured and define their squeezing parameters at the centre of the band (Eqs.~(67) and~(68) of their Supplemental Material), so we take their levels as $R_\mp(0)$. They give $\xi=0.39$, $\eta_0=0.80$ and, by Eq.~\eqref{S-eq:Rdef}, $R_\mp(\Omega_s)=0.475$ and $3.13$, that is $-3.23$ and $+4.95\,$dB, against the $-3.2\pm0.2$ and $+4.9\pm0.3\,$dB measured by Yonezawa et al.~\citeSI{S:yonezawa2012quantum}. Both thus describe the same OPO, with the same $\mathcal N_{\rm sq}$.

The phase is $\theta=gq$ with $g=2k_0\cos(\pi/4)=1.03\times10^7\,$m$^{-1}$ at $860\,$nm, where $\pi/4$ is the angle of reflection, and the response $H(\Omega)$ fitted in Ref.~\citeSI{S:iwasawa2013quantum} has $m=5.88\times10^{-4}\,$kg, $\omega_m=1.76\times10^5\,$rad$\,$s$^{-1}$ and $\gamma=7.66\times10^3\,$rad$\,$s$^{-1}$. The paper does not give the temperature of the mirror. At room temperature, $T_{\rm m}=300\,$K, its thermal force noise, $2m\gamma k_BT_{\rm m}=3.7\times10^{-20}\,$N$^2\,$s, is below $10^{-11}$ times the loss noise of our bound referred to the force, $(1-\eta)/[4\eta\bar{\mathcal N}g^2|H(\Omega)|^2]$, at zero frequency and below $5\times10^{-9}$ times it at the resonance. With this noise and the radiation-pressure back-action negligible, the channels depend on the mechanical state only through the phase, and the bound is Eq.~\eqref{S-eq:errmirror} with $J_Q$ in place of $J_{\mathcal C}$.

The resolved band reaches $32$--$37\,$kHz at the four fluxes, just above the mechanical resonance at $28\,$kHz. At the lowest flux the noise exceeds the spectrum of the signal between $6$ and $20\,$kHz, so the record resolves two bands, $0$--$6\,$kHz and $20$--$32\,$kHz, and the width in Eq.~\eqref{S-eq:Nsqeff} is their sum, $\Delta\Omega_{\rm r}/2\pi=18\,$kHz. At the four fluxes $\mathcal N_{\rm sq}^{\rm eff}=0.03$--$0.07\times10^6\,$s$^{-1}$, less than $0.6\%$ of $\mathcal N_{\rm sq}$. Iwasawa et al.\ compute their theoretical errors with the measured transfer function of the mirror, while we use the fitted $H(\Omega)$ throughout. The measured response follows the fit up to about $35\,$kHz and lies above it by up to about $30\,$dB between 65 and $150\,$kHz (Fig.~2 of the Supplemental Material of Ref.~\citeSI{S:iwasawa2013quantum}), mostly above the resolved band. This can change the error of the position of the model, which counts the spectrum of the position, but hardly that of the force, whose spectrum does not depend on the response.

\begin{table*}[t]
\centering\footnotesize\setlength{\tabcolsep}{8pt}
\caption{Detected coherent fluxes $|\alpha|^2$ and measured smoothing errors of the position $q$ and the force $f$ of the mirror for the squeezed-light points of Iwasawa et al.~\citeSI{S:iwasawa2013quantum}, from Fig.~3 of Ref.~\citeSI{S:iwasawa2013quantum}. Each column is one flux.}\label{S-tab:ierrors}
\begin{tabular}{@{}lcccc@{}}
\toprule
$|\alpha|^2$ ($10^6\,$s$^{-1}$) & $1.02\pm0.05$ & $1.88\pm0.08$ & $2.87\pm0.12$ & $6.23\pm0.22$\\
\midrule
$\epsilon_S(q)$ ($10^{-18}\,$m$^2$) & $56.93\pm0.68$ & $38.91\pm0.44$ & $30.81\pm0.41$ & $21.11\pm0.60$\\
$\epsilon_S(f)$ ($10^{-3}\,$N$^2$) & $7.35\pm0.09$ & $5.99\pm0.07$ & $5.26\pm0.07$ & $4.39\pm0.08$\\
\bottomrule
\end{tabular}
\end{table*}

\subsection{Comparison with the bounds}\label{S-ss:compare} \emph{Validity of the model and of the time average.} The resolved bands of our bound are $\Delta\Omega_Q/2\pi=0.11$--$0.35\,$MHz for Wheatley et al., $0.38$--$0.46\,$MHz for Yonezawa et al.\ and up to $47\,$kHz for the mirror of Iwasawa et al., against the half widths $w_\pm/2\pi=7.9$ and $18\,$MHz of the levels. Averaged over the two sidebands, the levels of Eq.~\eqref{S-eq:Rdef} change by less than $0.5\%$ for $|\Omega|/2\pi<1.5\,$MHz, so the record is white. The detection resolves the $5\,$MHz sidebands, so its response time is a small fraction of their $0.2\,\mu$s period, while $1/\Delta\Omega_Q\geq0.35\,\mu$s. The peak of the flux~\eqref{S-eq:Nt} exceeds $\bar{\mathcal N}$ by $9$--$37\%$ in the squeezed-light experiments and by $100\%$ for Wheatley et al., which Corollaries~\ref{S-cor:meanflux} and~\ref{S-cor:meanfluxF} make irrelevant for the errors of Fig.~\ref{fig:exp}.

\begin{figure*}[!t]
\centering
\includegraphics[width=\linewidth]{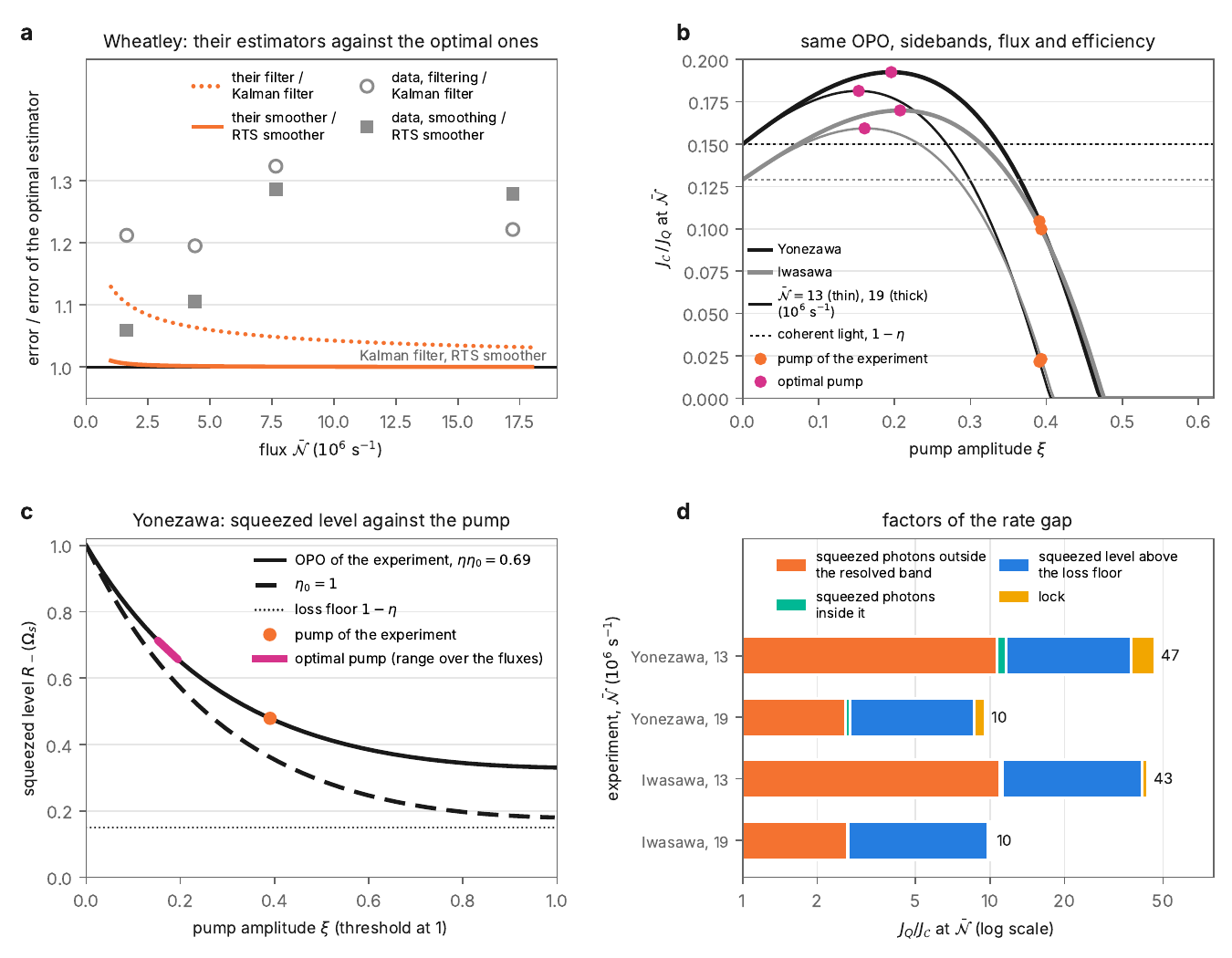}
\caption{\label{S-fig:optdiag}\textbf{Estimators, pump and squeezing in the optical experiments.} \textbf{a)}~Errors of the estimators of Wheatley et al.~\citeSI{S:wheatley2010adaptive} over those of the Kalman filter (dotted) and the RTS smoother (solid) at the same flux, and the reported errors over the optimal ones (grey markers). \textbf{b)}~Rate of the record over our rate, $J_{\mathcal C}/J_Q$, against the pump amplitude $\xi$, with the OPO, sidebands, flux and efficiency of Yonezawa et al.~\citeSI{S:yonezawa2012quantum} (black) and Iwasawa et al.~\citeSI{S:iwasawa2013quantum} (grey), at the lowest (thin) and highest (thick) flux of Fig.~\ref{fig:exp}. Orange dots mark the pump of the experiments and magenta dots the pump that maximizes the rate. Dashed lines are coherent light, $J_{\mathcal C}/J_Q=1-\eta$. The rate vanishes where the squeezed vacuum takes the whole flux. \textbf{c)}~Squeezed level at the sideband against the pump for Yonezawa et al., with the losses of the experiment (solid) and with $\eta_0=1$ (dashed), and the loss floor $1-\eta$ (dotted). \textbf{d)}~Factors of the rate gap $J_Q/J_{\mathcal C}$ at $\bar{\mathcal N}$. The photon cost of squeezing, $\bar{\mathcal N}/|\alpha_{\rm in}|^2$, splits into the squeezed photons outside the resolved band, $\bar{\mathcal N}/\mathcal N_{\rm eff}$, and those inside it, $\mathcal N_{\rm eff}/|\alpha_{\rm in}|^2$. The noise of the measured quadrature relative to the loss floor, $\bar R/(1-\eta)$, splits into the squeezed level at the sideband, $R_-/(1-\eta)$, and the antisqueezed noise that the lock error mixes in, $\bar R/R_-$. All curves follow from the formulas of this note with the published parameters.}
\end{figure*}

\emph{Estimators of Wheatley et al.} At the four fluxes, $\mathcal Y=0.07$--$0.21$, and their filter lies $3$--$10\%$ above the KF and their smoother within $1\%$ of the RTS smoother (Supplementary Fig.~\ref{S-fig:optdiag}a), as the expansions after Eq.~\eqref{S-eq:errW} predict.

\emph{Best pump.} The optimum is $\xi=0.15$--$0.20$ for Yonezawa et al.\ and $0.16$--$0.21$ for Iwasawa et al.\ over the fluxes of Fig.~\ref{fig:exp}, against $0.39$ in the experiments (Supplementary Fig.~\ref{S-fig:optdiag}b). The squeezed vacuum then takes $12$--$15\%$ of the photons, and the lock raises the errors by about $1\%$ or less. The errors lie $2.3$ (phase), $1.6$--$1.7$ (force) and $4.6$--$4.8$ (position) times above our bound (Fig.~\ref{fig:exp}). Their rate is $21$--$32\%$ above that of coherent light at the same flux and efficiency (Supplementary Fig.~\ref{S-fig:optdiag}b), which lowers the errors by $8$--$21\%$, Eqs.~(\ref{eq:OU}) and~\eqref{S-eq:errmirror}. With the pump used, instead, the record has a lower rate than coherent light of the same flux $\bar{\mathcal N}$: $J_{\mathcal C}/J_Q=0.02$--$0.10$ against $1-\eta=0.13$--$0.15$ (Supplementary Fig.~\ref{S-fig:optdiag}b). The gains over coherent light reported in Refs.~\citeSI{S:yonezawa2012quantum,S:iwasawa2013quantum} hold at the same amplitude $|\alpha_{\rm in}|^2$, not at the same flux.

\emph{Bound of Tsang.} Much of the distance between this bound and the model comes from the squeezed vacuum. At the pump of the experiments it gives $57$--$89\%$ of the flux noise $S_{\Delta\mathcal N}$ of Eq.~\eqref{S-eq:SdN} in the band of the signal for Yonezawa et al., whereas the homodyne current takes the signal from the coherent beam alone. Whether another measurement can use these fluctuations to approach the bound is open. Minimizing the bound over the pump lowers it by less than $6\%$, at $\xi=0.41$--$0.48$, close to the pump used.

\emph{Origin of the remaining gap.} We now split the distance between the models and our bound into its causes, for the phase of Yonezawa et al.\ and for the force and the position of the mirror of Iwasawa et al. The rate of the record is exactly the product
\begin{equation}
\frac{J_Q}{J_{\mathcal C}}=\frac{\bar{\mathcal N}}{\mathcal N_{\rm eff}}\cdot\frac{\mathcal N_{\rm eff}}{|\alpha_{\rm in}|^2}\cdot\frac{R_-}{1-\eta}\cdot\frac{\bar R}{R_-},
\label{S-eq:gapsplit}
\end{equation}
which follows from Eq.~\eqref{S-eq:FClock} with $R_-=R_-(\Omega_s)$ (Supplementary Fig.~\ref{S-fig:optdiag}d). The first factor counts the squeezed photons outside the resolved band, $2.6$ to $10.9$ over both experiments, larger at low flux. Comparing at the effective flux $\mathcal N_{\rm eff}$ removes it. There the models lie $1.9$--$2.1$ times above our bound for the phase (Yonezawa et al.), and $1.5$--$1.8$ times for the force and $2.6$--$3.1$ times for the position (Iwasawa et al.). The reported errors, quoted in the main text, lie $2.1$, $1.6$--$1.8$ and $3.1$--$5.2$ times above it. The other three factors explain this distance. The second counts the squeezed photons inside the resolved band. They are part of $\mathcal N_{\rm eff}$ but carry no signal, since the homodyne signal comes from the coherent beam alone. This factor is at most $1.09$, for Yonezawa et al.\ at the lowest flux, which is at most $4\%$ in the errors. The last factor is the lock, which mixes antisqueezed noise into $\bar R$. It is at most $1.25$ and raises the errors by $5$--$12\%$ for the phase and by $1$--$3\%$ for the mirror. The main factor is the third, the squeezed level at the sideband frequency relative to the loss floor $1-\eta$. With all the photons in the coherent beam, Eq.~\eqref{S-eq:FClock} gives $J_{\mathcal C}=J_Q$ only if $\bar R=1-\eta$. Both experiments have $R_-(\Omega_s)\simeq0.48$, which is $3.2$ times $1-\eta=0.15$ for Yonezawa et al.\ and $3.7$ times $1-\eta=0.13$ for Iwasawa et al. Two things set this level. The efficiencies give $\eta_{\rm sq}\simeq0.70$ in both, so the OPO cannot bring $R_-$ below $1-\eta_{\rm sq}\simeq0.30$ at any pump. The moderate pump, $\xi\simeq0.39$, keeps $R_-$ well above this floor. For Yonezawa et al., the same pump with $\eta_0=1$ would give $R_-(\Omega_s)\simeq0.36$, a pump close to threshold with the same losses $\simeq0.33$, and both together $\simeq0.18$, against $1-\eta=0.15$ (Supplementary Fig.~\ref{S-fig:optdiag}c). In the smoothing errors the factors of Eq.~\eqref{S-eq:gapsplit} do not separate as cleanly, since $\epsilon_S$ is not a power law in the rate. For the Ornstein--Uhlenbeck phase at high signal-to-noise ratio it nearly is, with $\epsilon_S\propto J_{\mathcal C}^{-1/2}$, and each error factor is close to the square root of the rate factor.

An OPO that brings the errors closer to our bound would change in two ways. A band close to the resolved one, with the signal at its centre, would put the squeezed photons where the record uses them. A more efficient OPO, with less internal loss relative to the transmission of its output coupler, would lower the floor $1-\eta_{\rm sq}$ of $R_-$ toward $1-\eta$. A narrower band needs a lower transmission of the output coupler or a longer cavity. The first lowers the escape efficiency unless the intracavity loss falls too, while the second keeps it. Carrying the signal at the centre of the band also needs low technical noise near zero frequency, which the sidebands avoid.

\snote{Optomechanical force sensing}\label{S-sn:optomech}

This note derives the rates for a force on an oscillator and on the mirror of a cavity, the noise of the homodyne sensor, the schemes that reduce the back-action, the errors for a force line and 
the maps of Figs.~\ref{fig:force-new} and~\ref{fig:offres}.

\subsection{Force on an oscillator}
Consider first an oscillator, $H=\hat p^2/2m+m\omega_m^2\hat x^2/2-f(t)\hat x$, whose position is measured by light with back-action $\kappa\mathcal D[\hat x]$ and efficiency $\eta$, as for a broad cavity~\citeSI{S:wiseman2009quantum}. Only the undetected part, $\hat L=\sqrt{(1-\eta)\kappa}\,\hat x$, a measurement of $\hat x$ whose result is lost, is noise. The generator of $f$ is $-\hat x/\hbar=h\hat L+h^*\hat L^\dagger$ with $h=-1/[2\hbar\sqrt{(1-\eta)\kappa}]$, and Supplementary Note~\ref{S-sn:data} gives the rate $4|h|^2$,
\begin{equation}
J_Q=\frac{1}{\hbar^2(1-\eta)\kappa},
\label{S-eq:Josc}
\end{equation}
that of a direct observation of the force with the back-action of the undetected light. A thermal bath adds its force noise to $1/J_Q$. Homodyne detection of the position reaches at most $(1-\eta)J_Q$, and a rotated quadrature can close the gap where the imprecision is small compared with $1/J_Q$, for slow forces or near, but not at, the resonance. In the cavity model below, the drive is part of the strategy and only the bath sets the rate.

\subsection{Linear model}
The master equation~(\ref{eq:Lth-new}) is introduced in Methods. Its radiation-pressure term, $-\hbar g_0\hat a^\dagger\hat a(\hat b+\hat b^\dagger)$, is cubic in the mode operators, so that the dynamics is nonlinear. For a strong drive we linearize as usual, taking $\hat a=\alpha+\delta\hat a$ and $\hat b=\beta+\delta\hat b$, with $\alpha$ and $\beta$ the mean fields~\citeSI{S:aspelmeyer2014cavity}. The drive $H_{\rm d}=i\hbar(E\hat a^\dagger-E^*\hat a)$, of amplitude $|E|=(\kappa_{\rm ex} P/\hbar\omega_l)^{1/2}$ for an input power $P$ and a decay rate $\kappa_{\rm ex}$ through the input mirror, sets the mean field $\alpha=E/(\kappa/2-i\Delta)$, which we take real by the choice of the phase of $E$, so that $n_{\rm cav}=\alpha^2=|E|^2/\Lambda_c$. Here $\Delta=\Delta_0+2g_0^2n_{\rm cav}/\omega_m$ is the detuning at the mean position of the mirror, $\bar x_m=\sqrt2\,g_0n_{\rm cav}/\omega_m$, displaced by the radiation pressure, and $\Delta_0=\omega_l-\omega_c$ is the detuning of the bare cavity in Methods. We drop the $\delta$ from the modes and from their quadratures $\hat x_c,\hat p_c,\hat x_m,\hat p_m$, which have the same commutators. Then

\begin{subequations}\label{S-eq:lin}
\begin{align}
\frac{\dd\rho}{\dd t}&=-\frac{i}{\hbar}\Big[H_{\rm lin}+\frac{\hbar\gamma}{4}\{\hat x_m,\hat p_m\},\rho\Big]+{}\nonumber\\
&+\kappa\mathcal D[\hat a]\rho+\mathcal D[\hat L_{\rm th}]\rho\;=:\;\mathcal L\rho,\\
\frac{H_{\rm lin}}{\hbar}&=-\frac{\Delta}{2}(\hat x_c^2+\hat p_c^2)+\frac{\omega_m}{2}(\hat x_m^2+\hat p_m^2)+{}\nonumber\\
&+g\,\hat x_c\hat x_m+\lambda\hat x_m,
\end{align}
\end{subequations}
where $H_{\rm lin}$ keeps the Hamiltonian of Methods to second order in $\hat a$ and $\hat b$, with the enhanced coupling $g=-2g_0\sqrt{n_{\rm cav}}$.

\subsection{Homodyne detection}
For homodyne detection at the phase $\phi_0$ of the local oscillator, with efficiency $\eta$, the state conditioned on the record obeys $\dd\rho=\mathcal L\rho\,\dd t-\sqrt{\eta\kappa}\,\mathcal H[e^{-i\phi_0}\hat a]\rho\,\dd W$, with $\mathcal H[\hat o]\rho=\hat o\rho+\rho\hat o^\dagger-\langle\hat o+\hat o^\dagger\rangle\rho$ and $\langle\cdot\rangle={\rm Tr}[\,\cdot\,\rho]$, and the record is $\dd y=-\sqrt{2\eta\kappa}\,\langle\hat x_{\phi_0}\rangle\,\dd t+\dd W$, with $\hat x_{\phi_0}=\cos\phi_0\,\hat x_c+\sin\phi_0\,\hat p_c$ and $\dd W$ a Wiener increment~\citeSI{S:wiseman2009quantum}.

A Gaussian state stays Gaussian, since $H_{\rm lin}$ is quadratic and the Lindblad operators are linear. It is fixed by the mean $\bar{\bm r}=\langle\hat{\bm r}\rangle$ of the quadratures $\hat{\bm r}=(\hat x_c,\hat p_c,\hat x_m,\hat p_m)^{\TT}$ and the covariance $\sigma_{ij}=\langle\{\Delta\hat r_i,\Delta\hat r_j\}\rangle$, with $\Delta\hat{\bm r}=\hat{\bm r}-\bar{\bm r}$ and $\sigma=\id$ for the vacuum. Following Ref.~\citeSI{S:genoni2017cramer}, $\dd\bar{\bm r}={\rm Tr}[\hat{\bm r}\,\dd\rho]$ has two parts. The first, ${\rm Tr}[\hat{\bm r}\,\mathcal L\rho]$, follows from the commutators of $\hat{\bm r}$ with $H_{\rm lin}$ and with the Lindblad operators, and is $A\bar{\bm r}+\bm u$, with $\bm u=(0,0,0,-\lambda)^{\TT}$ and
\begin{equation}
A=\begin{pmatrix}-\kappa/2&-\Delta&0&0\\ \Delta&-\kappa/2&-g&0\\ 0&0&0&\omega_m\\ -g&0&-\omega_m&-\gamma\end{pmatrix}.\label{S-eq:A}
\end{equation}
The second is ${\rm Tr}\big[\hat{\bm r}\,\mathcal H[e^{-i\phi_0}\hat a]\rho\big]=(\sigma-\id)\bm b/\sqrt{2\eta\kappa}$, with $\bm b=\sqrt{\eta\kappa}\,(\cos\phi_0,\sin\phi_0,0,0)^{\TT}$. The covariance follows with It\^o's rule. Thus~\citeSI{S:genoni2017cramer}
\begin{subequations}\label{S-eq:moments}
\begin{align}
\dd\bar{\bm r}&=(A\bar{\bm r}+\bm u)\,\dd t-\frac{(\sigma-\id)\bm b}{\sqrt2}\,\dd W,\\
\dot\sigma&=(A+\bm b\bm b^{\TT})\sigma+\sigma(A+\bm b\bm b^{\TT})^{\TT}+{}\nonumber\\
&+D-\bm b\bm b^{\TT}-\sigma\bm b\bm b^{\TT}\sigma,
\end{align}
\end{subequations}
with $D={\rm diag}(\kappa,\kappa,\gamma^2/2D_{\rm th},2D_{\rm th})$ the diffusion matrix of $\mathcal L$. Equation~(\ref{S-eq:moments}) is the Kalman--Bucy filter~\citeSI{S:kalman1960new} of the classical model
\begin{subequations}\label{S-eq:KB}
\begin{align}
\dd\bm r&=(A\bm r+\bm u)\,\dd t+\dd\bm\xi,\\
\dd y&=C\bm r\,\dd t+\dd W,\qquad C=-\sqrt2\,\bm b^{\TT},
\end{align}
\end{subequations}
with $\langle\dd\bm\xi\,\dd\bm\xi^{\TT}\rangle=D\,\dd t/2$ and $\langle\dd\bm\xi\,\dd W\rangle=\bm b\,\dd t/\sqrt2$, whose estimate of $\bm r$ is $\bar{\bm r}$, with the error covariance $\Sigma=\sigma/2$. Both have the same innovation, hence the same likelihood of any record, so the KF and the RTS of this model with the force added to its state are optimal~\citeSI{S:kalman1960new,S:RTS}.

For the linear model to be valid, $n_{\rm cav}\gg1$ and $g_0\ll\kappa$ are needed~\citeSI{S:aspelmeyer2014cavity,S:rabl2011photon,S:nunnenkamp2011single}, and a stable steady state, i.e. eigenvalues of $A$ with negative real part, so that the moments relax to stationary values~\citeSI{S:dejesus1987routh,S:vitali2007optomechanical,S:genes2008ground}.

\subsection{Noise spectrum}
At fixed $\phi_0$, the Fourier transform of Eq.~(\ref{S-eq:KB}) gives $y(\Omega)=T(\Omega)\lambda(\Omega)+n(\Omega)$, with $T(\Omega)=-CG(\Omega)\vec e_4$, $G(\Omega)=(-i\Omega-A)^{-1}$ and $\vec e_4=(0,0,0,1)^{\TT}$. Referring the noise $n(\Omega)$ to $\lambda$ gives, after some algebra,
\begin{equation}
\begin{split}
N_{\mathcal C}(\Omega)&=D_{\rm th}+\frac{D_{\rm ba}(\Omega)}{2}+\frac{2|\Lambda_c(\Omega)|^2|V(\Omega)|^2}{\eta\kappa g^2|\mathfrak n(\Omega)|^2}-{}\\
&-{\rm Re}\,\frac{\mathfrak m(\Omega)\,V^*(\Omega)}{\mathfrak n^*(\Omega)}+{}\\
&+D_{\rm th}\frac{\gamma^2+\Omega^2}{4(2n_{\rm th}+1)^2\omega_m^2},\vphantom{\rule[-6pt]{0pt}{0pt}}
\end{split}\label{S-eq:NC}
\end{equation}
with $\Lambda_c(\Omega)=\Lambda_c-\Omega^2-i\kappa\Omega$, the inverse response of the mirror dressed by the light $V(\Omega)=(\omega_m^2-\Omega^2-i\gamma\Omega)/\omega_m+g^2\Delta/\Lambda_c(\Omega)$, the back-action diffusion $D_{\rm ba}(\Omega)=g^2\kappa(\Lambda_c+\Omega^2)/|\Lambda_c(\Omega)|^2$, and $\mathfrak n(\Omega)=2\cos\phi_0\,\Delta-(\kappa-2i\Omega)\sin\phi_0$ and $\mathfrak m(\Omega)=(\kappa+2i\Omega)\cos\phi_0+2\sin\phi_0\,\Delta$, which fix the gain of the record and the correlation between the back-action and the output vacuum. The terms of Eq.~(\ref{S-eq:NC}) are the thermal noise, the back-action, the imprecision, their correlation and the diffusion of the position.

For a broad cavity we keep $1/\Lambda_c(\Omega)$ to first order in $\Omega$, which gives the optical spring and damping, $V(\Omega)\simeq(\omega_*^2-\Omega^2-i\tilde\gamma\Omega)/\omega_m$, with $\omega_*^2=\omega_m^2+g^2\omega_m\Delta/\Lambda_c$ and $\tilde\gamma=\gamma-g^2\kappa\omega_m\Delta/\Lambda_c^2$, and set $\Omega=0$ elsewhere. Then $D_{\rm ba}(\Omega)\to D_{\rm ba}=g^2\kappa/\Lambda_c$, $\mathfrak n\to2\Lambda_c^{1/2}\cos\phi$ and $\mathfrak m\to2\Lambda_c^{1/2}\sin\phi$, with $\phi=\phi_0-\phi_q$ and $(\cos\phi_q,\sin\phi_q)=(2\Delta,-\kappa)/2\Lambda_c^{1/2}$. Neglecting the position diffusion, of relative order $(2n_{\rm th}+1)^{-2}$, gives
\begin{equation}
\begin{split}
N_{\mathcal C}(\Omega)&=D_{\rm th}+\frac{D_{\rm ba}}{2}+\frac{|V(\Omega)|^2}{2\eta D_{\rm ba}\cos^2\phi}-{}\\
&-\tan\phi\,{\rm Re}\,V(\Omega).
\end{split}\label{S-eq:NCbroadgen}
\end{equation}
For the resonant drive of the main text, $\Delta=0$, the light neither shifts nor damps the mirror, $\omega_*=\omega_m$ and $\tilde\gamma=\gamma$, so that $V(\Omega)=V_0(\Omega)$ and Eq.~(\ref{S-eq:NCbroadgen}) is Eq.~(\ref{eq:NCbroad-new}).
The terms of order $\Omega/\Lambda_c^{1/2}$ dropped in Eq.~(\ref{eq:NCbroad-new}) matter only where $|\cos\phi|\lesssim\Omega/\Lambda_c^{1/2}$. The first order of $1/\Lambda_c(\Omega)$ at $\omega_*$ requires $\omega_*\ll\Lambda_c/\kappa$ and $\omega_*\ll\Lambda_c^{1/2}$~\citeSI{S:marquardt2007quantum,S:wilsonrae2007theory}.

\subsection{Quadrature of the mirror motion}
At $\phi=0$ the detector reads the quadrature that carries the mirror motion, and the correlation term vanishes. With $\varepsilon=D_{\rm ba}/(2D_{\rm th})$, the back-action relative to the thermal noise, and $u(\Omega)=|V(\Omega)|/D_{\rm th}$, the inverse response in units of the thermal diffusion, Eq.~(\ref{eq:NCbroad-new}) becomes $N_{\mathcal C}(\Omega)=N_Q[1+\varepsilon+u(\Omega)^2/4\eta\varepsilon]$, i.e.\ Eq.~(\ref{eq:NCom-new}) with $\vartheta=1$, where $N_Q=D_{\rm th}$ in units of $\lambda$. The back-action grows with the power and the imprecision falls, and optimizing the power, $\varepsilon=u(\Omega)/2\sqrt\eta$, gives $N_{\mathcal C}^{\rm opt}(\Omega)=N_Q[1+u(\Omega)/\sqrt\eta]$. At $\omega_*$, $u(\omega_*)=\tilde\gamma\omega_*/(\omega_mD_{\rm th})\ll1$ for $\tilde\gamma\ll D_{\rm th}$, and the noise approaches $N_Q$, but away from the resonance $u(\Omega)\gg1$ and the back-action keeps the noise far above $N_Q$.

\subsection{Best phase}
With $1/\cos^2\phi=1+\tan^2\phi$, the terms of Eq.~(\ref{eq:NCbroad-new}) that depend on the phase form a square in $\tan\phi$,
\begin{equation}
\begin{split}
&\frac{|V(\Omega)|^2}{2\eta D_{\rm ba}\cos^2\phi}-\tan\phi\,{\rm Re}\,V(\Omega)=\\
&\quad=\frac{|V(\Omega)|^2}{2\eta D_{\rm ba}}-\frac{\eta D_{\rm ba}}{2}\cos^2\psi(\Omega)+{}\\
&\quad+\frac{|V(\Omega)|^2}{2\eta D_{\rm ba}}\Big(\tan\phi-\frac{\eta D_{\rm ba}\cos\psi(\Omega)}{|V(\Omega)|}\Big)^2,
\end{split}\label{S-eq:square}
\end{equation}
where $\cos\psi(\Omega)={\rm Re}\,V(\Omega)/|V(\Omega)|$ and $\psi(\Omega)$ is the phase of the response of the dressed mirror. The best phase cancels the last term, with $u(\Omega)$ and $\varepsilon$ as above
\begin{align}
\min_{\phi_0}N_{\mathcal C}(\Omega)&=N_Q\Big[1+\varepsilon\big(1-\eta\cos^2\psi(\Omega)\big)+\frac{u(\Omega)^2}{4\eta\varepsilon}\Big],\nonumber\\
\cos\psi(\Omega)&=\frac{\omega_*^2-\Omega^2}{|\omega_*^2-\Omega^2-i\tilde\gamma\Omega|},\label{S-eq:bestphase}
\end{align}
that is, Eq.~(\ref{eq:NCom-new}) with $\vartheta=1-\eta\cos^2\psi(\Omega)$. The rotated quadrature uses the correlation between the imprecision and the back-action to subtract part of the back-action from the record. The loss leaves the fraction $1-\eta$ of the back-action out of reach of the measurement. Away from $\omega_*$, for $|\varpi|\gg\tilde\gamma/2$, $\cos^2\psi(\Omega)\simeq1$ and $\vartheta\simeq1-\eta$~\citeSI{S:kimble2001conversion}. At $\omega_*$, $\cos\psi(\Omega)=0$ and the quadrature that carries the mirror motion, $\phi=0$, is optimal.

\subsection{Negative-mass reference}
An ideal second oscillator of negative mass removes the back-action from the record~\citeSI{S:hammerer2009establishing,S:tsang2010coherent,S:tsang2012evading,S:moller2017quantum}. Take it with the bare frequency and the damping of the mirror, the same coupling to the cavity and its own bath, of momentum diffusion $D_r=\gamma(2n_r+1)$, with $n_r$ the occupation of that bath, described like that of the mirror,
\begin{subequations}\label{S-eq:Hr}
\begin{align}
\frac{H_r}{\hbar}&=-\frac{\omega_m}{2}(\hat x_r^2+\hat p_r^2)+g\,\hat x_c\hat x_r+\frac{\gamma}{4}\{\hat x_r,\hat p_r\},\\
\hat L_r&=\sqrt{D_r}\,\hat x_r+\frac{i\gamma}{2\sqrt{D_r}}\,\hat p_r,
\end{align}
\end{subequations}
so that the master equation gains $-i[H_r/\hbar,\rho]+\mathcal D[\hat L_r]\rho$. The reference, its coupling and its bath add to the master equation only operators of the reference and of the cavity. Neither $\hat L_r$ nor its products with $\hat a$ and $\hat L_{\rm th}$ can produce $\hat x_m$, which $\hat L_{\rm th}$ alone still represents, so the fundamental information rate stays $J_Q=1/N_Q$ (Methods). The bath of the reference, of diffusion $D_r$, limits how close the noise comes to the bound, but not the bound. In the equivalent classical model, $\dot x_r=-\omega_m p_r$ and $\dot p_r=\omega_m x_r-\gamma p_r-g\,x_c+\xi_r$, with $\xi_r$ of diffusion $D_r$, neglecting as for the mirror the diffusion of the position. With $x_\pm=x_m\pm x_r$ and $p_\pm=p_m\pm p_r$, the rows of Eq.~(\ref{S-eq:A}) for $p_c$, $x_m$ and $p_m$ become
\begin{subequations}\label{S-eq:pm}
\begin{align}
\dot p_c&=\Delta x_c-\frac{\kappa}{2}p_c-g\,x_+,\qquad \dot x_+=\omega_m p_-,\\
\dot p_-&=-\omega_m x_+-\gamma p_--\lambda+\xi_{\rm th}-\xi_r,
\end{align}
\end{subequations}
where the terms $g\,x_c$ of the mirror and the reference cancel. The set $(x_c,p_c,x_+,p_-)$ is thus closed, and its drift matrix is that of Eq.~(\ref{S-eq:A}) with $(x_m,p_m)$ replaced by $(x_+,p_-)$ and $A_{41}=0$. Since $[\hat x_+,\hat p_-]=0$, the light reads a variable that commutes with itself at all times, and the back-action drives only $p_+$, $\dot p_+=-\omega_m x_--\gamma p_+-2g\,x_c-\lambda+\xi_{\rm th}+\xi_r$, which the light does not read. Taken one by one, the mirror and the reference would feel opposite optical springs and dampings. Together they do not: the force $g\,x_c$ depends only on $x_+$ and drives only $p_+$, so no mode feeds back on itself through the light, and the drift matrix keeps the eigenvalues of the bare cavity and oscillators for any $\Delta$. 
The steps from Eq.~(\ref{S-eq:KB}) to Eq.~(\ref{S-eq:NC}), with $x_+$ in place of $x_m$ and $A_{41}=0$, then give, for any $\kappa$, $\Delta$ and $\phi_0$, Eq.~(\ref{S-eq:NC}) without the back-action, the correlation and the optical spring and damping, and with $D_r$ added to $D_{\rm th}$. For a broad cavity and the quadrature that carries $x_+$, $|\mathfrak n(\Omega)|^2\to4\Lambda_c$, and the noise takes the form of Eq.~(\ref{eq:NCom-new}) with $\vartheta=1/C_r$,
\begin{subequations}\label{S-eq:NCref}
\begin{align}
N_{\mathcal C}(\Omega)&=N_Q\Big[1+\frac{\varepsilon}{C_r}+\frac{u(\Omega)^2}{4\eta\varepsilon}\Big],\\
V_0(\Omega)&=\frac{\omega_m^2-\Omega^2-i\gamma\Omega}{\omega_m},
\end{align}
\end{subequations}
with $u(\Omega)=|V_0(\Omega)|/D_{\rm th}$ and $\omega_*=\omega_m$, where $C_r=D_{\rm ba}/(2D_r)$ is the quantum cooperativity of the reference, the ratio of the back-action diffusion that the reference feels, $D_{\rm ba}/2$, to $D_r$, so that $\vartheta\varepsilon=D_r/D_{\rm th}$.

\subsection{Pass band and best power for the schemes that reduce the back-action}
In each scheme above the derived noise takes the form $D_{\rm th}+\vartheta D_{\rm ba}/2+|V(\Omega)|^2/2\eta D_{\rm ba}$ of Eq.~(\ref{eq:NCom-new}), and $\vartheta$ is read off from it, as the back-action noise that remains, including any noise that the scheme adds, relative to $D_{\rm ba}/2$. The quadrature that carries the mirror motion, $\phi=0$ in Eq.~(\ref{eq:NCbroad-new}), gives $\vartheta=1$, the best phase gives $\vartheta=1-\eta\cos^2\psi(\Omega)$, Eq.~(\ref{S-eq:bestphase}), and the negative-mass reference gives $\vartheta=1/C_r$, Eq.~(\ref{S-eq:NCref}).
Near $\omega_*$,  for $\varpi=\omega-\omega_*$ and $|\varpi|\ll\omega_*$, expanding $u(\Omega)$ and $\vartheta$ in $\varpi$, $u(\Omega)^2\simeq u_*^2+4\omega_*^2\varpi^2/(\omega_m^2D_{\rm th}^2)$, with $u_*=u(\omega_*)$, and $\vartheta$ to leading order, gives for all the schemes
\begin{subequations}\label{S-eq:passband}
\begin{align}
\frac{N_{\mathcal C}(\Omega)}{N_Q}&=1+\vartheta\varepsilon+\frac{u_*^2}{4\eta\varepsilon}+\frac{\omega_*^2\,\varpi^2}{\eta\varepsilon\,\omega_m^2D_{\rm th}^2},\\
\Delta\Omega_{\mathcal C}&=\frac{\omega_mD_{\rm th}}{\omega_*}\Big[\eta\varepsilon(1+\vartheta\varepsilon)+\frac{u_*^2}{4}\Big]^{1/2},
\end{align}
\end{subequations}
with $\vartheta\simeq1-\eta$ for the best phase, its value for $|\varpi|\gg\tilde\gamma$, since $\cos^2\psi(\Omega)\simeq4\varpi^2/(\tilde\gamma^2+4\varpi^2)$, so that $1/N_{\mathcal C}$ is a Lorentzian of half-width $\Delta\Omega_{\mathcal C}$ and delay $\tau_{\mathcal C}=1/\Delta\Omega_{\mathcal C}$.For $\vartheta\varepsilon\ll1$ this is the window $B(\vartheta\varepsilon)^{1/2}$ of the main text. By Eq.~(\ref{S-eq:passband}), for $\vartheta\varepsilon\ll1$ the power widens the pass band, as $\varepsilon^{1/2}$, without raising the level. For $\Delta=0$, $\vartheta\varepsilon\ll1$ and $\tilde\gamma\ll\Delta\Omega_{\mathcal C}$, the pass band is the window $B(\vartheta\varepsilon)^{1/2}$ of Eq.~(\ref{eq:window}).

Equation~(\ref{eq:NCom-new}) depends on the power through $\varepsilon$, proportional to the drive power at a fixed detuning. When $u(\Omega)$ and $\vartheta$ do not depend on the power, its minimum over $\varepsilon$ is
\begin{equation}
\frac{N_{\mathcal C}^{\rm opt}(\Omega)}{N_Q}=\min_\varepsilon\frac{N_{\mathcal C}(\Omega)}{N_Q}=1+u(\Omega)\Big(\frac{\vartheta}{\eta}\Big)^{1/2},
\label{S-eq:envelope}
\end{equation}
reached at $\varepsilon=u(\Omega)/[2(\eta\vartheta)^{1/2}]$.
Each frequency has its own best power, and the envelope $N_{\mathcal C}^{\rm opt}(\Omega)$ stays below $2N_Q$ only where $\vartheta\le\eta/u(\Omega)^2$. Equation~(\ref{S-eq:envelope}) holds at $\phi=0$ and for the best phase for a resonant drive. For the negative-mass reference,  $\vartheta=1/C_r=2D_r/D_{\rm ba}$ and $\vartheta\varepsilon=D_r/D_{\rm th}$ does not depend on the power. Thus Eq.~(\ref{S-eq:envelope}) does not hold, and Eq.~(\ref{S-eq:NCref}) decreases with the power without a minimum. 

\subsection{Experiments}

Each experiment measures one mechanical mode, of frequency $\omega_m$, by homodyne detection of light (Supplementary Table~\ref{S-tab:devvalues}). Mason et al.~\citeSI{S:mason2019continuous} measure a membrane at 10\,K in a cavity driven close to resonance, where the back-action exceeds the thermal force, and report the position noise in a rotated quadrature relative to the SQL, at the offset above $\omega_*$ where it is lowest. The rotated quadrature lowers the back-action through its correlation with the imprecision, as the best phase of Eq.~(\ref{S-eq:bestphase}), and not with a reference of negative mass. Wieczorek et al.~\citeSI{S:wieczorek2015optimal} measure a micromirror at room temperature that closes a cavity, with a resonant beam, whose phase quadrature carries the position, and a detuned beam that cools it, and estimate the state offline with a Kalman filter. Magrini et al.~\citeSI{S:magrini2021real} measure a levitated nanoparticle at room temperature without a cavity, estimate its motion with a Kalman filter in real time and cool it to the ground state by feedback. Magrini et al. report the noise added by the measurement relative to the SQL, at one offset above the resonance.

\begin{table*}[t]
\small
\caption{\label{S-tab:devvalues}Values of the experiments of Mason et al.~\citeSI{S:mason2019continuous} (membrane), Wieczorek et al.~\citeSI{S:wieczorek2015optimal} (micromirror) and Magrini et al.~\citeSI{S:magrini2021real} (nanoparticle): mechanical frequency $\omega_m$ and damping rate $\gamma$, full linewidth $\kappa$ of the cavity, single-photon coupling $g_0$, temperature $T$ of the bath, detection efficiency $\eta$ and quantum cooperativity $C_q=D_{\rm ba}/(2D_{\rm th})$. The last column gives the reported noise relative to the SQL and its offset from $\omega_*$: for the membrane, the total noise of the position in a rotated quadrature, and for the nanoparticle, the noise added by the measurement. For the micromirror, $\kappa$ is twice the reported half width. For the nanoparticle, $\gamma=\Gamma_{\rm th}/n_{\rm th}$, with the reported rate $\Gamma_{\rm th}/2\pi=0.6$\,kHz at which the residual gas adds quanta, and $\eta$ is the information efficiency.}
\medskip
\centering
\resizebox{\linewidth}{!}{\begin{tabular}{lcccccccc}
\toprule
& $\omega_m/2\pi$ & $\gamma/2\pi$ & $\kappa/2\pi$ & $g_0/2\pi$ & $T$ & $\eta$ & $C_q$ & reported noise at $|\Omega-\omega_*|/2\pi$\\
\midrule
membrane & 1.135\,MHz & 1.102\,mHz & 16.2\,MHz & 120.7\,Hz & 10\,K & 0.77 & 17.3 & 1.5\,dB below the SQL at 5.9\,kHz\\
micromirror & 1.278\,MHz & 265\,Hz & 0.87\,MHz & 7.7\,Hz & 300\,K & -- & -- & --\\
nanoparticle & 104\,kHz & $1.0\times10^{-5}$\,Hz & no cavity & -- & 292\,K & 0.34 & 30 & 1.76 times the SQL at 22\,kHz\\
\bottomrule
\end{tabular}}
\end{table*}

The membrane satisfies the broad-cavity condition, $\kappa\gg\omega_m$, meanwhile the micromirror not directly. The nanoparticle has no cavity, which is the limit $\kappa\to\infty$ at fixed $D_{\rm ba}$.
At the offset of Mason et al., $|\Omega-\omega_*|/2\pi=5.9$\,kHz, $u=29$, a scheme with constant $\vartheta$ reaches $N_{\mathcal C}^{\rm opt}=2N_Q$ if $\vartheta\le\eta/u^2=9\times10^{-4}$, far below the $\vartheta\ge1-\eta$ of a rotated quadrature. With the negative-mass reference, reaching $2N_Q$ needs $\varepsilon\gtrsim280$ for $D_r\ll D_{\rm th}$.

\subsection{Models of Figs.~\ref{fig:force-new}}
Both figures take the membrane of Mason et al., Supplementary Table~\ref{S-tab:devvalues}, with $\Delta=0$, so that $\omega_*=\omega_m$ and $\tilde\gamma=\gamma$, and the force lines of Methods, in units of $\lambda$, where $N_Q=D_{\rm th}$. The peak spectrum $8N_Q$ gives $\sigma^2=8\chi N_Q$ and $\Delta\Omega_Q=\sqrt7\,\chi$.

\emph{Figure~\ref{fig:force-new}.} We start from Eq.~(\ref{S-eq:KB}) for a line at the resonance. For a broad cavity, $x_c$ and $p_c$ relax at the rate $\kappa/2$, much faster than the mirror moves, and eliminating them to first order in their time derivatives leaves the mirror with $\omega_m$, $\gamma$ and the diffusion $D_{\rm th}(1+\varepsilon)$ of the thermal force and the back-action. The record reads the position quadrature of the mirror, $x_m$, with the gain $-(2\eta D_{\rm ba})^{1/2}$ and a noise not correlated with the back-action. For $\gamma,\chi,\Delta\Omega_{\mathcal C}\ll\omega_m$, we write $x_m=X_1\cos\omega_mt+X_2\sin\omega_mt$, with slowly varying amplitudes $X_1$ and $X_2$, average over a period and demodulate the record at $\omega_m$. This splits the problem into two identical ones, $\lambda_c$ driving $X_2$ and $\lambda_s$ driving $X_1$. For $\lambda_c$, with $X=-X_2$ and the demodulated record $y_c$ of opposite sign,
\begin{subequations}\label{S-eq:twostate}
\begin{align}
\dd X&=\tfrac12(\lambda_c-\gamma X)\,\dd t+\big[\tfrac12D_{\rm th}(1+\varepsilon)\big]^{1/2}\dd W_X,\\
\dd y_c&=X\,\dd t+\frac{\dd W_y}{(2\eta\varepsilon D_{\rm th})^{1/2}}.
\end{align}
\end{subequations}
Referred to $\lambda_c$, its noise at the offset $\delta$ from $\omega_m$ is $N(\delta)=2D_{\rm th}(1+\varepsilon)+(\gamma^2+4\delta^2)/(2\eta\varepsilon D_{\rm th})=2N_{\mathcal C}(\omega_m+\delta)$, Eq.~(\ref{S-eq:passband}) at $\vartheta=1$. In Fig.~\ref{fig:force-new}a, $\epsilon_F$ is the error variance of $\lambda_c$, the lower diagonal entry of the stationary solution $\Sigma_f$ of the Riccati equation~(\ref{S-eq:KFRTScont}) for Eq.~(\ref{S-eq:twostate}), and $\epsilon_S$ is the error of the Wiener smoother, Eq.~(\ref{eq:epsS}), with the noise $N(\delta)$. In Fig.~\ref{fig:force-new}b, the KF and the RTS of Supplementary Note~\ref{S-sn:kf} are run on Eq.~(\ref{S-eq:twostate}), discretized exactly, from the initial covariance $\Sigma_0={\rm diag}(D_{\rm th}/2\gamma,\sigma^2)$. For the membrane, $u(\omega_m)=\gamma/D_{\rm th}=2.7\times10^{-6}$ and $\varepsilon^*=1.6\times10^{-6}$. At $\varepsilon=0.01$, $N_{\mathcal C}(\omega_m)=1.01N_Q$ and, by Eq.~(\ref{S-eq:passband}), $\Delta\Omega_{\mathcal C}/2\pi=35.7\,$Hz. The best powers for smoothing and filtering of the $0.5\,$Hz line are $\varepsilon_{\rm RTS}=0.0015$ and $\varepsilon_{\rm KF}=0.014$.

\subsection{Map and noise of Figs.~\ref{fig:offres}}
Both panels use only Eq.~(\ref{eq:NCom-new}) and its envelope, Eq.~(\ref{S-eq:envelope}), with $\Delta=0$. Neglecting the damping, i.e.\ for $x=|\Omega-\omega_m|/\omega_m\gg\gamma/2\omega_m$, $u(\Omega)=|\omega_m^2-\Omega^2|/(\omega_mD_{\rm th})$ gives, with $y=B/\omega_m$,
\begin{equation}
\frac{N_{\mathcal C}^{\rm opt}}{N_Q}=1+\frac{x(2\mp x)}{y}\qquad\text{for }\Omega\lessgtr\omega_m,\label{S-eq:uxy}
\end{equation}
which is the map of Fig.~\ref{fig:offres}a. The map holds for every scheme with constant $\vartheta$, $\vartheta=1$ and the best phase, $\vartheta\simeq1-\eta$. For the negative-mass reference,  Eq.~(\ref{S-eq:NCref}) has no minimum over the power but the map holds without optimization in the considered regime. At the offsets of the experiments, $x=5.2\times10^{-3}$ for the membrane and $0.21$ for the nanoparticle, against $\gamma/2\omega_m=4.9\times10^{-10}$ and $4.8\times10^{-11}$.

\emph{Figure~\ref{fig:offres}a.} The devices are the lines $y=D_{\rm th}\eta^{1/2}/\omega_m$, with $\vartheta=1$: $3.1\times10^{-4}$ for the membrane and $6.7\times10^{-3}$ for the nanoparticle. For the micromirror, at $y=2.0\times10^3$, Eq.~(\ref{S-eq:uxy}) at $x=1$ gives $1+1/y\simeq1.0005$ below and $1+3/y\simeq1.0015$ above the resonance. Its cavity is not broad, but for $\Delta=0$ Eq.~(\ref{S-eq:NC}) at $\phi=0$ is Eq.~(\ref{eq:NCom-new}) with $\vartheta=1$ and $\varepsilon$ replaced by $\varepsilon/(1+4\Omega^2/\kappa^2)$, so that the envelope, and Eq.~(\ref{S-eq:uxy}), are unchanged, since at each frequency the power is optimized separately. At $5.9\,$kHz above the resonance of the membrane, $u=29.2$. The rotated quadrature of Mason et al., $\vartheta=1-\eta$, places their point at $y=6.5\times10^{-4}$, where Eq.~(\ref{S-eq:uxy}) gives $17N_Q$ at the best power, $\varepsilon\simeq35$. The dot is labelled with the reported noise, $N_{\mathcal C}=10^{-0.15}uN_Q=21N_Q$, since the experiments refer the SQL, $uN_Q$, to the offset from $\omega_m$. At their power, $\varepsilon=C_q=17.3$, Eq.~(\ref{eq:NCom-new}) with $\vartheta=1-\eta$ gives $21N_Q$, close to the reported $20.7N_Q$. The arrow ends at $\vartheta=10^{-3}$, $y=9.9\times10^{-3}$, where Eq.~(\ref{S-eq:uxy}) gives $2.05N_Q$. The star is $(1+1.76\,u)N_Q=72N_Q$, with $u=40.5$ at the $22\,$kHz offset of Magrini et al.

\emph{Figure~\ref{fig:offres}b.} The curves are $N_{\mathcal C}/uN_Q$, with $u(\Omega)=|V_0(\Omega)|/D_{\rm th}$: at the best power, $1/u+(\vartheta/\eta)^{1/2}$, with $\vartheta=1$, with $\vartheta=1-\eta\cos^2\psi(\Omega)$ of Eq.~(\ref{S-eq:bestphase}), and with $\vartheta=10^{-3}$; dotted, $[1+(1-\eta)\varepsilon+u^2/4\eta\varepsilon]/u$ at $\varepsilon=17.3$. At a fixed power, Eq.~(\ref{eq:NCom-new}) falls below the SQL only for $(\eta-\vartheta)\varepsilon>1$, since $N_{\mathcal C}/N_Q-u=1-(\eta-\vartheta)\varepsilon+(u-2\eta\varepsilon)^2/4\eta\varepsilon$. For Mason et al., $(\eta-\vartheta)\varepsilon=9.3$, and at their power the noise lies below the SQL from $1.1$ to $9.6\,$kHz above the resonance, at most by $2.1\,$dB, at $3.3\,$kHz. At $5.9\,$kHz it lies $1.4\,$dB below, against the $1.5\,$dB they report. At the best power, a rotated quadrature reaches at most the factor $[\eta/(1-\eta)]^{1/2}$ below the SQL, $2.6\,$dB for $\eta=0.77$.

\emph{Figure~\ref{fig:offres}c.} Far from the resonance the mirror follows the force with a delay of only $1/(\omega_f-\omega_m)=27\,\mu$s, much shorter than the memory time of the line, and $N_{\mathcal C}$ varies by only $0.13\%$ within $\pm5\,$Hz, ten times $\Delta\Omega_Q$. Over the line the record is thus a direct observation of the force with white noise $N_{\mathcal C}(\omega_f)$, without the dynamics of the mirror. For each quadrature, the errors are those of Eqs.~(\ref{eq:OU}), (\ref{eq:OUt}) and~(\ref{eq:OUB}) with the diffusion $2\chi\sigma^2$ and the rate $1/2N_{\mathcal C}(\omega_f)$, i.e.\ with $\zeta=\chi[1+8N_Q/N_{\mathcal C}(\omega_f)]^{1/2}$. The levels follow from Eq.~(\ref{eq:NCom-new}) at $u=29.2$: the rotated quadrature of the experiment, $\vartheta=1-\eta$, at its power, $\varepsilon=17.3$, gives $N_{\mathcal C}(\omega_f)=21.0N_Q$, as does the full Eq.~(\ref{S-eq:NC}) with the best phase at this frequency, and $\vartheta=10^{-3}$ at the best power, $\varepsilon=527$, gives $2.05N_Q$.

\subsection{Map of Supplementary Fig.~\ref{S-fig:map}}
\begin{figure}[t]
\centering
\includegraphics[width=\linewidth]{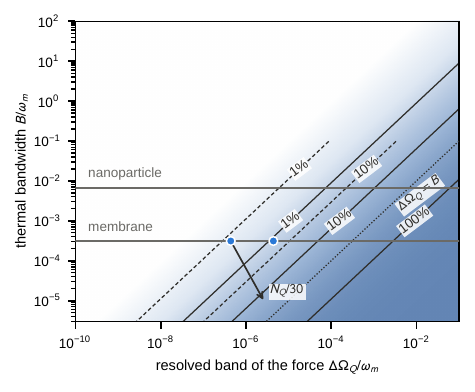}
\caption{\label{S-fig:map}\textbf{Excess at the best power for a line at the resonance.} Excess of the smoothing (shading, solid contours) and filtering errors (dashed contours, for $B\le0.1\,\omega_m$) over their bounds at the best power, for a line at the resonance with peak spectrum $8N_Q$ and resolved band $\Delta\Omega_Q$, against $\Delta\Omega_Q$ and the thermal bandwidth $B$, in units of $\omega_m$. Both depend only on $\Delta\Omega_Q/B$ (dotted line: $\Delta\Omega_Q=B$) and stay below $1\%$ for $\Delta\Omega_Q<B/89$ and $B/1100$. Horizontal lines: the devices of Fig.~\ref{fig:offres}a. Back-action evasion raises $B$ as $\vartheta^{-1/2}$. A colder bath lowers the bound but also $B$: the arrow takes the $0.5\,$Hz line of the membrane (dots: $0.5$ and $5\,$Hz) to a device with $N_Q/30$, where the line has peak spectrum $240N_Q$ and the excesses rise to $15\%$ and $43\%$.}
\end{figure}

The map gives the excesses $\delta_S$ and $\delta_F$ of the errors over their bounds at the best power, for the lines of Fig.~\ref{fig:force-new} read at $\phi=0$, against $x=\Delta\Omega_Q/\omega_m$ and the $y$ of Fig.~\ref{fig:offres}a. For $\Delta\Omega_{\mathcal C}\gg\gamma$, each quadrature of the force is read in the noise $2N_{\mathcal C}$ of Eq.~(\ref{eq:window}) with $\gamma=0$. Factorizing the spectrum of the record and inserting it in Eqs.~(\ref{eq:epsS}) and~(\ref{eq:epsF}) gives, for $\vartheta=1$, with $t=x/(\sqrt{7\varepsilon}\,y)$ and $w=[1+\varepsilon+t^2+2t\sqrt{9+\varepsilon}]^{1/2}$,
\begin{subequations}\label{S-eq:excess}
\begin{align}
1+\delta_S&=\min_\varepsilon\frac{3\big[(1+\varepsilon)/\sqrt{9+\varepsilon}+t\big]}{w},\\
1+\delta_F&=\min_\varepsilon\Big[2-\frac{16}{\big(t+\sqrt{9+\varepsilon}+w\big)^2}\Big],
\end{align}
\end{subequations}
and, for constant $\vartheta$, the same with $\varepsilon\to\vartheta\varepsilon$. The contours, at 1\%, 10\% and 100\% for smoothing (shading, solid) and 1\% and 10\% for filtering (dashed), are thus lines of unit slope, parallel to the dotted line $\Delta\Omega_Q=B$. Smoothing comes within 1\% and 10\% of its bound for $\Delta\Omega_Q<B/89$ and $B/6.4$, filtering for $\Delta\Omega_Q<B/1100$ and $B/30$. At the best power, $\Delta\Omega_{\mathcal C}\gg\gamma$ means $\Delta\Omega_Q\gg\gamma$, and filtering also needs a narrow pass band, $\sqrt\varepsilon\,y\ll1$, so we show $\delta_F$ only for $B\le0.1\,\omega_m$. The dots are the $0.5$ and $5\,$Hz lines of Fig.~\ref{fig:force-new}a on the membrane, at $y=3.1\times10^{-4}$. The arrow takes the $0.5\,$Hz line to a device with $N_Q/30$: $y$ is 30 times smaller and $x$ 5.8 times larger, $\Delta\Omega_Q=(\chi\sigma^2/N_Q-\chi^2)^{1/2}=\sqrt{239}\,\chi$ instead of $\sqrt7\,\chi$. Its peak spectrum is then $240N_Q$.

\bibliographystyleSI{naturemag-doi}
\bibliographySI{si_refs}
\end{document}